\documentclass[aps,prd,twocolumn,nofootinbib,amsmath,amssymb,showpacs,superscriptaddress,10pt]{revtex4-2}

\usepackage{graphics}
\usepackage{graphicx}
\usepackage[usenames,dvipsnames]{color}
\usepackage{xcolor}
\usepackage{hyperref}
\hypersetup{
    colorlinks=true,
        linkcolor={blue!80!black},
        citecolor={blue!80!black},
        urlcolor={blue!80!black} 
}
\usepackage{mwe}
\usepackage[subnum]{cases}
\usepackage{lipsum}
\usepackage{framed}
\usepackage{orcidlink}
\usepackage{soul}
\usepackage[normalem]{ulem}

\begin{document}
 
\title{
Radial Oscillations and Stability of Compact Stars for\\ Multi-Component Interacting Fluids with Conserved Charges 
}

\author{José C. Jiménez~\orcidlink{0000-0002-7535-4060}}
\affiliation{Institut f\"ur Theoretische Physik,
Goethe Universit\"at, Max-von-Laue-Str.~1, D-60438 Frankfurt am Main, Germany}
\affiliation{Department of Astrophysics, The Brazilian Center for Research in Physics (CBPF), Rua Dr. Xavier Sigaud, 150, URCA, Rio de Janeiro CEP 22210-180, RJ, Brazil}

\author{Fazlollah Hajkarim~\orcidlink{0000-0002-5935-882X}}
\affiliation{Department of Physics and Astronomy, University of Oklahoma, Norman, OK 73019, USA}

\author{J{\"u}rgen Schaffner-Bielich~\orcidlink{0000-0002-0079-6841}}
\affiliation{Institut f\"ur Theoretische Physik,
Goethe Universit\"at, Max-von-Laue-Str.~1, D-60438 Frankfurt am Main, Germany}

\author{Laura Tolos~\orcidlink{0000-0003-2304-7496}}
\affiliation{Institute of Space Sciences, Campus UAB, Carrer de Can Magrans, 08193 Barcelona, Spain}
\affiliation{Institut d’Estudis Espacials de Catalunya, 08034 Barcelona, Spain}
%\affiliation{Frankfurt Institute for Advanced Studies, \\ Ruth-Moufang-Str. 1, 60438 Frankfurt am Main, Germany}

\date{\today}
%%%%%%%%%%%%%%%%%%%%%%%%%%%%%%%%%%%%%%%%%%%%%%%%%%%%%%%%%%%%%%%%%%%%%%%%%%%%%%
\begin{abstract}

It has long been known since Chandrasekhar's seminal work that adiabatic radial oscillations of compact stars characterize their stability against gravitational collapse. In this work, we extend that standard pulsation formalism of one-component (barotropic) perfect fluid stars to those having multiple interacting components, each identified by its own independent chemical potential associated with a conserved Noether current. In doing so, we obtain a generalized adiabatic index containing non-linear terms related to the thermodynamic cross susceptibilities manifesting a static chemical coupling between components. In turn, this demands testing if the thermodynamic stability is ensured depending on the thermodynamic coupling strength which is controlled by the microscopic interaction couplings. We then apply our novel framework to a two-fluid interacting toy model, where one component is baryonic matter while the other represents dark matter. After computing the two-component eigenfrequencies of the fundamental mode to extract the maximal stability curve, we find that the two-charge turning-point criterion ($\det J_N=0$) and the marginal curve $\omega^2_{n=0}=0$ of the single-displacement (locked) pulsation problem agree for all couplings considered. Finally, we discuss the connection of our two-component formalism to Carter's full two-fluid equations.
\end{abstract}
%%%%%%%%%%%%%%%%%%%%%%%%%%%%%%%%%%%%%%%%%%%%%%%%%%%%%%%%%%%%%%%%%%%%%%%%%%%%%%
\maketitle
%%%%%%%%%%%%%%%%%%%%%%%%%%%%%%%%%%%%%%%%%%%%%%%%%%%%%%%%%%%%%%%%%%%%%%
\section{Introduction}
%%%%%%%%%%%%%%%%%%%%%%%%%%%%%%%%%%%%%%%%%%%%%%%%%%%%%%%%%%%%%%%%%%%%%%%%%%5

Neutron stars (NSs) are unique laboratories to probe the microphysics of cold, macroscopic, beta equilibrated, charge neutral, and dense quantum chromodynamics (QCD) matter, where baryon densities can reach values of several times nuclear saturation density, $n_0=0.16~{\rm fm^{-3}}$, at their cores \cite{Shapiro:1983du,Glendenning:2000,Schaffner-Bielich:2020psc}. Laboratory experiments on Earth, on the other hand, can attain dense albeit hot conditions, see e.g.\ \cite{Sorensen:2023zkk}. In this way, modern theoretical models (inspired by QCD for nuclear and quark matter) can be compared to their predictions for static and dynamic stellar observables against current multimessenger NS data in different regions of the QCD phase diagram.

A key thermodynamic ingredient to interpret and compare astrophysical NS data (like masses, radii, tidal deformabilities and so on) against model predictions is the so-called equation of state (EoS). It encodes the microphysical content connected to the degrees of freedom and their interactions. For instance, the knowledge of the EoS for hadronic, quark or hybrid NSs yields the stellar mass-radius relations after solving the Tolman-Oppenheimer-Volkoff (TOV) equations for stellar structure \cite{Schaffner-Bielich:2020psc}. However, it is straightforward to realize that the TOV solutions simply describe hydrostatically-equilibrated stars, which are not necessarily stable under external perturbations. This immediately leads us to the linear general-relativistic stability analysis of the stellar normal modes \cite{Shapiro:1983du}.

Historically, this question was first considered by Feynman as early as 1962-1963 when studying `{\it isentropic superstars}', where he insisted that general-relativistic effects would make all these stars unstable. Unfortunately, he never published his results but he just said ``{\it After we have investigated static solutions, we may turn our attention to the full dynamical problem. The differential equations are horrifying}'' \cite[p.~196]{Feynman:1996kb}. In 1964 Chandrasekhar independently published these equations and analyzed this instability definitively \cite{Chandrasekhar:1964zza,Chandrasekhar:1964zz}. He solved these equations for the idealized incompressible sphere and the more realistic polytropic EoS. In both cases he realized that (in the post-Newtonian approximation for the polytrope) in order to obtain stable stellar configurations, a necessary (but not sufficient) condition is that the adiabatic index needs to be larger than 4/3 (a criterion still widely used in the literature \cite{Glendenning:2000}). Since it was clear that the oscillation equations need to be solved explicitly to find the eigenfrequencies of the fundamental mode ($n=0$), $\omega^2_{n=0}$, to have a necessary and sufficient condition for stability when $\omega^2_{n=0}\geq 0$, Bardeen, Thorne and Meltzer  (BTM) \cite{1966ApJ...145..505B} proposed in 1966 a graphical method to infer which stellar configurations are fully stable by just looking at the behavior of the mass-radius relations if a barotropic EoS and a fully chemically-equilibrated adiabatic index were employed. 

Almost at the same time, Meltzer and Thorne \cite{1966ApJ...145..514M} pointed out that when there is no chemical equilibrium among particle species, i.e.\ the composition is frozen in a timescale larger than the radial perturbation's period (around 1 millisecond), then the BTM criteron does not work anymore since sometimes the maximum-mass configuration does not represent the case where $\omega^2_{n=0}=0$. This implies that we can get NSs having higher central densities than those of the maximum-mass configuration. Although these authors obtained their results for simple EoS at low baryon densities, their conclusions were later verified for realistic (tabulated) EoS by Chanmugam \cite{1977ApJ...217..799C} for ultra-dense white dwarfs, Ghosh et al. \cite{Ghosh:2024auj} for hybrid stars, and more recently by Canullan-Pascual et al. \cite{Canullan-Pascual:2024jsu} for hadronic stars with hyperonic degrees of freedom.

On the other hand, in the past two decades, there has been a growing interest in using NSs as laboratories to probe the properties of cold dark matter (DM) (see Refs.~\cite{Kouvaris:2007ay,Bertone:2007ae,deLavallaz:2010wp} for early work and Refs.~\cite{DelPopolo:2020hel,Busoni:2021zoe} for recent reviews about their potential detectability). Using heuristic reasoning based upon Newtonian equations, Refs.~\cite{Sandin:2008db,Ciarcelluti:2010ji} derived for the first time the TOV equations for two fluids interacting just gravitationally, where one represents ordinary baryonic matter (OM) while the other represents DM. Since then, several works explored the admixture of hadronic, quark and hybrid NSs with DM to obtain their modified mass-radius relations and tidal deformabilities, e.g.\ see Refs. \cite{Goldman:2013qla,Xiang:2013xwa,Tolos:2015qra,Mukhopadhyay:2015xhs,Deliyergiyev:2019vti,Dengler:2021qcq,Leung:2022wcf,Diedrichs:2023trk,Barbat:2024yvi,Pitz:2024xvh,Biesdorf:2024dor,Das:2025fyf,Wei:2026gcc,Rather:2026aed,Barbera:2026sfp} and references therein. Besides, the effects on the thermal evolution \cite{Zhou:2025dmy}, rotation \cite{Kumar:2026ddm} and non-radial modes \cite{Shirke:2023ktu,Shirke:2024ymc,Sotani:2025lzy,Kumar:2026tgi} of these admixed DM compact objects were explored.

In spite of these remarkable advancements, a technical issue remains unresolved. As early as 2011, the authors of Ref. \cite{Leung:2011zz} immediately realized that the standard two-fluid TOV equations did not have a first-principles derivation. Instead, they preferred to use the general relativistic two-fluid formalism already available since the end of the 1980's in the context of superfluid NSs but formally known as the two-fluid Carter's formalism. However, it was not until the work of Ref. \cite{Goldman:2013qla}, where the authors employed a variational approach to get the two-fluid structure equations of Refs. \cite{Sandin:2008db,Ciarcelluti:2010ji}. Although correct, Ref. \cite{Goldman:2013qla} did not receive too much attention since the equations were already accepted and widely employed in the literature at that time. Related to this lack of an explicit proof showing the equivalence between the two-fluid Carter's equations \cite{Leung:2011zz} and the standard two-fluid TOV equations \cite{Goldman:2013qla} allowing only gravitational interactions, we display in Appendix \ref{appendix3} a novel derivation.

At first sight, one may think that a correct understanding of this last equivalence is not urgent. Unfortunately, we realized that a lack of understanding of this proof in the past caused technical misunderstandings in the literature. For instance, some authors, e.g. Refs. \cite{Gresham:2018rqo,Ivanytskyi:2019wxd} used a one-fluid energy-momentum tensor to derive the two-fluid TOV equations assuming comoving oscillations. This is not physically correct since the purely gravitational coupling present allows each fluid to oscillate independently with their own velocities while still sharing the same spacetime background. In fact, the generic formalism of Refs. \cite{Leung:2011zz,Goldman:2013qla} highlights a critical difference against the one-fluid formalism, i.e. the total energy-momentum tensor for two fluids has two independent pressures, energy densities and, more importantly, two four-velocities.

This remarkable difference was fundamental when studying the dynamical stability of two-fluid stars against linear radial oscillations, as properly done by Kain \cite{Kain:2020zjs} some years ago. His derivation needed the presence of two four-velocities in order to have two independent Lagrangian displacements for the radial perturbations of each fluid. From a mathematical viewpoint, non-interacting fluids do not affect the perturbations of the other hydrodynamically, unless the background spacetime indirectly couples them through the metric functions, as indeed corresponds to the physical intuition. Besides, it should be noticed that irrespective of his correct derivation of the oscillation equations, the numerical solution of this system of Sturm-Liouville problems demands high computational performance which adds a technical complication that explains the small number of works solving these equations for realistic EoS as those of Refs. \cite{Kain:2021hpk,Kumar:2025oyx,Zhou:2025kku,Chen:2025soc}. Due to this complication, Kain \cite{Kain:2021hpk} and Hippert et al. \cite{Hippert:2022snq} proposed instead to use the two-fluid turning-point criterion (a generalization of the one-fluid BTM criteria) for practical purposes. Moreover, Refs. \cite{Zhou:2025kku,Kumar:2025oyx} confirmed that both methods provide the same stability regions for analytical and tabulated EoS. 

At this point, it is worth pointing out that the two-fluid Carter's formalism employed in Ref. \cite{Leung:2011zz} for the structure of dark-matter admixed NSs was also extended to deal with two-fluid radial oscillations in Refs. \cite{Comer:1999rs,Leung:2012vea} in the limit of no entrainment, i.e. no kinematic coupling between particle components (but without frictional viscosity which might cause entropy increments when present). Unfortunately, as far as we know, no equivalence was proven between Kain's equations and the two-fluid Carter's formalism for two fluids interacting just through spacetime coupling. In order to close this gap, we show in Appendix \ref{appendix3} how both formalisms are completely equivalent.

Another widespread formalism to deal with DM inside NSs considers microscopic interactions between baryon and DM degrees of freedom through beyond-the-standard-model channels (see, e.g., \cite{Thakur:2024btu,Sen:2024yim,Lopes:2024ixl,Kumar:2025ytm,Kumar:2025cro} and references therein). A strong weakness of this approach is that they assume a fixed value of the DM Fermi momentum in order to remain within the standard one-fluid approach, which is far more easily manipulated numerically compared to the two-fluid equations for purely gravitational interactions. Besides, this one-fluid approach requires an explicit composition and equilibrium constraint since the DM Fermi momentum must vary within the star from the stellar center to the surface. Recently, Ref. \cite{Issifu:2026ehm} proposed a partial solution to this consistency issue by adding an additional DM mediator at TeV energies. This allows us to have varying DM particle densities inside the star by just fixing the DM fraction locally, i.e. the DM chemical potential can be written in terms of the baryonic one, thus still working within the one-fluid formalism. 

Interestingly, there is a more generic formalism that shares some of the physical features of the above two approaches to deal with DM in NS interiors, which could be called {\it the interacting-fluid approach}. This was originally proposed by T. Kodama and M. Yamada \cite{1972PThPh..47..444K} in 1972 for nuclear-matter systems and broadly aimed to generalize an earlier work of O. Klein \cite{Klein:1949fbf} (who derived a radial equation of just one chemical potential), but now extended to several particle species interacting within one perfect fluid\footnote{According to Ref. \cite{Misner:1973prb}, a fixed-composition closure advects the particle fractions, whereas a catalyzed-equilibrium closure lets the equilibrium composition vary with density, then all the present chemical potentials in the fluid in question can be fixed uniquely by two independent thermodynamic variables like baryon number density, $n_B$, and entropy density per baryon density, $s/n_B$, which is vanishing for cold NSs and cold DM as in the present work. In that sense, one can safely call these kinds of systems as one-component stars, which is the usual case of catalyzed NSs obtained from barotropic EoS.}.

A fluid may contain interacting components whether or not its chemical composition changes, like in explosive nuclear burning or pair production. For that scenario, the fluid's thermodynamic potential will depend upon the various particle chemical potentials ($\mu_i$) or their corresponding particle densities ($n_i$) if the pressure or energy density are taken as thermodynamic potentials, respectively. In contrast to one-component fluids, the chemical potentials for the different particle species cannot be fixed in terms of just $n_B$. It is then natural to call them multi-component fluids\footnote{We stress that all this reasoning always assumed just one energy-momentum tensor with the physical complexity of the various interaction channels just appearing when computing the thermodynamic potential and employing multicomponent thermodynamic relations. Later we will see that the interacting nature of our approach produces thermodynamic cross coupling between components. This restricts sizeably not only the radial stability, but also the thermodynamic stability of the TOV solutions.}.

It is the main goal of the present work to study the radial stability analysis of the formalism of Ref. \cite{Hajkarim:2024ecp} which relies on the works of Klein, Kodama and Yamada. The authors of Ref. \cite{Hajkarim:2024ecp} dubbed this framework as the {\it interacting-fluid approach}. It was used to model microscopic interactions between DM and baryon matter in NSs without requiring a fixed values of the dark Fermi momentum at the stellar interiors that break thermodynamic consistency. Instead, this interacting approach allows the particle chemical potentials to adjust locally according to the Klein-Kodama-Yamada equations also satisfying thermodynamic consistency. One immediate consequence is the presence of DM cores and halos. As it will become clear later, from now on we instead prefer to call this interacting hydrodynamic system {\it a multi-component fluid} since the formalism can be applied not only to dark NSs, but also to any other physical scenario where chemical equilibrium is {\it never} reached between the separate fluids. Since the dynamical stability against radial oscillations of stellar families presented in Ref. \cite{Hajkarim:2024ecp} was not explored yet, it becomes relevant to carefully derive the radial stability criterion for multi-component compact stars.

In this paper, we develop the required extension of the original Chandrasekhar's formalism of one-component fluid NSs \cite{Chandrasekhar:1964zza,Chandrasekhar:1964zz} to the multi-component case and identify which hydrodynamic quantities carry the non-trivial modifications for this non-chemically-equilibrated situation. As expected from the multi-component TOV equations, where the stellar radius of one component might end inside the larger radius of another component, we will find that the presence of several chemical potentials in the fluid modifies fundamentally the adiabatic index which is physically similar but far more generic than the case of a frozen composition in simple fluids \cite{Ghosh:2024auj,Canullan-Pascual:2024jsu}.

The paper is organized as follows. In Sec. \ref{sec:2} we briefly summarize the usual way to determine one-component EoS, the stellar structure and dynamical stability of one-component NSs, i.e. the barotropic case. Section \ref{sec:3} has the purpose of generalizing the previous formalism to the multicomponent case, in particular, the two-component non-barotropic EoS situation. Then, we highlight similarities and differences between our formalism against the well-known two-fluid formalism usually employed for NSs admixed with DM. Besides, we discuss a relevant technique for computational efficiency to more quickly obtain the maximal-stability curves. Our novel formalism is applied to a toy model for DM admixed NSs in Sec. \ref{sec:4} for a two-component gas of neutrons and dark fermions for different dark masses and couplings. We also discuss the important relation with the frozen adiabatic indices in one-component NSs which violate the turning-point criterion due to the non-trivial composition of the EoS. Section \ref{sec:5} presents our summary and points out scenarios where our novel formalism might be applied away from DM studies. And, finally, we show several Appendices \ref{appendix1}, \ref{appendix2}, \ref{appendix3} and \ref{appendix5}, so as to clarify several aspects of our formalism, while comparing with previous analyses, as well as the numerical methods used.

Throughout this work, we use natural units $\hbar=c=1$ for the reduced Planck's constant $\hbar$ and speed of light $c$. This renders Newton's gravitational constant to be written in GeV units. In Appendix \ref{appendix4} we display the relation between thermodynamic and astrophysical quantities in GeV, but now in terms of their dimensionless counterparts employed for computational efficiency.

%%%%%%%%%%%%%%%%%%%%%%%%%%%%%%%%%%%%%%%%%%%%%%
\section{Review of One-component Fluids}
\label{sec:2}
%%%%%%%%%%%%%%%%%%%%%%%%%%%%%%%%%%%%%%%%%%%%%%

%%%%%%%%%%%%%%%%%%%%
\subsection{THERMODYNAMICS}

A one-component system has only one independent chemical potential $\mu_1$ (with corresponding particle density $n_1$) satisfying the first law of thermodynamics \cite{Shapiro:1983du}
\begin{equation}
    d\left( \frac{\epsilon}{n_1} \right) = - P d \left( \frac{1}{n_1} \right) + T d \left( \frac{s}{n_1}\right),
\end{equation}
where $P$ is the total pressure and $\epsilon$ the total energy density. In the present work, we will always consider cold compact stars, i.e. $s/n_1=0$. Since baryon number is a global Noether conserved charge of QCD \cite{Schaffner-Bielich:2020psc}, it is common in NS calculations to consider the independent chemical potential to be the baryochemical potential $\mu_B$, i.e. $\mu_1 \to \mu_B$ with corresponding baryon density $n_1 \to n_B$. Interestingly, this is true even if the system has many particle species since the stellar conditions of electric neutrality and weak equilibrium reduce the number of chemical potentials to just $\mu_B$. This case produces the so-called barotropic EoS, where one can take $\epsilon=\epsilon(n_B)$ as thermodynamic potential or equivalently $P=P(\mu_B)$ depending on the model. For instance, if one considers $\epsilon (n_B)$ as the thermodynamic potential, then the pressure is \cite{Glendenning:2000}
\begin{equation}
P=n^2_B\frac{d}{dn_B}\left(\frac{\epsilon}{n_B}\right),
\end{equation}
where it is assumed that one can derive microscopically $\epsilon=\epsilon(n_B)$. If, on the other hand, one knows $P(\mu_B)$, then the energy density is constructed from the thermodynamic relation $\epsilon=-P+\mu_B n_B$, where $n_B=dP/d\mu_B$.

%%%%%%%%%%%%%%%%%%%%%%%%%%%%%%%%%%%%%%%%%%%%%%%%%%%%%%%%%%%%%%%%
\subsection{ONE-COMPONENT STELLAR STRUCTURE}

After computing the barotropic EoS, one can model the NS interior as being static and spherically symmetric having the spacetime Schwarzschild-like line element \cite{Glendenning:2000}
\begin{equation}
 ds^2 = -e^{\nu(r)} d t^2 + e^{\lambda(r)}d r^2 +r^2 (d\theta^2 +\sin^2\theta d\phi^2),
\end{equation}
where $\nu$ and $\lambda$ are the temporal and spatial metric functions, respectively. The matter content is introduced through the energy-momentum tensor for a perfect fluid
\begin{equation}
T^{\mu\nu}=(P+\epsilon)u^{\mu} u^{\nu} +Pg^{\mu\nu},
\end{equation}
where $u^{\mu}$ is the four-velocity of a local volume element and $g^{\mu\nu}$ the metric tensor. By using Einstein's field equations, one gets the TOV equations \cite{Glendenning:2000} that determine the stellar structure. They are conventionally written as
\begin{eqnarray}
\frac{dP}{dr} &=& -G \frac{ ( \epsilon(r) + P(r)) \left(\mathcal{M}(r) + 4\pi r^3 P(r) \right)}{r \left( r - 2 G \mathcal{M}(r) \right)}\,, \label{eq:TOV_pressure}
\end{eqnarray}
and
\begin{eqnarray}
\frac{d\mathcal{M}}{dr} &=& 4\pi r^2 \epsilon(r)\, \label{eq:TOV_mass}  ,
\end{eqnarray}
 where $\mathcal{M}(r)$ is the mass enclosed within radius $r$. As usual, the integration starts at the stellar center $r=0$ for a central energy density $\epsilon(r=0)\equiv\epsilon_c$ and null gravitational mass $\mathcal{M}(r=0)\equiv 0$ until the pressure becomes zero at $r=R$, i.e. $P(r=R)=0$. Evaluating $\mathcal{M}$ at $r=R$ gives us the total gravitational mass $M$. All this procedure yields the mass-radius relation for a given EoS.
 
Alternatively to this procedure, one can instead employ the conservation of the energy-momentum tensor $\nabla_{\mu} T^{\mu\nu} = 0$, which connects the TOV equation for the pressure to the temporal metric function as
\begin{eqnarray}
\frac{dP}{dr} &=& -\frac{1}{2}\left( \epsilon(r) + P(r) \right) \frac{d\nu}{dr}\,, \label{eq:TOV_press2}
\end{eqnarray}
where
\begin{eqnarray}
\label{eq:nu-diff}
\frac{d\nu}{dr} = 2\frac{ G \left(\mathcal{M}(r) + 4\pi r^3 P(r) \right)}{r \left( r - 2 G \mathcal{M}(r) \right)}\,.
\end{eqnarray}
By using $(\epsilon+P)/n_B=\mu_B$, $P(r)=P(\mu_B(r))$, and $n_B=n_B(r)$, one obtains \cite{Shapiro:1983du,Glendenning:2000}
\begin{eqnarray}
\label{eq:mu-diff}
\frac{d\mu_B}{dr} = -\frac{\mu_B(r)}{2} \frac{d\nu}{dr}\,,
\end{eqnarray}
which integrated yields the famous Klein's law \cite{Klein:1949fbf,1972PThPh..47..444K,Glendenning:2000}
\begin{eqnarray}
\label{eq:klein}
\mu_B(r)e^{\nu(r)/2} = \text{constant}.
\end{eqnarray}
Within this approach, one does not need to compute $P=P(\epsilon)$, but just to know $P=P(\mu_B)$ and $\epsilon=\epsilon(\mu_B)$ obtained, for instance, directly from a grand partition function. The integration would start at the center with at central baryochemical potential $\mu_B(r=0)\equiv \mu_{B,c}$ until the surface is reached when $\mu_B$ reaches its minimal value. Notice that one needs to also integrate $\nu(r)$ since it contains information on the EoS and $\mathcal{M}$. Besides, since there is no explicit constraint of its values at $r=0$, we follow the choice of Ref. \cite{Glendenning:2000} to put $\nu(r=0)=0$ without loss of generality since any other central value gives the same result for the mass-radius relation.

%%%%%%%%%%%%%%%%%%%%%%%%%%%%%%%%%%%%%%%%%%%%%%%
\subsection{STATIC STABILITY CRITERIA: THE TURNING-POINT METHOD}

Apart from the BTM method \cite{1966ApJ...145..505B} to determine stable configurations by looking at the behavior of the mass-radius relations, it was also realized \cite{1965gtgc.book.....H} that one might compute the extrema (maxima or minima) of the gravitational mass and the conserved charges present in the compact star. Since the global electric charge is zero due to the stellar condition of electric neutrality, the only remaining one is the baryon number $N_B$ \cite{Glendenning:2000} calculable from
\begin{equation}
    N_B= 4\pi \int^R_0 \left( 1- \frac{2G\mathcal{M}(r)}{r} \right)^{-1/2}r^2 n_B (r) dr.
\end{equation}

This technique of computing the extrema of $M$ and $N_B$ to find stable and unstable configurations is called {\it the turning-point method}\footnote{A similar criterion exists for rotating NSs \cite{Friedman:1988er}, where finding the extrema of the $M$-$\epsilon_c$ relations (for a fixed angular momentum) becomes a sufficient condition (not a necessary one as in static NSs) to identify the onset of secular instability.}. It was proved in Ref. \cite{1965gtgc.book.....H} that it works for static compact stars requiring just the knowledge of the $M$-$\epsilon_c$ and $N_B$-$\epsilon_c$ relations. Here, we provide a simplified proof for the purpose of physical clarity instead of their generic derivation.

According to Ref. \cite{Weinberg:1972kfs}, the gravitational mass $M$ of a particular stellar configuration in complete chemical equilibrium is {\it stationary} with respect to small variations of $\epsilon(r)$ when $N_B$ is left unchanged. Then, the (hydrostatic) equilibrium is (dynamically) stable if and only if $M$ is a minimum against all such variations.
One can prove \cite{Weinberg:1972kfs} that this is true using the variational principle and Lagrange multipliers to get ($\lambda$ being a constant)
\begin{equation}
  \delta M - \lambda\,\delta N_B = 0. 
  \label{eq:varP}
\end{equation}
Usually this result is used when $M$ and $N_B$ are 1-parameter sequences of $\epsilon_c$, i.e. $M=M(\varepsilon_c)$ and $ N_B=N_B(\varepsilon_c)$, then yielding
\begin{align}
  \left(\frac{d M}{d\varepsilon_c}\right)\delta\varepsilon_c
  - \lambda \left(\frac{d N_B}{d\varepsilon_c}\right)\delta\varepsilon_c &= 0,\\
  \left(\frac{d M}{d\varepsilon_c}
  - \lambda\frac{d N_B}{d\varepsilon_c}\right)\delta\varepsilon_c &= 0.
\end{align}
This vanishing condition with $\delta\varepsilon_c\neq 0$ only gives $dM/d\varepsilon_c=\lambda\,dN_B/d\varepsilon_c$ with $\lambda=\mu_B^\infty\neq0$ (the redshifted chemical potential, see Appendix \ref{appendix4}). Then, the simultaneous vanishing
\begin{equation}
  \frac{d M}{d\varepsilon_c}=0\ \Longleftrightarrow\ \frac{d N_B}{d\varepsilon_c}=0
\end{equation}
follows from the first law of thermodynamics, $dM=\mu_B^\infty dN_B$, along the equilibrium sequence. However, for the purposes of the present work, one can employ Eq. (\ref{eq:varP}) to directly related it with the one-component (barotropic) nature of $P(\mu_B)$ with central values of $\mu_c\equiv\mu_{B,c}$, i.e. $M=M(\mu_{c})$ and $N_B=N_B(\mu_{c})$ since there is also a one-to-one correspondence between $\mu_{c}$ and $\epsilon_c$. Then Eq. (\ref{eq:varP}) becomes
\begin{align}
  \left(\frac{dM}{d\mu_{c}}\right)\delta\mu_{c}
  - \lambda \left(\frac{\partial N_B}{\partial\mu_{c}}\right)\delta\mu_{c} &= 0,\\
  \left(\frac{\partial M}{\partial\mu_{c}}
  - \lambda\frac{\partial N_B}{\partial\mu_{c}}\right)\delta\mu_{c} &= 0,
\end{align}
then yielding the following less known result. Again, the mutual implication
\begin{equation}
  \frac{d M}{d\mu_{c}}=0\ \Longleftrightarrow\ \frac{d N_B}{d\mu_{c}}=0,
  \label{eq:extMU1}
\end{equation}
comes from the first law $dM=\mu_B^\infty dN_B$ with $\mu_B^\infty\neq0$.
A comment connecting this one-component turning-point method compared to a different version usually employed for two-fluid stars but which also works in the one-fluid limit is in order. Kain \cite{Kain:2021hpk} proposed to compute instead of $N_B$, the total number of baryonic fluid elements $N^*_B$ using the fluid density $n^*_B$ obtained from 
\begin{equation}
n^{*}_B \propto \exp \left(\int \frac{d\epsilon}{\epsilon+P} \right) = C\times \frac{\epsilon+P}{\mu_B}\propto n_B,
\label{eq:fluidD}
\end{equation}
for some constant $C$, i.e. both densities are proportional and their extrema coincide identically. It is compelling that this additional method fully agrees with results using Eq. (\ref{eq:extMU1}).
%%%%%%%%%%%%%%%%%%%%%%%%%%%%%%%%%%%%%%%%%5%%%%%%%%%%%%%%%%%%%%%
\subsection{ADIABATIC RADIAL OSCILLATIONS}

S. Chandrasekhar \cite{Chandrasekhar:1964zza,Chandrasekhar:1964zz} derived a Sturm-Liouville problem when studying the general-relativistic infinitesimal radial oscillations of compact stars. Here we just sketch the main points related to his derivation to be extended to the multi-component derivation in the next section. He started by radially disturbing the stellar configuration while keeping spherical symmetry from an Eulerian approach. This implies the metric and energy-momentum tensor to be Eulerian disturbed as
\begin{equation}
g^{\mu\nu}=g_{0}^{\mu\nu}+\delta g^{\mu\nu}~~{\rm and}~~T^{\mu\nu}=
T^{\mu\nu}_{0}+\delta T^{\mu\nu},
\end{equation}
where the subscript `$0$' indicate the background (equilibrium) quantities obtained after solving the TOV equations. From now on, every quantity having this zero subscript means TOV equilibrium. Being more specific,
\begin{eqnarray}
\nu=\nu_0+\delta \nu,\hspace{1cm}  \lambda=\lambda_0+\delta \lambda,\\
P=P_0+\delta P,\hspace{1cm}  \epsilon=\epsilon_0+\delta \epsilon.
\end{eqnarray}
A crucial point to be realized at this point is that the present one-fluid $T^{\mu\nu}_0$ has only one four-velocity, thus implying a unique Lagrangian displacement $\xi (r)$. Then, by combining all these perturbations, one arrives to the Eulerian radial perturbation for the energy density as
\begin{equation}
  \delta \epsilon
  = -\xi\,\frac{d\epsilon_0}{dr}
  - (P_0+\epsilon_0)\,\frac{e^{\nu_0/2}}{r^{2}}\,
  \frac{\partial}{\partial r}\!\left(r^{2}\ e^{-\nu_0/2}\,\xi\right).
\end{equation}
In order to be consistent with the one-component nature of the thermodynamic potential $P(\mu_B)$ for the conservation of baryon charge, it is natural to expect that the associated 4-current is conserved in a covariant manner
\begin{equation}
\nabla_\mu \mathcal{N}^\mu=0,~~{\rm with}~~ \mathcal{N^{\mu}}=n_B u^\mu,
\end{equation}
where again one can notice the presence of the same four-velocity present in the energy-momentum tensor. Analogously, the Eulerian radial perturbation might induce $\mathcal{N}^{\mu}=\mathcal{N}^{\mu}_0+\delta \mathcal{N}^{\mu}$ or, equivalently, $n_B=n_{0,B}+\delta n_B$. Then, the Eulerian baryon density perturbation is
\begin{equation}
  \delta n_B
  = -\xi\,\frac{dn_{B,0}}{dr}
  - n_{B,0} \frac{e^{\nu_0/2}}{r^{2}}\,
  \frac{\partial}{\partial r}\!\left(r^{2} e^{-\nu_0/2} \xi \right).
\end{equation}
In order to derive the Eulerian pressure displacement $\delta P$, Chandrasekhar in his seminal works assumed that one can do that in a generic manner by employing a non-barotropic EoS (although with just one conserved charge) as $P(\epsilon,n_B)$, then implying $n_B(\epsilon,P)$ to therefore yield (with $\Delta$ as the Lagrangian perturbation of a quantity)
\begin{equation}
  \Delta n_B = \left(\frac{\partial n_B}{\partial P}\right)_\epsilon\,\Delta P + \left(\frac{\partial n_B}{\partial \epsilon}\right)_{P}\,\Delta \epsilon,
\end{equation}
which gives the Eulerian pressure perturbation as
\begin{equation}
  \delta P
  =
  -\xi\,\frac{dP_0}{d r}
  - \Gamma\,P_0\,\frac{e^{\nu_0/2}}{r^{2}}\,
  \frac{\partial}{\partial r}\!\left(r^{2}e^{-\nu_0/2}\xi\right),
  \label{eq:pressSecII}
\end{equation}
keeping in mind the relation between Eulerian and Lagrangian displacements of a quantity $X$ is $\Delta X= \delta X + \xi ({dX_0}/{dr})$. Importantly, calculating this $\delta P$ introduces the natural appearance of the so-called adiabatic index $\Gamma$ being defined in local Lagrangian displacements as
\begin{equation}
  \Gamma= \left(1+\frac{\epsilon_0}{P_0}\right)\left(\frac{\Delta P}{\Delta \epsilon}\right).
  \label{eq:AdiaIndex}
\end{equation}
It is common to extract the speed of sound from this definition as $c^2_s=\Delta P / \Delta \epsilon$. Notice that the two Lagrangian perturbations are not independent once the EoS and the perturbative constraint are fixed. For instance, frozen particle fractions $Y_i \equiv n_i/n_B=$ constant (for the $i$ particle) \cite{Ghosh:2024auj,Canullan-Pascual:2024jsu} forces us to calculate the squared speed of sound through $c_s^2=(\partial P/\partial\epsilon)_{\left\{ Y_i \right\}}$, i.e. along the specified thermodynamic path, where all the set of $\left\{ Y_i \right\}$ are constant. Besides, notice that in the barotropic limit $P(n_B)$ this equation reduces to the following well-known result (dismissing the 0 subscripts and using first law of thermodynamics\footnote{A word of caution is in order here. Forgetting about the cold limit for a moment, using a non-barotropic EoS means that the thermodynamic potential might be $P=P(\mu_B, T)$, i.e. a non-zero thermal contribution. In this way, one can use thermodynamic relations to get Chandrasekhar's $P=P(\epsilon,n_B)$ or, equivalently, $P=P(n_B, s)$, with $s$ as the entropy density implying a Gibbs-Duhem relation of the form $\epsilon+P=\mu_B n_B + T s$. Remembering the fact that our oscillations are adiabatic would mean that entropy is conserved in the same way as baryon number, then yielding $\nabla_\mu (s u^\mu)=0$ which, combined with baryon conservation yields $s/n_B$=constant. In that sense, our Eq. \eqref{eq:AdiaIndex} could be more properly written as 
\begin{equation}
  \Gamma= \left(1+\frac{\epsilon}{P}\right)\left(\frac{\Delta P}{\Delta \epsilon}\right)_{s/n_B},
  \label{eq:AdiaIndex2}
\end{equation}
which reduces to Eq. \eqref{eq:AdiaIndex} with $s/n_B=0$ for cold matter.} $d\epsilon=[(\epsilon+P)/n_B] dn_B$)
\begin{equation}
  \Gamma= \left(\frac{\epsilon+P}{P}\right)\left(\frac{dP}{d\epsilon}\right)=\frac{n_B}{P}\,\frac{dP}{d n_B}
  = \frac{d\ln P}{d\ln n_B}.
\end{equation}

Then, after substituting the Eulerian displacements $\delta P$, $\delta \epsilon$ and $\delta n_B$ into the perturbed Einstein equation $\delta G^{\mu\nu}=8\pi G~\delta T^{\mu\nu}$ (with $G^{\mu\nu}$ as the Einstein tensor), one gets a wave equation which, after applying separation of variables to the temporal part, yields the equation of motion for adiabatic pulsations of an infinitesimal Lagrangian displacement $\Delta r (r,t)=e^{\nu/2} a_n(r)e^{i\omega_n t}/r^2$ (see Ref. \cite{1966ApJ...145..505B} for details on $\Pi$, $Q$ and $W$) through the eigenvalue problem
\begin{equation}
\frac{d}{dr}\left(\Pi (r) \frac{d a_n}{dr}\right)+(Q(r)+\omega^{2}_n W(r))a_n=0,
\end{equation}
where $a_n(r)$ (for the $n$th mode) is the normal-mode amplitude, $\omega^2_n$ the oscillatory squared eigenfrequencies and $n=0$ represents the fundamental (nodeless) mode.

Before going into details on how to solve this pulsation equation (postponed to the end of Sec. \ref{sec:3}), we point out the relation between the one-component $P(\mu_B)$ and the TOV equations for $\mu_B(r)$ and $\nu(r)$ with the Eulerian displacement $\delta n_B$ taking account the thermodynamic relation $\Delta n_B=(\partial n_B / \partial \mu_B) \Delta \mu_B$, where an Eulerian displacement for the chemical potential would be
\begin{equation}
\hspace{-0.2cm}\delta \mu_B=-\xi\frac{d \mu_{B,0}}{dr}-
n_{B,0} \frac{\partial \mu_{B,0}}{\partial n_{B,0}}\frac{e^{\nu_0/2}}{r^{2}}\,
  \frac{\partial}{\partial r}\!\left(r^{2} e^{-\nu_0/2} \xi \right).
\end{equation}
Besides, for the barotropic case, $\Delta \mu_B$ is related to $\Delta P$ by $\Delta P=(\partial P / \partial \mu_B) \Delta \mu_B$. Then, after some algebra, one gets the same equation for $\delta P$ in Eq. (\ref{eq:pressSecII}) but now $\Gamma$ is 
\begin{equation}
\Gamma (\mu_B)= \frac{n_B (\mu_B)}{P(\mu_B)}\frac{(d P / d \mu_B)}{(d n_B /d \mu_B )},
\end{equation}
i.e. an implicit derivative. It is worth to notice that we could have arrived at the same result starting from Eq. (\ref{eq:AdiaIndex}) which is a far more generic result for one-fluid stars. The reader must keep in mind that even for this one-component case, the adiabatic index depends upon the microphysical situation when the system is disturbed from hydrostatic equilibrium since $\Gamma$ physically is the matter response function to external perturbations.

%%%%%%%%%%%%%%%%%%%%%%%%%%%%%%%%%%%%%%%%%%%%%%%%%%%%%%%%%%%%%%%%%
\section{Multicomponent Fluids}
  \label{sec:3}
%%%%%%%%%%%%%%%%%%%%%%%%%%%%%%%%%%%%%%%%%%%%%%%%%%%%%%%%%%%%%%%

%%%%%%%%%%%%%%%%%%%%%%%%%%%%%%%%%%%%%%%%%%%%%%%%%%%%%%%
\subsection{OUT-OF-CHEMICAL-EQUILIBRIUM THERMODYNAMICS}

As discussed in the Introduction, interacting multi-component fluids consider several particle species with their own chemical potentials without any relation between each other in full marked contrast to the standard stellar conditions of electric neutrality and beta equilibrium that relate the particle chemical potentials. From now on, we will make our treatment generic and not specify if one of the chemical potentials represent the typical baryonic one (although in practice one of them will be that representing ordinary matter when admixed with DM in Sec. \ref{sec:4}). Now, assuming that the thermodynamic potential is the pressure $P(\mu_1,~...,~\mu_\alpha)$, i.e. dependent on the $\alpha$ particle species, the Gibbs-Duhem relation is \cite{Schaffner-Bielich:2020psc}
\begin{equation}
\label{eq:energyMulti}
\epsilon (\mu_1,\mu_2,~...,~\mu_\alpha)=-P(\mu_1,\mu_2,~...,~\mu_\alpha)+\sum_{i=1}^{\alpha}\mu_i n_i,
\end{equation}
where $n_i=(\partial P/\partial \mu_i)_{j\neq i}$. Of course, one can also employ the energy density in terms of the particle densities as thermodynamic potential, i.e. $\epsilon(n_1,~...,~n_\alpha)$ and construct the pressure after some manipulations to give
\begin{equation}
P=\sum^\alpha_{i=1} n^2_i \frac{\partial}{\partial n_i}\left(\frac{\epsilon(\left\lbrace n_i \right\rbrace)}{n_i}\right)+(\alpha-1)\epsilon.
\end{equation}
One is free to choose any of these thermodynamic potentials depending on the microphysical model at hand which is obtained from a Hamiltonian (Lagrangian) theory or a phenomenological model.

%%%%%%%%%%%%%%%%%%%%%%%%%%%%%%%%%%%%%%%%%%%%%%%%%%%%%%%%%%%%%%%%%%%%%%
\subsection{MODIFIED TOV EQUATIONS FOR SEVERAL CONSERVED NOETHER CHARGES}

If multiple matter components exist within a one-fluid system, the conservation of the corresponding total energy-momentum tensor, $\nabla_{\mu} T^{\mu\nu}=0$, ensures hydrostatic equilibrium across the entire multicomponent mixture with mutual interactions effectively described through a one-fluid set of thermodynamic variables \cite{Hajkarim:2024ecp}.

When these components are internally interacting (exchanging energy and momentum) inside the unique perfect fluid, one has the schematic separation of terms inside the total energy-momentum tensor like
\begin{equation}
T^{\mu\nu} \equiv \sum^{\alpha}_{i=1} T^{\mu\nu}_{i} + T^{\mu\nu}_{\rm int}=(P+\epsilon)u^{\mu} u^{\nu} +Pg^{\mu\nu},
\end{equation}
where the terms $T^{\mu\nu}_i$ represent the kinetic term of each component while $T^{\mu\nu}_{\rm int}$ represents the interacting terms between all the components. For the simplest case of two components ($\mu_1$ and $\mu_2$), this separation can be translated to the total pressure to yield \cite{Leung:2022wcf}
\begin{equation}
P(\mu_1,\mu_2)\equiv  P_{1}(\mu_1) + P_{2}(\mu_2) + P_{\rm int}(\mu_1,\mu_2),
\label{eq:totP}
\end{equation}
where the total energy density is obtained from Eq. (\ref{eq:energyMulti}). Besides, one can see from Eq. (\ref{eq:totP}) that $n_i=(\partial P/\partial \mu_i)_{i\neq j}=n_i(\left\{ \mu_i \right \})$, i.e. the interacting particle densities depend on both chemical potentials. We will see in Sec. \ref{sec:4} that this framework accommodates scenarios where DM impacts the visible matter’s thermodynamics, altering different chemical potential profiles and modifying the resulting stellar structure without the need of adding another fluid.

Returning to the conservation of $T^{\mu\nu}$ to derive the structure equations, the reader can easily realize that deriving these equations does not need a knowledge of the EoS but just when one attempts to solve them. In that sense, the multicomponent TOV equations for the pressure and gravitational mass are the same as for one-component systems. However, a fundamental technical difficulty appears: one cannot express $P=P(\epsilon)$ anymore since pressure and energy density are now functions of $\alpha$ variables. Thus, it is impossible to get a one-to-one correspondence between these two quantities. Kodama and Yamada faced this difficulty as early as 1972 and proposed to solve instead the radial profiles of each particle chemical potential associated now to a global Noether charge $N_\alpha$. They arrived to the set of equations \cite{1972PThPh..47..444K} \footnote{Notice that the total energy--momentum conservation gives only $\sum_i n_i(\mu_i'+\tfrac12\mu_i\nu')=0$ (obtained after replacing $P'=\sum_i n_i \mu'_i$ and $\epsilon+P=\sum_i n_i \mu_i$ into the pressure TOV equation $P'=-(\epsilon+P)\nu'/2$), while the separate equations $d\mu_i/dr$ are the additional statement that every species is in diffusive equilibrium, i.e. $\mu_ie^{\nu/2}=$const. In fact, they are exactly the Euler--Lagrange equations of ``$M$ stationary at fixed $N_1,\dots,N_\alpha$''.}
\begin{eqnarray}
&&\frac{d\mu_i}{dr} = -\frac{\mu_i(r)}{2} \frac{d\nu}{dr}\, , \hspace{1cm} i=1,...,\alpha,
\label{eq:anagTOV1}\\
&&\frac{d\nu}{dr} = 2\frac{ G \left(\mathcal{M}(r) + 4\pi r^3 P(r) \right)}{r \left( r - 2 G \mathcal{M}(r) \right)}\, ,
\label{eq:anagTOV2} \\
&&\frac{d\mathcal{M}}{dr} = 4\pi r^2 \epsilon(r)\, \label{eq:TOV_mass2} ,
\end{eqnarray}
 where $P(r)=P(\mu_1(r),...,\mu_\alpha(r))$ and the same for the energy density. Notice that when the interaction term is absent in the case of two components, i.e. $P_{\rm int}=\epsilon_{\rm int}=0$, each species still affects the other through the shared spacetime curvature, as occurs in the usual two-fluid approach \cite{Kain:2020zjs}. This happens because in that approach, both components are interacting just gravitationally through two separate energy-momentum tensors, $T^{\mu\nu}_X=(\epsilon_X+P_X)u^{\mu}_X u^{\nu}_X+P_X g^{\mu\nu}$ (with the total contribution being $T^{\mu\nu}=\sum_{X=1,2} T^{\mu\nu}_X$), each having their independent 4-velocities $u^{\mu}_X$ embodying the fact that each fluid moves independently when subject to any external perturbation \cite{Kain:2020zjs,Kain:2021hpk}. 

Thus, in our multicomponent approach, absent interactions just redefine the total pressure and energy densities as $\epsilon\equiv\sum_{X=1,2} \epsilon_X$ and $P\equiv\sum_{X=1,2} P_X$ if one puts $u^{\mu}_{X=1}= u^{\mu}_{X=2}\equiv u^{\mu}$. It is worth mentioning that this subtlety has led to different treatments in the literature\footnote{For instance, by following the original Oppenheimer-Volkoff procedure, Refs. \cite{Ivanytskyi:2019wxd,Gresham:2018rqo} derived the two-fluid TOV equations from a one-fluid $T^{\mu\nu}$ having a unique four-velocity and just separating $P=P_1+P_2$ and $\epsilon=\epsilon_1+\epsilon_2$. This is inconsistent with the physical picture of two independent fluids having different velocities interacting only through spacetime curvature.}. Thus, the whole formalism of an ordinary fluid with noninteracting components and a unique $u^{\mu}$ represents the locked comoving limit of the two-fluid approach.

A notorious consequence of this multi-component approach is that the stellar interiors may have several radii, corresponding to the case when one of the chemical potentials, $\mu_\alpha$, reaches its minimal value, while the other chemical potentials are still approaching their corresponding ones until the total pressure vanishes. One can see that this is qualitatively similar to the multiple-fluid formalism, where several radii are present at the stellar interior when each fluid pressure goes to zero independently until all of them are zero \cite{Kain:2020zjs,Kain:2021hpk}.

A final comment is in order connected to the modified TOVs for the chemical potentials. In the case of two components, it is easy to prove from Eq. \eqref{eq:anagTOV1} that
\begin{equation}
\frac{\mu_1(r)}{\mu_2(r)}=\frac{\mu_1(0)}{\mu_2(0)}\equiv\frac{\mu_{1,c}}{\mu_{2,c}}={\rm constant}=\mathcal{C}.
\label{eq:chemfrac}
\end{equation}
Another simpler way to deduce this relation is through the generalization of Klein's law in Eq.~\eqref{eq:klein}, i.e.\ $\mu_i (r)e^{\nu(r)/2}$ = constant for the $i$ particle species, as found originally by Kodama-Yamada \cite{1972PThPh..47..444K}. In that sense, one can call Eq.~\eqref{eq:chemfrac} a Klein trajectory. This means one matter component (say the central chemical potential $\mu_{1,c}$) distributes inside the star depending on the distribution of the other (say $\mu_{2,c}$), even without being in chemical equilibrium. Besides, this relation does not lead to any singularity since their minimal values are finite for NS and self-bound matter \cite{Schaffner-Bielich:2020psc}.

One might be tempted to claim that Eq. \eqref{eq:chemfrac} could be used to simplify the two-component problem into a one-component by putting $\mu_2(r)=\mu_1(r)/\mathcal{C}$ into the modified TOV equations. Although this is valid reduction of the background integration for a pair of central chemical potentials satisfying ${\mu_{1,c}}/{\mu_{2,c}} = {\mu_1(0)}/{\mu_2(0)}=\mathcal{C}$ from the center to the stellar surface according to Eq. \eqref{eq:chemfrac}, in general, different chemical-potential ratios end at a different radii for different Klein trajectories, thus not allowing us to have a generic proportionality between chemical potentials to simplify the modified TOV Eqs. \eqref{eq:anagTOV1}-\eqref{eq:anagTOV2}. 

Besides, Eq. \eqref{eq:chemfrac} does not imply the corresponding particle densities to satisfy $n_1/n_2=$constant, which might be taken as an additional ingredient if imposed rather than a property of the multicomponent formalism. For instance, Ref. \cite{Issifu:2026ehm} computed an EoS considering interaction between ordinary and dark matter particles (similar to our approach up to this point), but they also fixed locally $n_1/n_2$ to recover thermodynamic consistency which in turn allows $\mu_2=\mu_2(\mu_1)$, thus reducing their formalism to be one-component again. In that sense, it serves to connect both chemical potentials similar to a beta-equilibrium condition, but forcing the chemical potentials to end at the same radius inside the stars, thus in marked difference than our multi-component approach.

%%%%%%%%%%%%%%%%%%%%%%%%%%%%%%%%%%%%%%%%%%%%%%%%%%%%%
\subsection{THE GENERALIZED TURNING-POINT METHOD FOR TWO CONSERVED CHARGES}
 
The case of one-component compact stars considers the baryon number as unique conserved Noether charge. Now, following Kodama and Yamada~\cite{1972PThPh..47..444K}, we can associate an arbitrary number of conserved charges to the particle chemical potentials of each species. By doing that, it is natural to ask how the turning-point method is modified. Here we just derive the simplest case of two conserved charges for applications below in Sec. \ref{sec:4}, where we also highlight similarities with the two-fluid approach. The generalization to $\alpha$ components is straightforward.

By assuming our system has two components and then two independent chemical potentials (associated with a given particle species), we associate covariant conservation laws for each component ($i=1,2$) \cite{1972PThPh..47..444K}
\begin{equation}
\nabla_\mu \mathcal{N}^\mu_i=0,~~{\rm with}~~ \mathcal{N}^\mu_i=n_i u^\mu.
\label{eq:consL}
\end{equation}
Notice that both conservation laws are assumed to share the same four-velocity $u^\mu$, as should be since both quantities are conserved locally within each volume element. Apart from this physical reasoning, the assumption of equal four-velocities for each conservation law is also required to get a one-fluid energy-momentum tensor from which one can derive the Klein's equations for each chemical potential, as Kodama and Yamada did. See Sec. 9 of Ref. \cite{Andersson:2006nr} and Appendix \ref{appendix2} for a full derivation\footnote{In general, fully dynamical scenarios (like non-linear radial and non-radial oscillations, rotation, etc) might break this equal-velocity assumption by introducing the presence of drag forces which need efficient DM–neutron momentum exchange mechanisms being dominant during a drag timescale. However, this goes beyond the scope of the present work.}. 

By combining both laws, one can arrive at
\begin{equation}
u^\mu \nabla_\mu \ln \left(\frac{n_1}{n_2}\right)=0,~~{\rm or}~~\frac{n_1}{n_2}={\rm worldline~constant},
\label{eq:n1n2}
\end{equation}
thus requiring a fixed composition trajectory in the thermodynamic space due to the added conservation laws. Notice that this ratio is a Lagrangian invariant of every fluid element ($\Delta(n_1/n_2)=0$), and not a constant across the star, i.e. equilibrium interiors $n_1/n_2(r)$ vary with $r$.

Then, the total conserved charges for each component are
\begin{equation}
    N_i= 4\pi \int^{R_i}_0 \left( 1-\frac{2G\mathcal{M}(r)}{r}\right)^{-1/2} r^2 n_i (r) dr,
\end{equation}
where $R_i$ refers to the different radii where each $\mu_i$ reaches its minimum. It should kept in mind $n_i(r)=n_i(\mu_1(r),\mu_2(r))$, $\mathcal{M}(r)=\mathcal{M}(\mu_1(r),\mu_2(r))$, but $ N_i=  N_i(\mu_{1,c},\mu_{2,c})$ and $M=M(\mu_{1,c},\mu_{2,c})$.

Now, the generalized variational principle for compact stars \cite{1972PThPh..47..444K,Weinberg:1972kfs} made up of two components satisfies ($\lambda_1$ and $\lambda_2$ as Lagrange multipliers):
\begin{equation}
  \delta M - \lambda_1\,\delta N_1 - \lambda_2\,\delta N_2 = 0,
  \label{eq:Variat2}
\end{equation}
according to the first law of thermodynamics $\delta\epsilon=\mu_1 \delta n_1+\mu_2 \delta n_2$ to be valid locally. Besides, one can identify macroscopically $M\sim \epsilon$, $\lambda_i \sim \mu_i$ and $N_i\sim n_i$. Then, demanding that $\delta N_1=0$ and $\delta N_2=0$ simultaneously gives $\delta M =0$. These statements for $N_1$ and $N_2$ imply (for $\delta\mu_1\neq 0$ and $\delta\mu_2\neq 0$, where from now on $\mu_i$ mean their central values):
\begin{equation}
  \delta  N_1= \left(\frac{\partial N_1}{\partial\mu_1}\right)_{\mu_2}\delta\mu_1
  + \left(\frac{\partial N_1}{\partial\mu_2}\right)_{\mu_1}\delta\mu_2
  = 0,
\end{equation}
\begin{equation}
  \delta N_2= \left(\frac{\partial N_2}{\partial\mu_1}\right)_{\mu_2}\delta\mu_1
  + \left(\frac{\partial N_2}{\partial\mu_2}\right)_{\mu_1}\delta\mu_2
  = 0.
\end{equation}
One can write both equations in matrix form as (from now on we omit the variables kept constant)
\begin{equation}
\begin{pmatrix}\delta N_1\\ \delta N_2 \end{pmatrix}=
  \begin{pmatrix}
    {\partial N_1}/{\partial \mu_1} & {\partial N_1}/{\partial \mu_2}\\
    {\partial N_2}/{\partial \mu_1} & {\partial N_2}/{\partial \mu_2}
  \end{pmatrix}
  \begin{pmatrix}\delta \mu_1\\ \delta \mu_2\end{pmatrix}
  =
  \begin{pmatrix}0\\0\end{pmatrix},
\end{equation}
or more compactly
\begin{equation}
\delta {\bf N}= J_N~\delta \boldsymbol{\mu} = \boldsymbol{0},
\label{eq:DeltaN0}
\end{equation}
where $ J_N$ is the Jacobian of the transformation. These equations have non-trivial solutions $\delta \mu_i \neq 0$ if and only if det[$ J_N$]=0. Thus, the condition for a common charge-preserving tangent in chemical-potential space becomes
\begin{equation}
{\rm det}~[J_N]=\frac{\partial N_1}{\partial \mu_1}\frac{\partial N_2}{\partial \mu_2}-\frac{\partial N_1}{\partial \mu_2}\frac{\partial N_2}{\partial \mu_1}=0,
\end{equation}
thus generalizing the one-component turning-point condition of $dN_B/d\mu_1=0$. It should be noted that this nullity condition only tells when the squared eigenfrequency of some oscillation mode changes its sign. However, the mode in question might be the fundamental or an excited one. In this sense, there might exist several turning points satisfying the static criterion det$[J_N]=0$. As it will become clear in Sec. \ref{sec:4} (Figs. \ref{fig:mr05g0}-\ref{fig:mr05gInt}), we verified that the oscillation frequencies of the fundamental mode agree with the static criterion. In fact, separated regions appear due to the agreement between det$[J_N]>0$ with $\omega^2_{n=0}>0$ and det$[J_N]<0$ with $\omega^2_{n=0}<0$, where marginality means det$[J_N]=\omega^2_{n=0}=0$.

Besides, null variations of $N_i$ imply $\delta M$ to satisfy simultaneously
\begin{equation}
\delta M = \left( \frac{\partial M}{\partial \mu_1}\right)\delta \mu_1 + \left( \frac{\partial M}{\partial \mu_2}\right)\delta \mu_2 =\nabla M\cdot\delta\boldsymbol\mu= 0.
\label{eq:DeltaM0}
\end{equation}
It is straighforward to realize that this last scalar condition for the one null direction $v$ of $J_N$ cannot force both components of $\nabla M$ to vanish. However, on the curve $\det J_N=0$, let $J_Nv=0$. Then, by the first law $dM=\mu_1^\infty dN_1+\mu_2^\infty dN_2$, one gets $\nabla M=J_N^T\boldsymbol\mu^\infty$ and
\begin{equation}
\nabla M\cdot v=\boldsymbol\mu^{\infty T}J_Nv=0,
\label{eq:DeltaM1}
\end{equation}
i.e. $M$, $N_1$ and $N_2$ are simultaneously stationary in the direction $v$ and their level curves are mutually tangent at every point of the critical curve, while $|\nabla M|\neq0$ there and it would also select isolated points, not a curve\footnote{We verified that the static stability method of Ref. \cite{Hippert:2022snq} for the positiveness of eigenvalues ($\kappa_1$ and $\kappa_2$) after a diagonalization of $J_N$ (if one replaces $\epsilon_1$ by $\mu_1$ and $\epsilon_2$ by $\mu_2$) for the chemical potentials cannot be established (or, equivalently, it is not applicable/valid/true) by the following argument: arbitrary combinations of charges and chemical-potential parameters need not be conjugate thermodynamic variables ($\delta \mu_A$ and $\delta \mu_B$) since, e.g. $\delta N_A$ is not related to $\delta \mu_A$ thermodynamically as it does in the two-fluid approach with $\delta N_A=\kappa_A \delta \epsilon_A$ since $\delta N_A=(V_{\rm local}/\mu_A)\delta \epsilon_A$, where $V_{\rm local}$ is a local volume element. In other words, the Jacobian map in Eq. \eqref{eq:DeltaN0} demands a singular det$[J_N]$, i.e. 0 to get $\delta \mu_i\neq 0$ which in turn demands one or the two eigenvalues to be zero. Reparametrizations that make Eq. \eqref{eq:DeltaN0} non null (as in Ref. \cite{Hippert:2022snq}) change the eigenvalues with their signs not necessarily related to stable/unstable regions due to a lack of $\delta N_i \propto \delta \mu_i$ from a thermodynamic law. The only reparametrization-invariant statement to determine (marginal) stability is then det$[J_N]=0$, i.e. the turning points of $M, N_1, N_2$.}.

Before moving to radial oscillations, it is worth noting that Kain \cite{Kain:2021hpk} proposed for static two-fluid turning-point method to determine maximally stable configurations by employing instead the fluid density $n^*_i$ (as in Eq. (\ref{eq:fluidD})) to compute $N^*_i$. Interestingly, Refs. \cite{Kain:2021hpk,Kumar:2025oyx} found that maximal stability curves obtained with this method coincide with the results from two-fluid radial oscillations. For our multi-component case, unfortunately, we found that it is not possible to obtain similar criteria because one cannot separate the contribution from one component from the other in the same local volume element. The separate barotropic density formula cannot be transferred unchanged to an interacting mixture. However, this does not invalidate charge-constrained variational methods. We sketch the proof in Appendix \ref{appendix1}. 

%%%%%%%%%%%%%%%%%%%%%%%%%%%%%%%%%%%%%%%%%%%%%%%%%%%%%%%%%%%%%%%%%%%%%%%%%%%%%
\subsection{RADIAL OSCILLATIONS OF \break A MULTI-COMPONENT STAR}        

By following the notation of Sec. \ref{sec:2}, we realize that for our multi-component system, we have the same variation in energy density since our $T^{\mu\nu}$ corresponds still to the one-fluid case. Then, its Eulerian perturbation is
\begin{equation}
  \delta\epsilon
  = -\xi \frac{d\epsilon_0}{dr}
  - (P_0+\epsilon_0)\frac{e^{\nu_0/2}}{r^{2}}\,
  \frac{\partial}{\partial r}\!\left(r^{2}e^{-\nu_0/2}\xi\right).
\end{equation}
Since we are considering several conserved charges, the conservation laws (see Eq. (\ref{eq:consL}) and again notice that the four velocities are the same) yield the several Eulerian displacements for each particle density $i=1,2,...,\alpha$ as
\begin{align}
  \delta n_i
  &= -\xi\frac{dn_i}{dr}
  - n_i \frac{e^{\nu_0/2}}{r^{2}}\,
  \frac{\partial}{\partial r}\!\left(r^{2}e^{-\nu_0/2}\xi\right),
  \label{eq:VarNi}
\end{align}
where we dropped the subscripts `0' on the right hand of the equation to avoid a complicated notation. Now in order to derive the pressure perturbation, we need the thermodynamical potential which couples thermodynamically all the present components. We will consider two cases for physical clarity and practical use, respectively.

{\bf i) $\boldsymbol{\delta P$ {\bf of} $P=P(n_1,n_2,..., n_\alpha)}$}: We start from the Lagrangian pressure perturbation as
\begin{equation}
  \Delta P = \frac{\partial P}{\partial n_1}\Delta n_1 + \frac{\partial P}{\partial n_2} \Delta n_2 + ... + \frac{\partial P}{\partial n_\alpha} \Delta n_\alpha.
\end{equation}
Then, after introducing Eq. (\ref{eq:VarNi}) and some algebra, one recovers the same Eulerian displacement for $\delta P$ as in the one component case, but introducing remarkably an effective adiabatic index given by
\begin{equation}
  \Gamma^\ast
  \equiv \sum^\alpha_{i=1} \frac{n_i}{P}\frac{\partial P}{\partial n_i} 
  = \sum^\alpha_{i=1}\frac{\partial \ln P}{\partial \ln n_i},
  \label{eq:gammaM}
\end{equation}
which cleanly generalizes the one-component case and highlights the separate contribution of each conserved charge to the effective pulsating compressibility of the multi-component system, being key to test stability.

{\bf ii) $\boldsymbol{\delta P$ {\bf of} $P=P(\mu_1,\mu_2,..., \mu_\alpha)}$}: For this thermodynamic potential, one gets the pressure displacement as
\begin{equation}
  \Delta P = \frac{\partial P}{\partial \mu_1}\Delta \mu_1 + \frac{\partial P}{\partial \mu_2} \Delta \mu_2 + ... + \frac{\partial P}{\partial \mu_\alpha} \Delta \mu_\alpha.
\end{equation}
At first sight one might try to use directly Eq. (\ref{eq:VarNi}) to connect $n_i$ with the conjugate $\mu_i$. However, one has to be more careful here since in the generic and full interacting situation $n_i=n_i(\mu_1, ..., \mu_\alpha)$. For the present work, we restrict ourselves to the case of two interacting components. Then, one has thermodynamically that
\begin{equation}
\Delta n_1 = \frac{\partial n_1}{\partial \mu_1}\Delta \mu_1 + \frac{\partial n_1}{\partial \mu_2}\Delta \mu_2,
\end{equation}
and
\begin{equation}
\Delta n_2 = \frac{\partial n_2}{\partial \mu_1}\Delta \mu_1 + \frac{\partial n_2}{\partial \mu_2}\Delta \mu_2.
\end{equation}
In matrix form we have $\Delta {\bf n} \equiv \boldsymbol{\chi}~\Delta \boldsymbol{\mu}$, where we define $\boldsymbol{\chi}$ as the susceptibility matrix. Then, we can invert it to get $\Delta \boldsymbol{\mu}=\boldsymbol{\chi}^{-1}\Delta {\bf n}$, or more explicitly
\begin{equation}
  \begin{pmatrix}\Delta \mu_1\\ \Delta \mu_2\end{pmatrix}
  =
 \frac{1}{{\rm Det} (\boldsymbol{\chi})}	 \begin{pmatrix}
    \chi_{22} & -\chi_{12}\\
    -\chi_{21} & \chi_{11}.
  \end{pmatrix}
    \begin{pmatrix}\Delta n_1\\ \Delta n_2 \end{pmatrix},
\end{equation}
where the 2nd-order particle number susceptibilities are
\begin{equation}
\chi_{ij}\equiv \frac{\partial^2 P}{\partial \mu_i \partial \mu_j}, \hspace{0.5cm} {\rm with} \hspace{0.5cm} \chi_{ij}=\chi_{ji},
\end{equation}
and det$(\boldsymbol{\chi})=\chi_{11}\chi_{22}-\chi^2_{12}$. Therefore, the pressure variation is given by
\begin{equation}
\Delta P = {\bf n}^{T}~\Delta\boldsymbol{\mu}= {\bf n}^{T}~\boldsymbol{\chi}^{-1}\Delta {\bf n},
\label{eq:DeltPm}
\end{equation}
being ${\bf n}^{T}=(\partial P/\partial \mu_1, \partial P/\partial \mu_2)$ the  transposed density vector. Besides, it is convenient to write Eq. (\ref{eq:VarNi}) in matrix form for the two conserved-charge densities
\begin{equation}
\delta {\bf n}\equiv \begin{pmatrix}\delta n_1\\ \delta n_2\end{pmatrix}
  =-
 	\begin{pmatrix}
    \mathcal{D} & 0\\
    0 & \mathcal{D}
  \end{pmatrix}
    \begin{pmatrix}n_1\\ n_2 \end{pmatrix}=-\mathcal{D}\begin{pmatrix}n_1\\ n_2 \end{pmatrix},
\end{equation}
where the differential operator is defined by 
\begin{equation}
\mathcal{D}\equiv\xi\frac{d}{dr}+\frac{e^{\nu_0/2}}{r^2}\frac{\partial}{\partial r}(r^2 e^{-\nu_0/2}\xi).
\end{equation}
Using these definitions, we can write the Eulerian pressure displacement as
\begin{equation}
\delta P = -{\bf n}^T \boldsymbol{\chi}^{-1}\xi\begin{pmatrix}dn_1/dr\\ dn_2/dr \end{pmatrix} - \Gamma^* P_0 \frac{e^{\nu_0/2}}{r^2}\frac{\partial}{\partial r}(r^2 e^{-\nu_0/2}\xi),
\end{equation}
where one can realize that the first term is nothing more than $-\xi dP_0/dr$ in agreement with the one-component case (as expected) while the effective adiabatic index is
\begin{equation}
\Gamma^* \equiv \frac{1}{P}{\bf n}^T \boldsymbol{\chi}^{-1} {\bf n} = \frac{n^2_1 \chi_{22}-2n_1 n_2 \chi_{12}+n^2_2 \chi_{11}}{P~{\rm det} (\boldsymbol{\chi})}.
\label{eq:gammaEff}
\end{equation}
Since pressure must be a convex function of the chemical potentials, i.e. its 2nd variation $\Delta^2 P=\Delta \boldsymbol{\mu}^{T}~\boldsymbol{\chi}\Delta \boldsymbol{\mu}>0$, we require $\boldsymbol\chi$ be positive definite, i.e. $\chi_{11}>0$ \emph{and} det$(\boldsymbol\chi)>0$ as a necessary thermodynamic-stability condition. Positive definiteness is required. Thus, the complexity brought by the two-component nature of the system is explicit even for the simple case of two conserved charges, thus defining a thermodynamic cross response\footnote{Not to be confused with the far more generic two-fluid Carter's entrainment for two independent four-velocities contrary to the present co-moving components with equal four-velocities \cite{Gavassino:2019wzd}.} due to the thermodynamic couplings. In this sense, thermodynamic coupling between components enters through the terms $\chi_{ij} (i\neq j)$. Although the generalization to many components might seem too complex, it will just introduce many more terms into $\Gamma^*$ with susceptibility matrices of higher order. 

At this point it is worth to mention a nice connection between our Eq. \eqref{eq:gammaEff} and Chandrasekhar's Eq.~\eqref{eq:AdiaIndex2}. If one looks at the temperature as a chemical potential ($\mu_2=T$) and the entropy density as its particle density ($n_2=s$), we could recover Eq. \eqref{eq:n1n2}. Besides, since ${dn_2}/{n_2}={dn_1}/{n_1}$ due to the same shared four-velocity, one gets
\begin{equation}
\Delta P = ({\bf n}^{T}~\boldsymbol{\chi}^{-1} {\bf n})\frac{\Delta n_1}{n_1}~~{\rm and}~~ \Delta \epsilon=(\epsilon+P)\frac{\Delta n_1}{n_1},
\end{equation}
then yielding in Eq. \eqref{eq:AdiaIndex2} the following
\begin{equation}
\left(\frac{d P}{d\epsilon}\right)_{n_1/n_2}=\frac{{\bf n}^{T}\boldsymbol{\chi}^{-1} {\bf n}}{\epsilon+P}\equiv c^2_s,
\label{eq:cs2}
\end{equation}
being the squared speed of sound for the locked-mixture radial oscillation for two interacting components which is remarkably more involved than the simple result for a one-component star $c^2_s=(dP/d\mu_B)/(d\epsilon/d\mu_B)$. Notice that we replaced the thermodynamic displacements $\Delta$ by total derivatives since we took the $n_1/n_2$ direction in density space when the system is disturbed while oscillating. It is worth pointing out that one has to be more careful when choosing the stellar central vector chemical potential $\boldsymbol{\mu}=(\mu_1,\mu_2)$ since some pair of values might lead to potential violations of the causality bound. In our examples of Sec. \ref{sec:4}, we compute $c^2_s$ for the stable area of two-component stars.

On the other hand, although it might seem that our $\Gamma^*(\mu_1,\mu_2)$ is different from the two-component case of Eq. (\ref{eq:gammaM}), $\Gamma^* (n_1,n_2)$ with $\alpha=2$, one can prove (after some algebra, using thermodynamic identities and rearranging the susceptibilies $\chi_{ij}$) that both quantities are the same. It is also instructive to notice the marked difference with the adiabatic indices for purely gravitationally-interacting multi-fluids defined by \cite{Kain:2020zjs}
\begin{equation}
  \Gamma_X(\mu_X) = \left(1+\frac{\epsilon_X (\mu_X)}{P_X(\mu_X)} \right)\,\frac{d P_X/ d\mu_X}{d \epsilon_X / d\mu_X},
\end{equation}
with $X=1,2,..., \alpha$ and each $\Gamma_X$ is defined independently of the others since each satisfies its own Gibbs-Duhem relations $\mu_X=(P_X+\epsilon_X)/n_X$. As already discussed, by putting equal four velocities in this formalism allows to recover our two-component problem only for the non-interacting case \cite{Kain:2020zjs}, where one sums the adiabatic indices $\Gamma^*=\sum_{X=1,2}\Gamma_X$ and pressude displacements $\Delta P=\sum_{X=1,2}\Delta P_X$, while putting $\xi_{X=1}=\xi_{X=2}$.

Since it is expected that our two-component approach must represents the limit of the general-relativistic two-fluid formalism developed by B. Carter and co-workers \cite{Carter:1987qr,Comer:1993zfa,Andersson:2002jd,Prix:2002jn,Gusakov:2006ga,Andersson:2006nr} when the two four-velocities are the same, we prove in Appendix \ref{appendix2} the equivalence of our structure and radial oscillation equations when compared with Carter's formalism.

\subsubsection*{\bf Locked Radial Pulsation Equations}

We found out previously that the key modification to Chandrasekhar's Sturm-Liouville problem for the stability of multi-component compact stars is the appearance of the effective adiabatic index $\Gamma^*$. It is the locked mixture's adiabatic bulk response, i.e. no relative Lagrangian displacements between components since each one oscillates with the same velocity. However, it is well known \cite{1977ApJ...217..799C} that this formulation of the radial oscillation equations is not numerically amenable since it depends on derivatives of $\Gamma^*$, which is already an interpolating function for the radial profiles from the TOV equations. This makes this Chandrasekhar approach numerically expensive and very sensitive to the employed interpolations, thus also potentially introducing systematic errors that might render our results not fully reliable.

In that regard, we use instead the equivalent first-order system of equations for the radial pulsation problem of one-fluid stars devised by Gondek et al. \cite{Gondek:1997fd} which defines as two independent Lagrangian displacements the normalized radial perturbation $\Delta{r}/r\equiv\xi$ and pressure perturbation $\Delta{P}$ (omitting their harmonic time dependence, ${e}^{i\omega{t}}$). These system of equations are
\begin{equation}
\frac{d\xi}{dr}=-\frac{1}{r}\left(3\xi+\frac{\Delta{P}}{\Gamma^{*}{P}}\right)-\frac{dP}{dr}\frac{\xi}{(P+\epsilon)} \; ,
\label{Rad1}
\end{equation}
and
\begin{multline}
\frac{d\Delta{P}}{dr}=\xi\left\lbrace{\omega^{2}e^{\lambda-\nu}(P+\epsilon)r-4\frac{dP}{dr}}\right\rbrace+ \\
\xi\left\lbrace\left(\frac{dP}{dr}\right)^{2}\frac{r}{(P+\epsilon)}-8\pi G{e^{\lambda}}(P+\epsilon)Pr\right\rbrace + \\
\Delta{P}\left\lbrace{\frac{dP}{dr}\frac{1}{P+\epsilon}-4\pi G(P+\epsilon)r{e}^{\lambda}}\right\rbrace \; ,
\label{Rad2}
\end{multline}	
where the coefficients are radial profiles for the corresponding thermodynamic and metric functions after solving the TOV equations for a pair of central $\boldsymbol{\mu}$ and $\omega$ is the radial oscillation frequency. Notice that Eqs. \eqref{Rad1}-\eqref{Rad2} are consistent with our one-fluid approach where the various components oscillate with the same velocity since they interact inside each fluid element. However, one important modification comes when building the radial profiles. For instance, a two-component system would have $\Gamma^* (r)=\Gamma^* (\mu_1(r),\mu_2(r))$, $P(r)=P(\mu_1(r),\mu_2(r))$, $\epsilon(r)=\epsilon(\mu_1(r),\mu_2(r))$ and $\lambda(r)=-\ln \left( 1-2G\mathcal{M}(r)/r \right)$. As previously discussed, the two-component nature of the problem is also manifested by the appearance of an internal radius characterized by the minimal values of $\mu_i$. For instance, one can first reach $\mu_1(r=R_1)={\rm Min}[\mu_1]$ until the pressure goes to zero at $\mu_2(r=R_2)={\rm Min}[\mu_2]$. In that sense, one can label these two radii as $R_1$ and $R=R_2$, the latter one being the radius of the whole star. Correspondingly, the total gravitational mass is evaluated when $M=\mathcal{M}(R)$. 

Due to the presence of these two-fluid to one-fluid transitions, one might think that additional boundary conditions should be imposed at the interface $r=R_1 < R_2$. However, automatic matching of the TOV profiles (like particle densities or pressure) is not sufficient when building the oscillation quantities (like the effective adiabatic index) since they require derivatives of the TOV profiles which might quickly induce unphysical behavior of the radial Lagrangian displacements $\xi$ and $\Delta P$ leading then to incorrect $\omega^2_{n=0}$. More specifically, since the species are conserved through the interface, which in turn oscillates with the fluid element, $(\xi,\Delta P)$ are continuous (like ``slow'' junction conditions in NSs with first-order phase transitions \cite{Pereira:2017rmp}), so the first-order system of radial pulsation equations can be integrated across $R_1$ provided the integration step is split exactly at $R_1$ while ensuring $\Delta P_{\rm two-fluid}(r \to R^-_1)=\Delta P_{\rm one-fluid} (r \to R^+_1)$ and $\xi_{\rm two-fluid}(r \to R^-_1)=\xi_{\rm one-fluid} (r \to R^+_1)$. This is especially important for the transition of the effective adiabatic index from the core (where the two components coexist)
\begin{equation}
  \Gamma^\ast_{\rm two-fluid}(r<R_1)
  =
  \frac{n_1(r)}{P(r)}\,
  \left(\frac{dP}{dn_1}\right)_{n_2}
  +
  \frac{n_2(r)}{P(r)}\,
  \left(\frac{dP}{dn_2}\right)_{n_1},
\end{equation}
to the mantle where $\Gamma^*$ becomes one component
\begin{equation}
  \Gamma^*_{\rm one-fluid}(R=R_2\geq r>R_1)
  =
  \frac{n_2(r)}{P(r)}\,
  \frac{dP}{dn_2}.
\end{equation}
In order to ensure the two-fluid/one-fluid transition from the two last equations, one can also impose continuity of $\Gamma^*$ across the interface, $\Gamma^*_{\rm two-fluid}(r \to R^-_1)=\Gamma^*_{\rm one-fluid}(r \to R^+_1)$, as an auxiliary condition. This is because in realistic models the contribution of one component (in this case $n_1$) might be extended incorrectly to the one-fluid sector. We stress that this condition might be obvious for noninteracting components but becomes crucial for interacting ones, as shown in the next section.
 
Moreover, the metric function $\nu(r)$ obtained from the modified TOV equations should be shifted to agree with Birkhoff's theorem at the stellar surface as  \cite{Glendenning:2000}
\begin{equation}
  \nu(r)\ \longrightarrow\ \nu(r)-\nu(R)+\ln\!\left(1-\frac{2GM}{R}\right).
\end{equation}
As usual, one needs to add boundary conditions at the stellar center and surface. At the center one must impose physical smoothness by demanding that the coefficient of the $1/r$ term in Eq. (\ref{Rad1}) must vanish, i.e.
\begin{equation}
(\Delta{P})_{\rm center}=-3(\xi\Gamma^* P)_{\rm center}.
\label{BC1}
\end{equation}
On the other hand, within this formalism one is free to choose the values taken by eigenfunction $\xi$ at the origin. Since the problem is linear and homogeneous, different central amplitudes only rescale $(\xi,\Delta P)$ and cannot change the eigenvalue or the residual. As usual, we put $\xi(0)=1$. The boundary condition for $\Delta P$ comes from the fact that at the stellar surface one has $P(r \to R) \to 0$, and the free-surface traction condition requires the Lagrangian pressure perturbation to vanish as follows
\begin{equation}
(\Delta{P})_{\rm surface}=0.
\label{BC2}
\end{equation}
In order to look for stable solutions, one must monitor the behavior of the $n$-mode eigenfrequencies $\omega^{2}_{n}$ which satisfies the ordering property $\omega^{2}_{n=0}<\omega^{2}_{n=1}<\omega^{2}_{n=2}<\cdot\cdot\cdot$ due to the eigenvalue nature of the problem. If $\omega^{2}_{n}>0$, the frequency is real and the mode is said to be stable. On the other hand, if $\omega^{2}_{n}<0$, then the frequency is purely imaginary and the mode is unstable. For the present work, we focus on the behavior of the fundamental (lowest) eigenvalue, $\omega^{2}_{n=0}(\mu_{1,c},\mu_{2,c})$, where $\omega^2_{n=0}(\mu^{\rm max}_{1,c},\mu^{\rm max}_{2,c})=0$ points out the maximally radially stable regions in the two-dimensional central-chemical-potential plane. 

%%%%%%%%%%%%%%%%%%%%%%%%%%%%%%%%%%%%%%%%
\section{DM-ADMIXED NEUTRON STARS: \break A TOY MODEL FOR THE INTERACTING CASE}
\label{sec:4}
%%%%%%%%%%%%%%%%%%%%%%%%%%%%%%%%%%

In this section we apply our two-component formalism to study a toy model of dark-matter fermions interacting with neutrons, i.e. it has two independent chemical potentials pointing out the out-of-beta-equilibrium situation. Within the present interacting two-component framework, one first needs to choose properly a combined microscopic model for DM interacting with baryonic matter, but which still should be consistent when one of both components is not present. 

This setup is intended to ensure the one-component radial stability present up to the maximum-mass and corresponding maximal central chemical potential with tuned microphysical parameters in order to satisfy modern astrophysical constraints (like masses/radii for the beta-equilibrated baryonic component and DM parameters/couplings from galactic or cosmological studies). Notice that until this point this is similar to the two-fluid approach where usually self-repulsive fermionic DM is admixed with NS matter \cite{Hippert:2022snq}. Then, one sums model Lagrangians/Hamiltonians (each having its own independent chemical potential) but also adding interaction terms including the presence of both chemical potentials. 

Motivated by the two-component EoS of Ref. \cite{Hajkarim:2024ecp}, we devise a toy model having similar microphysical features, i.e. dark particle masses in the range of 0.5 to 1.5 GeV with zero and finite couplings, electrically neutral components not in chemical equilibrium and reaching zero pressure when the chemical potentials approach their particle rest masses\footnote{This is not always true since in realistic models for hadronic and quark matter, binding-energy effects at low densities render the minimal chemical potential to be lower than its rest mass.}. Since this toy model is kept analytical, it is numerically convenient to illustrate the main modifications compared to any previous models. The total pressure is
\begin{equation}
\begin{aligned}
P(\mu_n,\mu_d)
&= \sum_{i=n,d} P_i(\mu_i) \\
&\quad + g_{nd}(\mu_n-m_n)(\mu_d-m_d)^3 \\
&\qquad \times \theta(\mu_n-m_n)
\theta(\mu_d-m_d),
\end{aligned}
\end{equation}
where the pressure for the free neutron ($n$) and dark-particle (d) are given by the usual Free fermi gas contribution \cite{Glendenning:2000,Kain:2020zjs,Kain:2021hpk}
\begin{align}
P_i(\mu_i) = \frac{1}{24\pi^2} & \left[ \mu_i (\mu^2_i-m^2_i)^{1/2}\left(2\mu^2_i -5 m^2_i\right) \right. \nonumber \\
& \left. + 3 m^4_i\ln \left(\frac{\mu_i+(\mu^2_i - m^2_i)^{1/2}}{m_i}\right) \right],
\end{align}
whereas $g_{nd}$ is the dark-channel coupling, $\mu_i$ the chemical potentials for $i=(n,d)$, and the Heaviside functions $\theta (\mu_i-m_i)$ are there to ensure that the neutron or DM particles and dark-neutron interactions appear just when $\mu_i > m_i$. Besides, the total energy density is
\begin{equation}
\begin{aligned}
\epsilon(\mu_n,\mu_d)
&= \sum_{i=n,d} \epsilon_i(\mu_i) \\
&\quad + g_{nd}\Bigl[
m_n(\mu_d-m_d)^3 \\
&\qquad + 3\mu_d(\mu_n-m_n)(\mu_d-m_d)^2
\Bigr] \\
&\qquad \times \theta(\mu_n-m_n)
\theta(\mu_d-m_d),
\end{aligned}
\end{equation}
where again
\begin{align}
\epsilon_i(\mu_i) = \frac{1}{8\pi^2} & \left[ \mu_i (\mu^2_i-m^2_i)^{1/2}\left(2\mu^2_i - m^2_i\right) \right. \nonumber \\
& \left. - m^4_i\ln \left(\frac{\mu_i+(\mu^2_i - m^2_i)^{1/2}}{m_i}\right) \right].
\end{align}
We are implicitly considering that the degeneracy factors for ordinary and DM is two due the two spin degrees of freedom, as also done in Refs. \cite{Kain:2020zjs,Hajkarim:2024ecp}. Notice that the total pressure and energy density are zero when $\mu_i=m_i$. The powers of the interaction chemical-potential terms were chosen to have a dimensionless coupling $g_{nd}$ to mimic three-body dark self-repulsions and three-body dark-neutron repulsions. Thermodynamic consistency is respected since the energy density was built from $\epsilon=-P + \mu_n n_n + \mu_d n_d$. Even if the ordinary-matter sector of this toy model for degenerate neutrons does not respect beta equilibrium, we choose it because it could just be replaced by a realistic EoS, where charge neutrality and beta equilibrium can be imposed. As is well known, this degenerate neutron model has an Oppenheimer-Volkoff maximum at $\sim$ 0.7 solar masses \cite{Glendenning:2000}.

%%%%%%%%%%%%%%%%%%%%%%%%%%%
\begin{figure*} [t]
\begin{center}
\hbox{\includegraphics[width=0.495\textwidth]{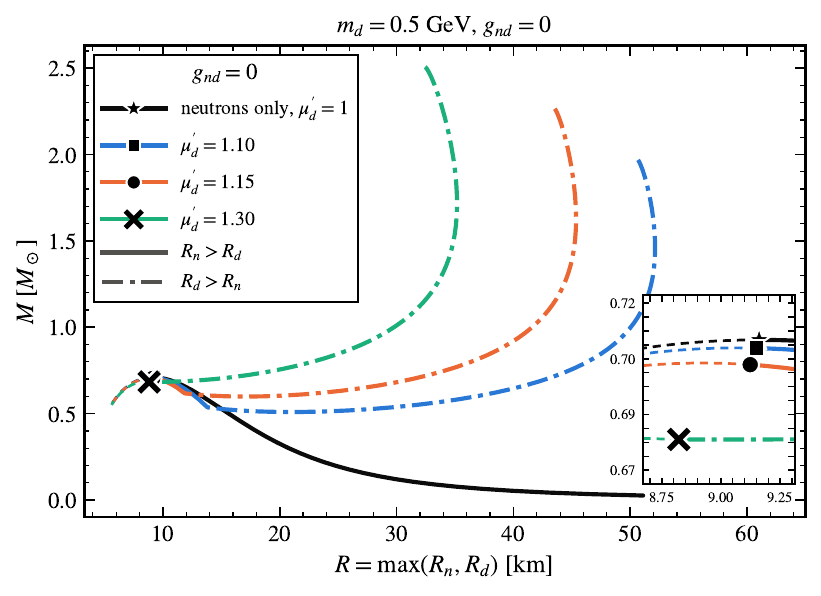}
	  \includegraphics[width=0.495\textwidth]{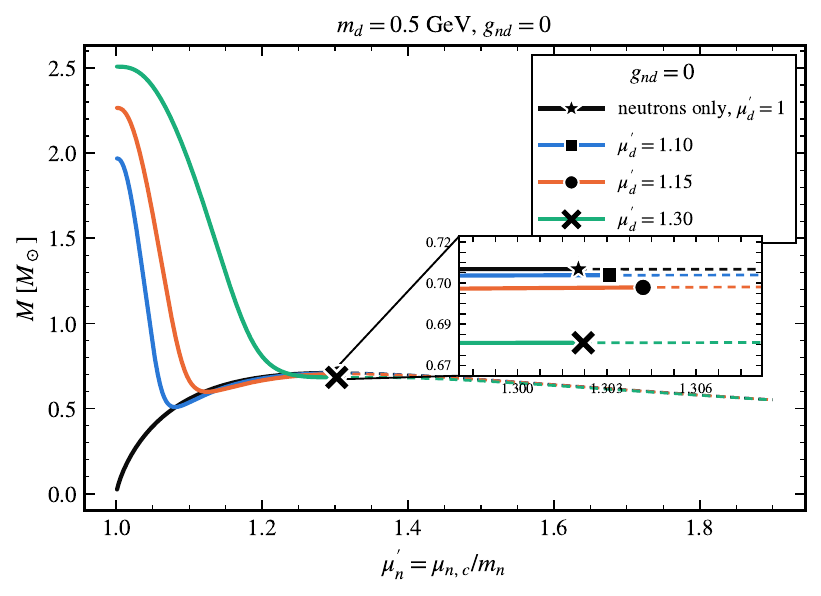}}
\hbox{\includegraphics[width=0.495\textwidth]{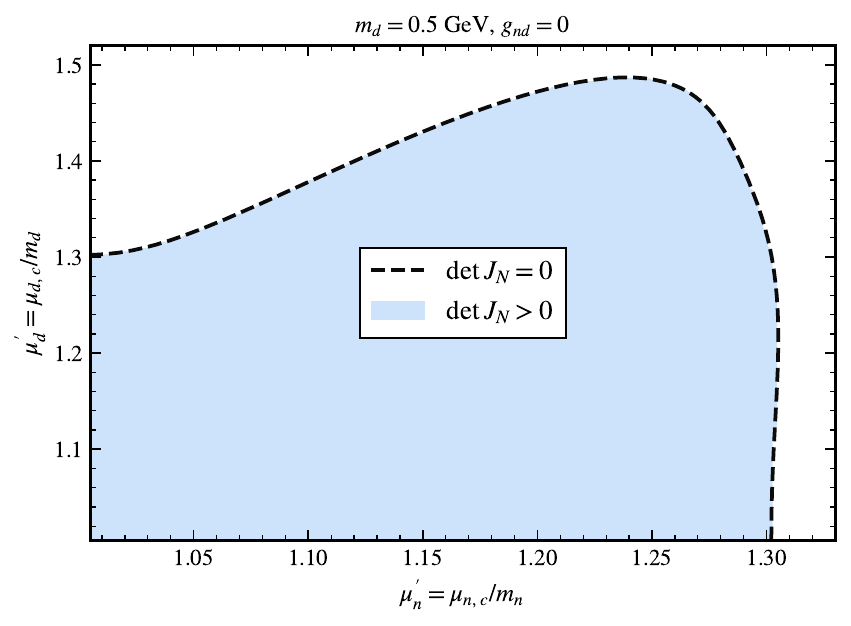}
	  \includegraphics[width=0.495\textwidth]{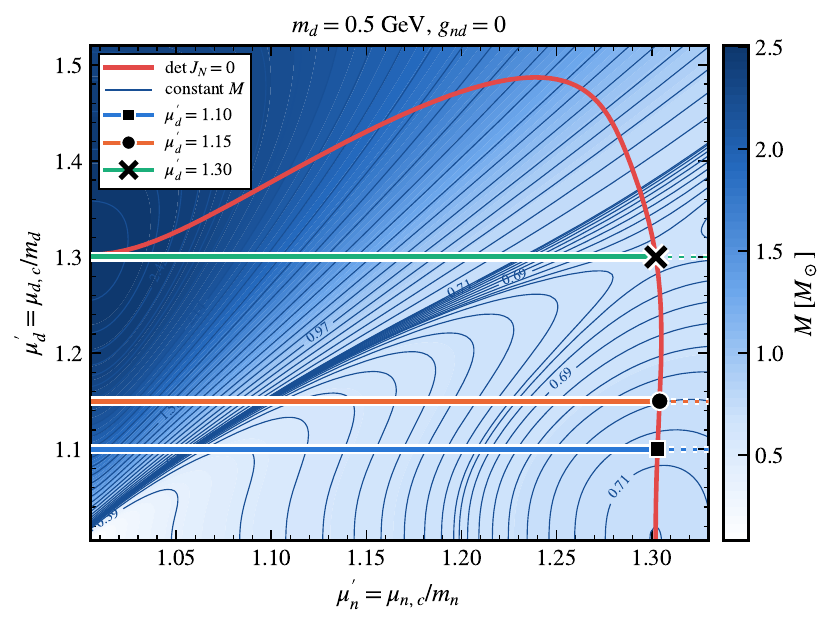}}
\caption{{\it Upper panels:} Mass-radius  and mass-central dimensionless neutron chemical-potential $(\mu_n)'$  relations for different dimensionless dark central chemical potentials $(\mu_d)'$ in the limit of no interactions ($g_{nd}=0$). Notice that $R=$max$(R_n,R_d)$ in contrast to other works that would put the (ordinary matter) neutron radius $R=R_n$. For further comparison, we also highlight with dot-dashed lines the configurations where $R_d >R_n$, i.e. where the stars are dominated by DM halos. We additionally put insets for the zooms close to the maximal mass of each mass-radius relation, where the filled squares, thick dots and crosses indicate the maximally stable configurations according to the two-component turning-point method. Besides, solid lines are related to radially stable stars while dashed curves unstable ones. {\it Lower panels:} In the left panel, we show the chemical-potential stability region  (light blue, det$[J_N]>0$) surrounded by the critical stability black-dashed curve obtained from the turning-point criterion det [$J_N$]=0. In the right panel we display with thin blue contour curves constant values of $M$ (filled sequential color scale). The critical curve is drawn in red. Notice that curves of constant $M$ cross the critical curve. At each crossing, they are tangent to the null direction of $J_N$ (see text). We also put horizontal lines with the same colors as used in the upper panels to easily identify the maximal stable configurations.}
\label{fig:mr05g0}
\end{center}
\end{figure*}
%%%%%%%%%%%%%%%%%%%%%%%%%%% 

%%%%%%%%%%%%%%%%%%%%%%%%%%%
\begin{figure*} [t]
\begin{center}
\hbox{\includegraphics[width=0.495\textwidth]{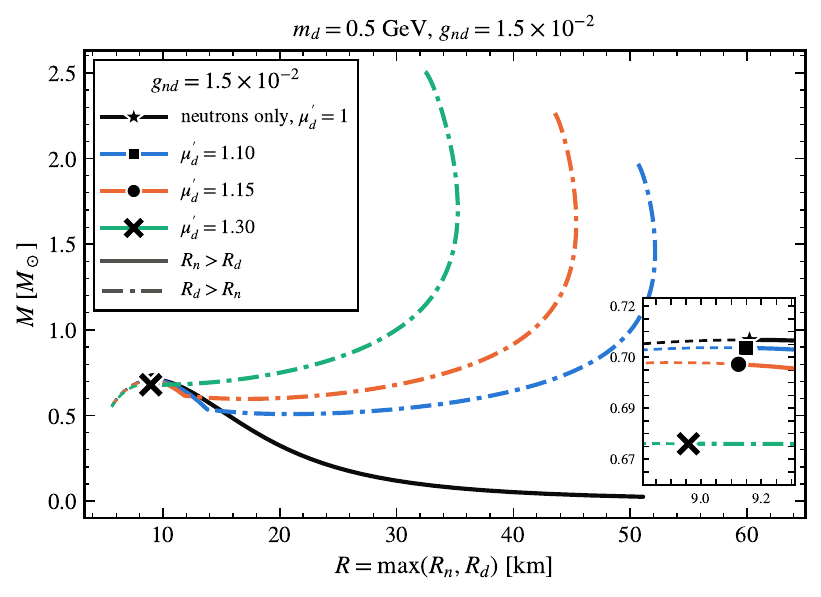}
	  \includegraphics[width=0.495\textwidth]{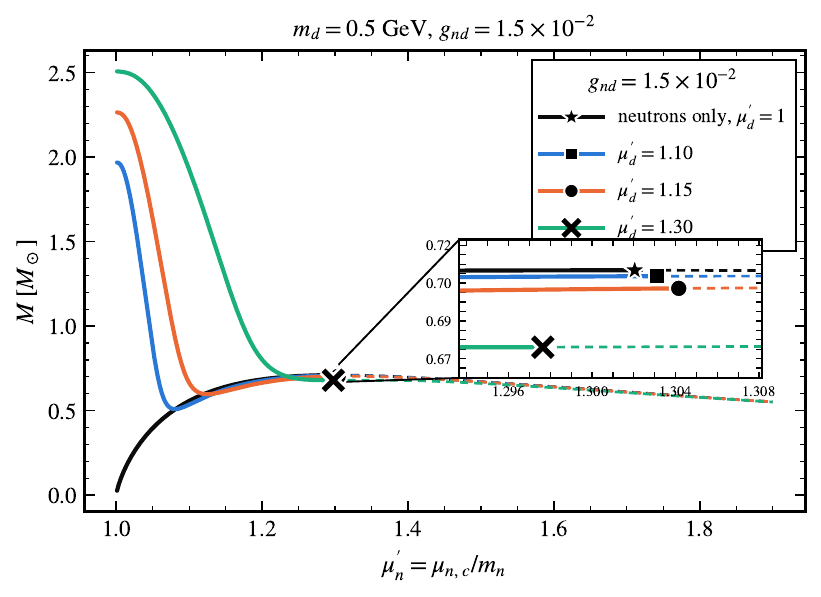}}
\hbox{\includegraphics[width=0.495\textwidth]{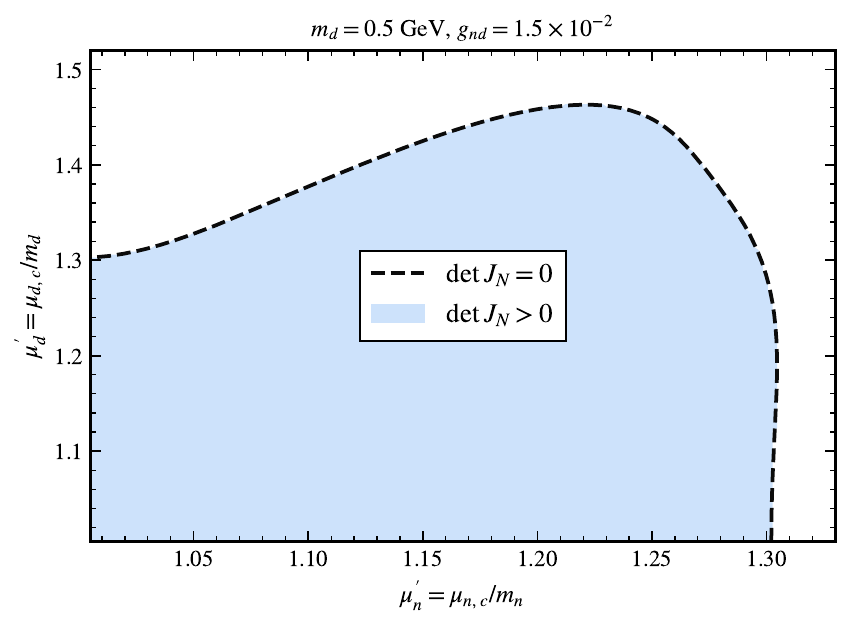}
	  \includegraphics[width=0.495\textwidth]{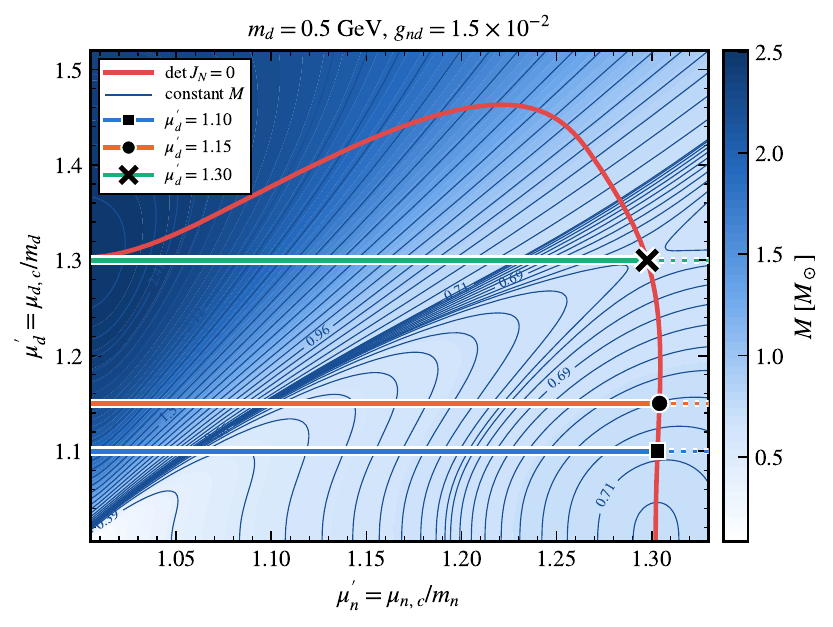}}
\caption{Same description as in Fig.~\ref{fig:mr05g0} but with an interaction strength of $g_{nd}=1.5\times 10^{-2}$. Notice that the upper panels give almost the same results as compared to the noninteracting case. Besides, the static region satisfying det$[J_N]>0$ is a single domain, although slightly deformed at intermediate chemical potentials compared to the $g_{nd}=0$ case.}
\label{fig:mr05gInt}
\end{center}
\end{figure*}
%%%%%%%%%%%%%%%%%%%%%%%%%%% 

%%%%%%%%%%%%%%%%%%%%%%%%%%%
\begin{figure*} [t]
\begin{center}
\hbox{\includegraphics[width=0.51\textwidth]{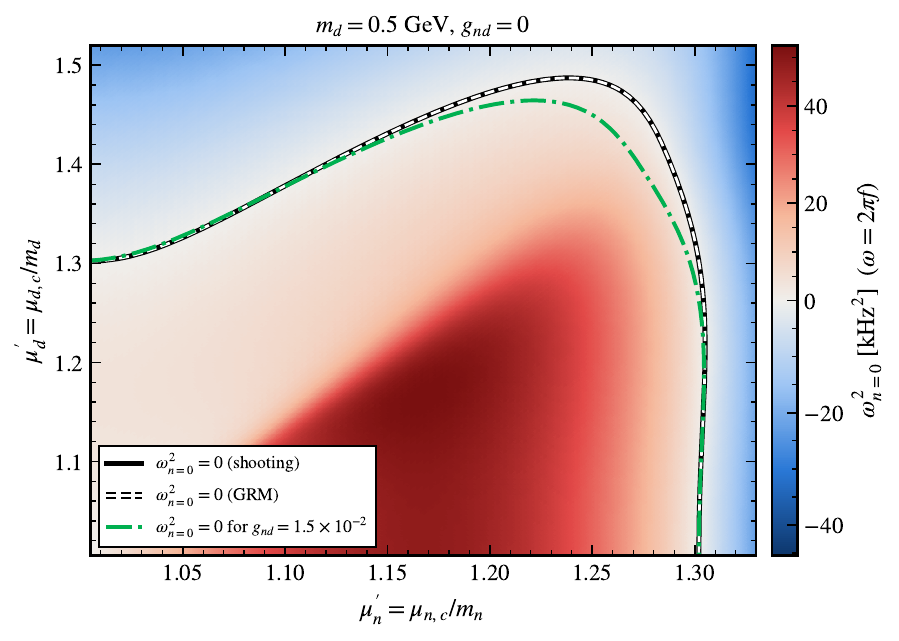}
	  \includegraphics[width=0.48\textwidth]{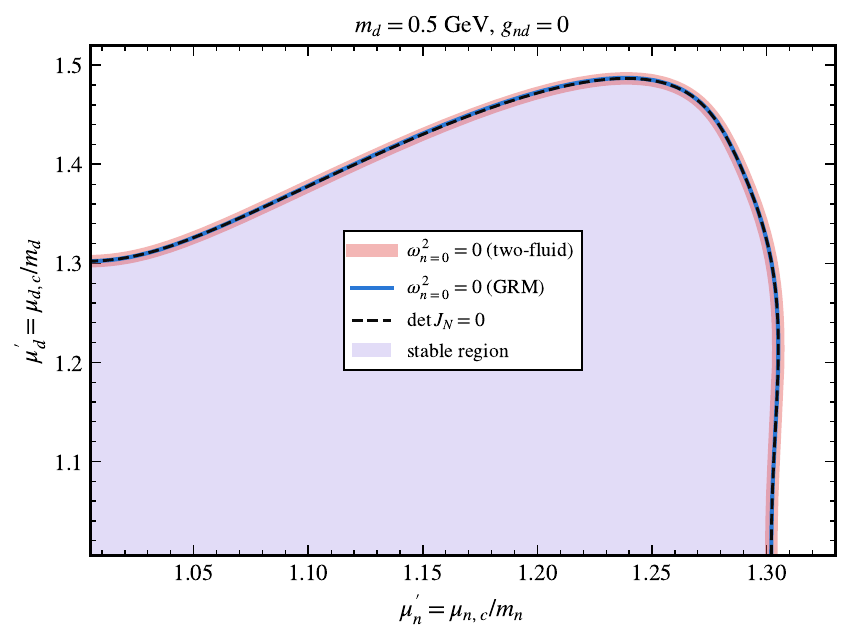}}
\hbox{\includegraphics[width=0.51\textwidth]{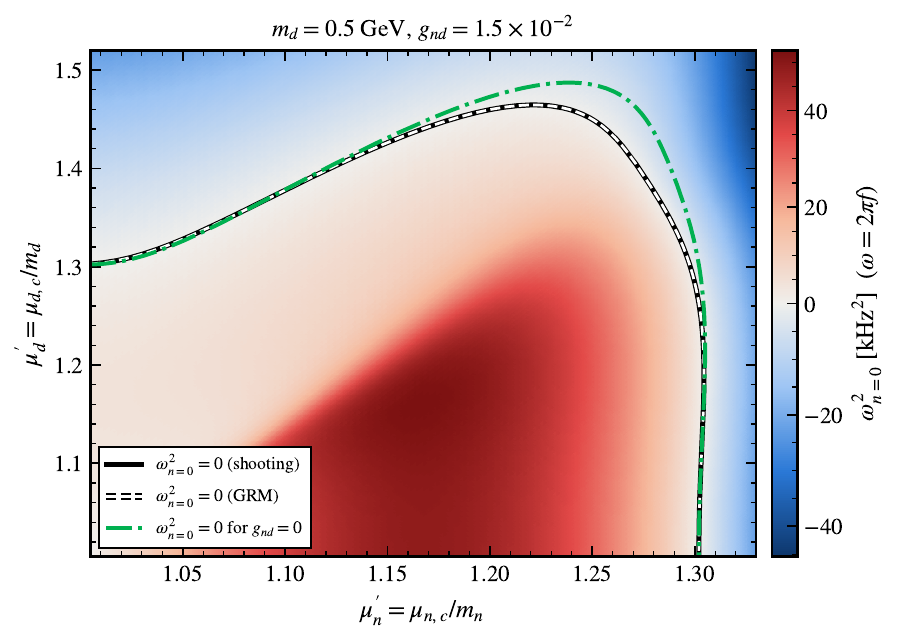}
	  \includegraphics[width=0.48\textwidth]{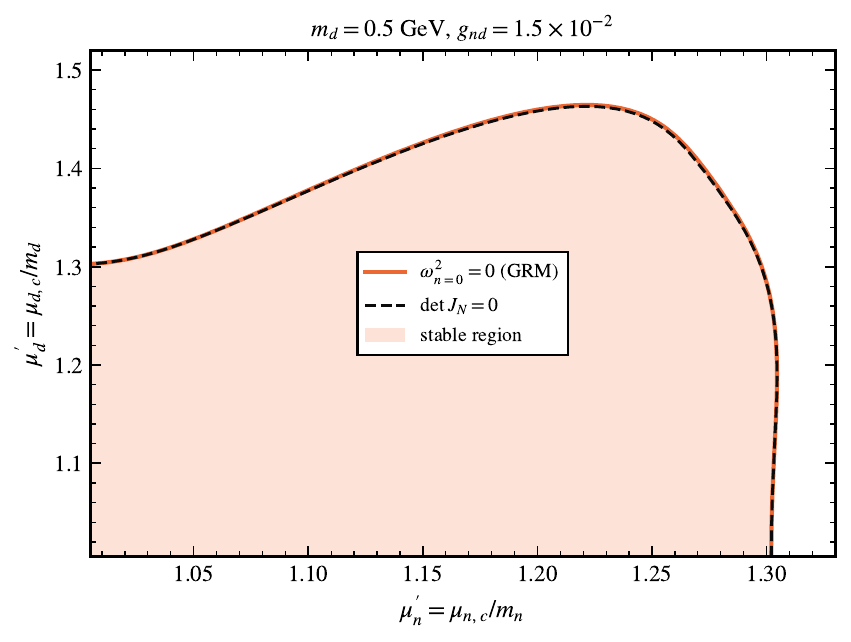}}
\caption{{\it Left panels:} Central chemical-potential space colored by the squared eigenfrequencies of the fundamental mode, $\omega^2_{n=0}$ (black curve: $\omega^2_{n=0}=0$ from the eigenvalues through the shooting method, white dashed: from the GRM) for the free and interacting case between components, $g_{nd}=0,1.5\times 10^{-2}$, respectively. To highlight the non vanishing difference between stable regions between the non-interacting and interacting cases, we put dot-dashed green curves for the marginal stable curve of the interacting (upper panel) and non interacting (lower panel) cases. {\it Right panels:} Same chemical space obtained with the GRM (blue/orange solid: $\omega^2_{n=0}=0$; shading: stable locked mode) compared with the static criterion det$[J_N]=0$ (black dashed line). For $g_{nd}=0$, the marginal curve of the two-fluid case (Eq.~\eqref{eq:Kain} being the limit of Kain's two-fluid radial stability equations when $\zeta_{X=n}=\zeta_{Y=d}$) pulsation problem is shown as a wide translucent violet line as a thick pink curve and it coincides with det$[J_N]=0$ to $10^{-6}$ of numerical precision. The locked and static curves agree to $7\times10^{-4}$ ($g_{nd}=0$) and $1.5\times10^{-3}$ ($g_{nd}=1.5\times10^{-2}$) in $\mu'$.}
\label{fig:chemSpc05}
\end{center}
\end{figure*}
%%%%%%%%%%%%%%%%%%%%%%%%%%% 
%%%%%%%%%%%%%%%%%%%%%%%%%%%
\begin{figure*} [t]
\begin{center}
\hbox{\includegraphics[width=0.495\textwidth]{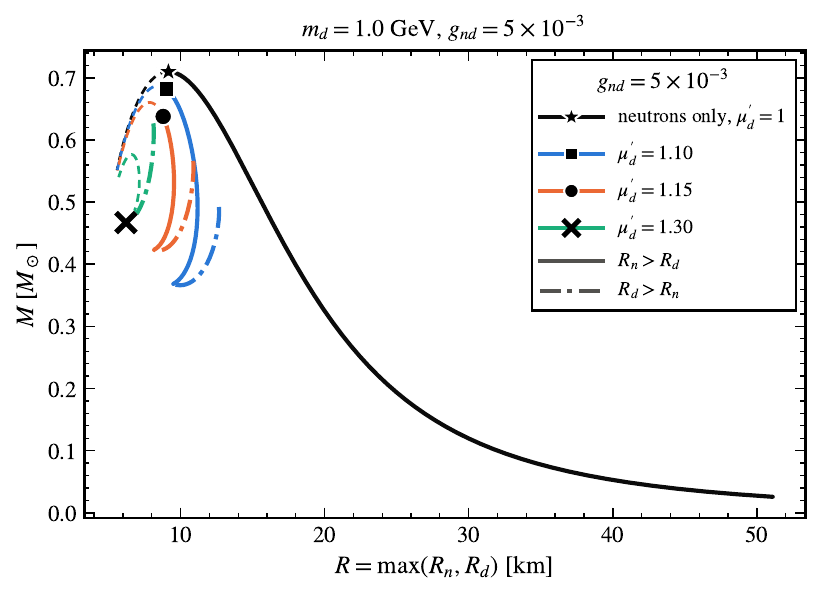}
	  \includegraphics[width=0.495\textwidth]{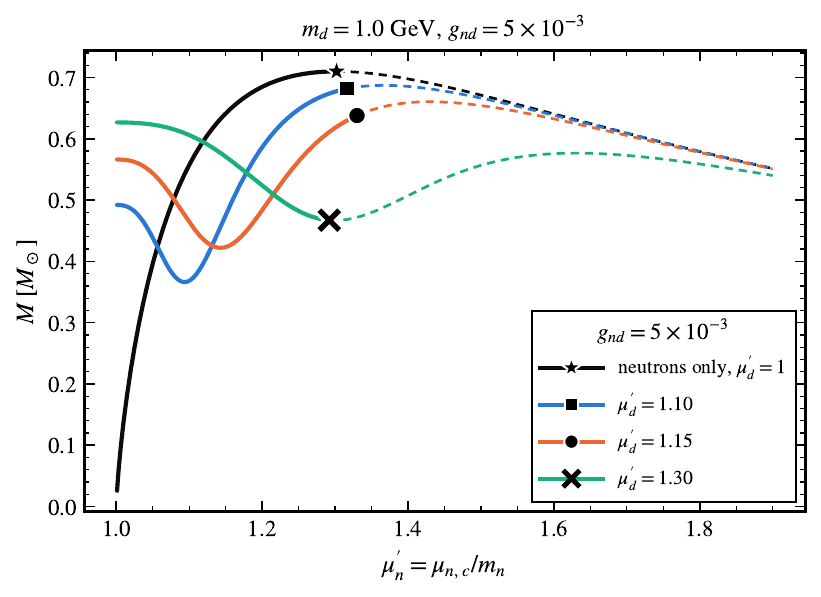}}
\hbox{\includegraphics[width=0.495\textwidth]{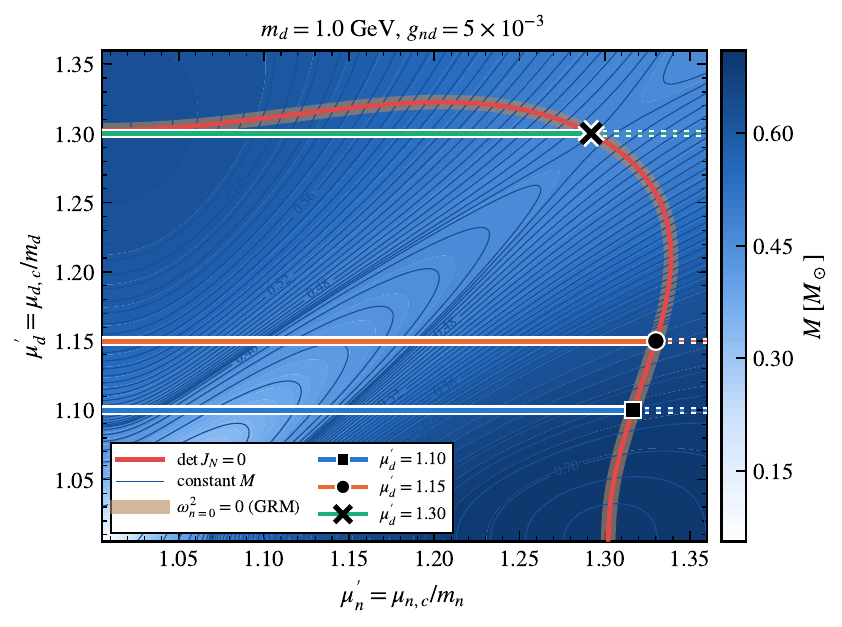}
\includegraphics[width=0.51\textwidth]{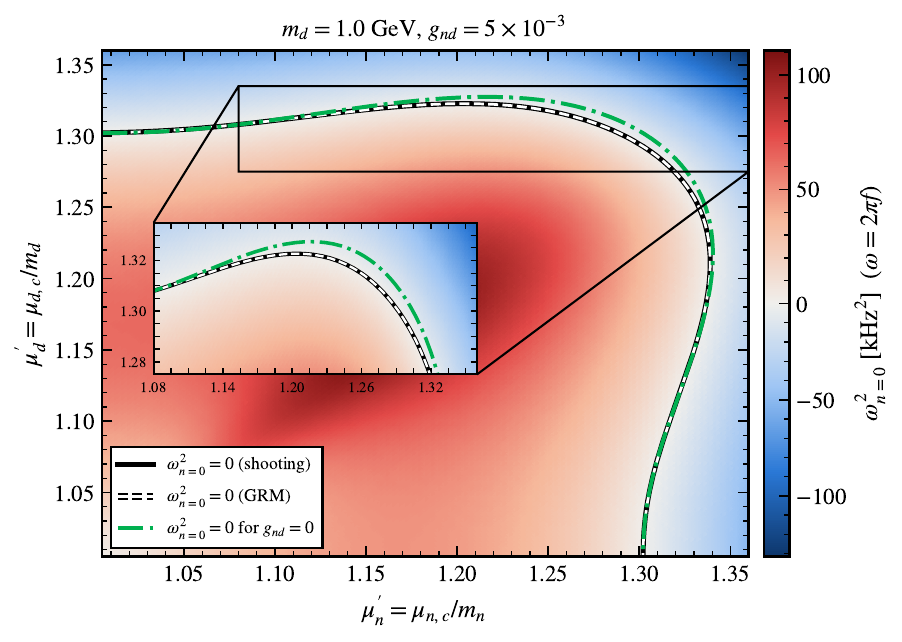}}
\caption{Combined descriptions as in Figs. \ref{fig:mr05g0} and \ref{fig:mr05gInt} but for $m_d=1$ GeV and an interaction strength of $g_{nd}=5\times 10^{-3}$. The static and dynamical criteria agree for the location of the critical stability curve. Besides, the static stable region det$[J_N]>0$ remains a single domain attached to the low-density corner. It is easy to see now that the one-fluid turning-points do not agree with those of maximal/minimal stability. The interacting stability area is a little deformed compared to the free case. The inset in the right lower panel highlights this last point where the dot-dashed green curve represents the free limit.}
\label{fig:mr1gInt}
\end{center}
\end{figure*}
%%%%%%%%%%%%%%%%%%%%%%%%%%%
%%%%%%%%%%%%%%%%%%%%%%%%%%%
\begin{figure*} [t]
\begin{center}
\hbox{\includegraphics[width=0.495\textwidth]{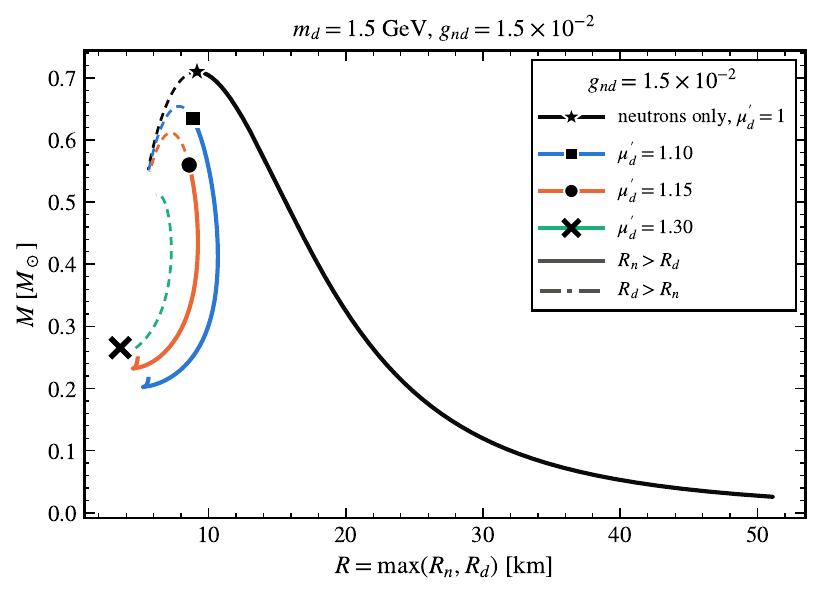}
	  \includegraphics[width=0.495\textwidth]{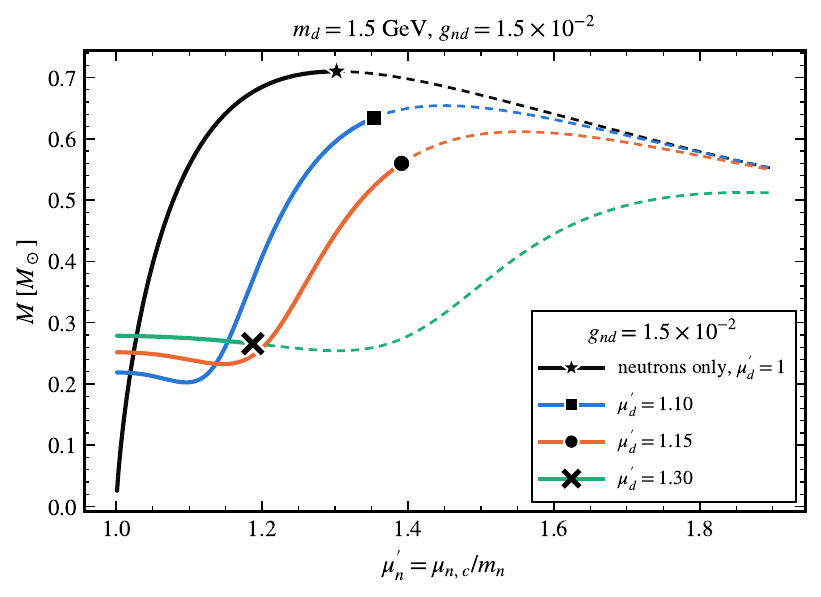}}
\hbox{\includegraphics[width=0.495\textwidth]{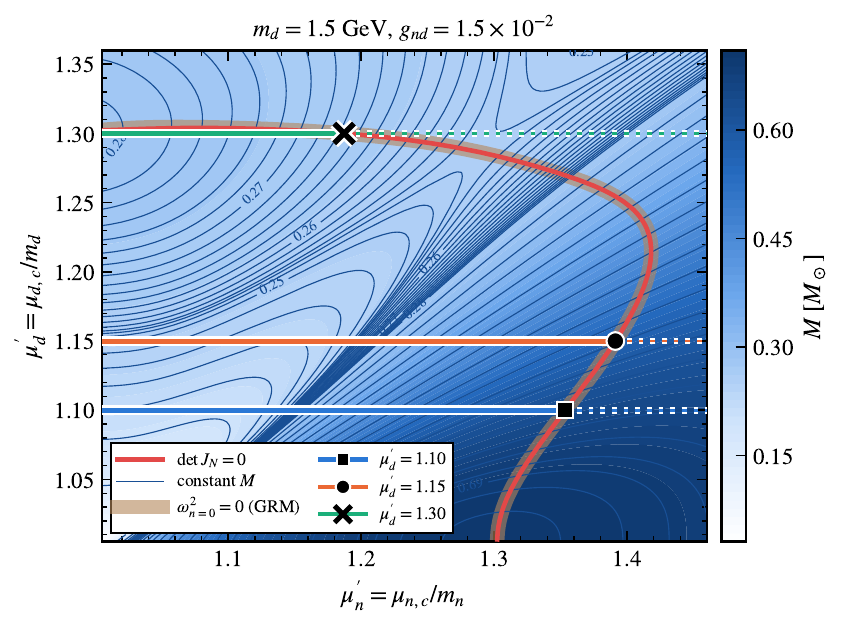}
\includegraphics[width=0.5\textwidth]{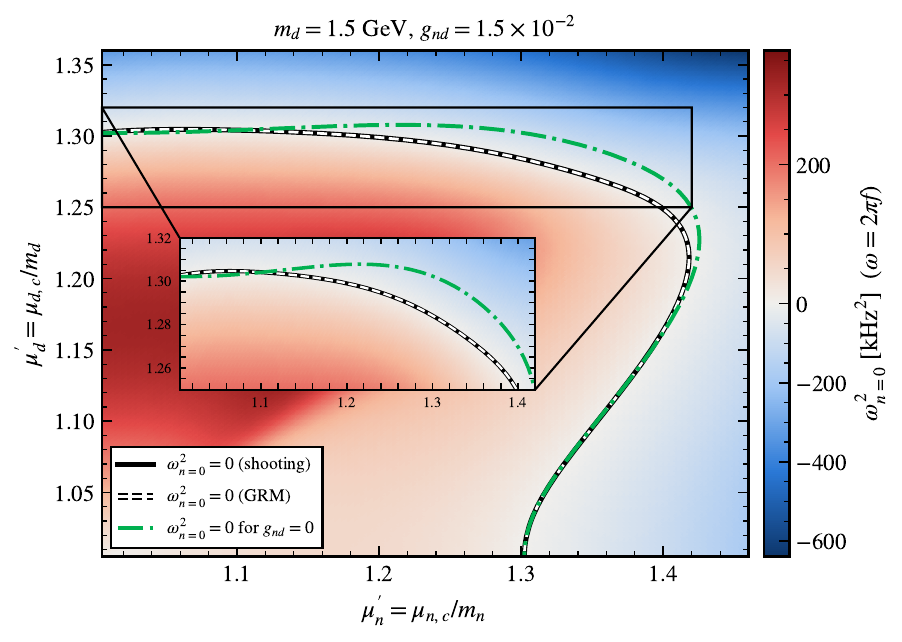}}
\caption{Same as in Fig. \ref{fig:mr1gInt} but for an interaction coupling of $g_{nd}=1.5\times 10^{-2}$. The static and dynamical criteria agree to $1\times10^{-3}$ in $\mu'$. No central configuration on the grid has det$[\chi]<0$, but every halo star contains the thin non-convex shell at $R_n$ discussed in Sec.~\ref{sec:4}. Here the non validity of the one-component turning-point criterion becomes extreme for the stability curves in the lower panels, where the maximal masses for a central $\mu'_d$ go well beyond the one-component maximum-mass stars.}
\label{fig:mrRad15int}
\end{center}
\end{figure*}
%%%%%%%%%%%%%%%%%%%%%%%%%%%
 
For the two-component turning-point method, det$[J_N]=0$, we also compute the particle densities
\begin{equation}
n_n= \frac{(\mu_n^2-m_n^2)^{3/2}}{3\pi^2}+g_{nd}(\mu_d-m_d)^3 \theta(\mu_n-m_n)\theta(\mu_d-m_d),
\end{equation}
where the factor $\theta(\mu_n-m_n)$ follows from differentiating $P$. It will be crucial to avoid a fictitious neutron density $g_{nd}(\mu_d-m_d)^3$ filling the DM halo when $\mu_n<m_n$. Besides,
\begin{equation}
\begin{aligned}
n_d
&= \frac{(\mu_d^2-m_d^2)^{3/2}}{3\pi^2} \\
&\quad +3g_{nd}(\mu_n-m_n)(\mu_d-m_d)^2 \\
&\qquad \times \theta(\mu_n-m_n)\theta(\mu_d-m_d).
\end{aligned}
\end{equation}
On the other hand, for the two-component adiabatic index $\Gamma^*$, we compute the susceptibilities given by
\begin{equation}
\chi_{nn}=\frac{\mu_n (\mu^2_n-m_n^2)^{1/2}}{\pi^2},
\end{equation}
and
\begin{equation}
\begin{aligned}
\chi_{dd}
&= \frac{\mu_d(\mu_d^2-m_d^2)^{1/2}}{\pi^2} \\
&\quad +6g_{nd}(\mu_n-m_n)(\mu_d-m_d) \\
&\qquad \times \theta(\mu_n-m_n)\theta(\mu_d-m_d)
\end{aligned}
\end{equation}
and the mixed chemical susceptibility $\chi_{nd}$ (which directly depends on the coupling $g_{nd}$ and the DM contribution) being given by
\begin{equation}
\chi_{nd}=3 g_{nd}(\mu_d-m_d)^2 \theta(\mu_n-m_n)\theta(\mu_d-m_d).
\end{equation}
Note that in the interacting case, the step functions in $n_n$ as well as continuity of the thermodynamic and oscillation variables avoid inconsistencies \footnote{For instance, the absence of the step functions would make $n_n$ not vanishing at the neutron threshold (its mass in this case) while $\chi_{nn}\to0$ there, so ${\rm det}[\boldsymbol\chi]\to-\chi_{nd}^2<0$ as $\mu_n\to m_n^+$ for any $g_{nd}\ne0$ and $\mu_d>m_d$: the mixture is thermodynamically unstable in a strip $0<\mu_n-m_n<\varepsilon(\mu_d)$ with $\varepsilon\simeq81\pi^4g_{nd}^4(\mu_d-m_d)^8/(2m_n^4\chi_{dd}^2)$ ($10^{-8}$--$10^{-5}$ for the central potentials of interest), i.e. a shell $10\,\mu{\rm m}$--$1$ m thick at the neutron surface of every halo star.} connecting the two-fluid and one-fluid regions through slow-like junction conditions in hybrid NSs \cite{Pereira:2017rmp}.

From all these quantities for a given $(\mu_n,\mu_d)$, one can also compute the squared speed of sound $c^2_s$ to verify if causality is respected and det $[\boldsymbol{\chi}]>0$ to discard two-component thermodynamically-unstable stellar configurations. Both requirements are tightly related to the chosen values of $g_{nd}$, affecting directly also $\chi_{nd}$. Notice that in the limit of no interactions ($g_{nd}=\chi_{nd}=0$), one has 
\begin{equation}
  \Gamma^*(\mu_n,\mu_d)
  = \frac{n_n}{P}\frac{d P/d\mu_n}{d n_n/d\mu_n}
  + \frac{n_d}{P}\frac{d P/d\mu_d}{d n_d/d\mu_d},
  \label{eq:Gammafree}
\end{equation}
where each term comes independently from $n_i=n_i(\mu_i)$.

For our present calculations, we take the neutron mass as $m_n=0.9396$ GeV and the dark fermion mass as $m_d=\left\lbrace 0.5, 1, 1.5 \right\rbrace$ GeV, whereas the couplings $g_{nd}$ take different values depending on $m_d$. Besides, a better numerical performance when solving the structural and pulsation equations is achieved if we factor out physical dimensions in all quantities and work with dimensionless quantities. We choose $m_n$ as the global scaling factor. For instance, if quantity $X$ has GeV dimensions, then its dimensionless version is $X'=X/m_n$ or $X'=X/m_n^4$ if $[X]=[{\rm GeV}^4]$. In particular, $\mu'_n$ is the dimensionless neutron chemical potential but, just for simplicity, we put $\mu'_d=\mu_d /m_d$ being useful since $\mu'_d=1$ makes the dark contribution to be vanishing. Thus, just $\mu_d$ is scaled with $m_d$ and causes no contradiction with the $m_n$ scaling. See Appendix \ref{appendix4} for further details.

We begin with dark fermions of $m_d=0.5$ GeV with no interactions with neutrons ($g_{nd}=0$). In the upper left plot of Fig. \ref{fig:mr05g0} one can see a sizable modification of the mass-radius relations when systematically adding certain amounts of DM at the center. Although we choose to show the larger radius between both components (continuous curves) i.e. $R$=max$(R_n, R_d)$, instead of choosing directly the neutron-matter radius (which is actually the only visible in observations), we also highlight the dot-dashed sectors in these curves signaling when $R_d > R_n$ for better interpretation. In this way, one can see that for low $\mu'_d~(\sim 1.10) $, the masses and radii increase with respect to the case of only neutron matter because we are in the situation of large DM halos and the mass contained in the halo is larger than that just inside $R_n$. However, by also looking at the right upper plot of Fig. \ref{fig:mr05g0}, we find that for $(\mu_d')\sim 1.10$ as $(\mu_n)'$ becomes larger, the size of these halos is reduced significantly until $R_d < R_n$, i.e.\ they lie at the core, thus making the whole star to look like an ordinary neutron stars.

When we increase $(\mu_d)'$, $M$ increases but the DM halo is reduced, as also seen when $m_d < m_n$ in the two-fluid NSs \cite{Kain:2020zjs,Kain:2021hpk}. This effect is more pronounced if we increase $(\mu_n)'$ as we are approaching a one-component NS.

Then, we also draw the chemical-potential diagram in the lower-left panel of Fig.~\ref{fig:mr05g0} using these two-component TOV solutions for all possible combinations of $(\mu'_n,\mu'_d)$. We found that after applying the two-component turning-point criterion of det $[J_N]$, there is a curve of maximal stability, where det $[J_N]=0$, that encloses the stable region with det $[J_N]>0$. Notice that for $\mu'_n\to1$ (respectively $\mu'_d\to1$, the mass thresholds), one recovers exactly the maximum values for the central chemical potentials in the stable regions obtained in the case of one-component ($\mu'=1.30204$ on both axes because both free limits are scale invariant when their dimensions are factorized by their corresponding particle masses). Furthermore, on the right lower panel of Fig.~\ref{fig:mr05g0} we display contours of constant gravitational mass $M$. {According to Eqs. (\ref{eq:DeltaN0})--(\ref{eq:DeltaM1}),} the isolines of constant $M$ are not tangent to the critical red curve $(\mu'_{n,\rm crit},\mu'_{d,{\rm crit}})$ but perpendicular, as it can be seen in the plot. This is because both are tangent to the null direction $v$ of $J_N$ due to $\nabla M\cdot v=\boldsymbol\mu^{\infty T}J_Nv=0$ (see Sec.~\ref{sec:3}). The same statement is true for the isolines of $N_n$ and $N_d$. On the other hand, the isolines of $M$ are tangent to the corresponding of constant $N_n$ and $N_d$ in a similar way as in the case of purely gravitationally-interacting two-fluid approach for two central energy densities (see, e.g. Fig. 3 of Ref. \cite{Kumar:2025oyx}). 

In order to better identify which range of the mass-radius and mass-$\mu'_n$ have radially stable stars, we put horizontal lines indicating the stable regions until a maximal $\mu'_n$ characterized by a cross, thick circle or a filled square is reached. They can be mapped into the mass-radius and mass-$\mu'_n$ relations to choose which stars in a given family are dynamically stable. As one can see, these symbols are lying more or less on the same vertical line in the central chemical space, meaning that the maximal masses are located close to the same value as in the case with no DM, but not exactly the same. The insets show zooms of these regions where solid curves indicate radially stable configurations while dashed curves unstable ones.

For the interacting cases, one should be careful when choosing the values of $g_{nd}$ since they could easily favor thermodynamic instability characterized by det $[\boldsymbol{\chi}]<0$ which makes the pressure to be a nonconvex function. In fact, negative couplings easily favor thermodynamically unstable configurations even at low densities. This forces us to choose positive values, while separately testing radial stability\footnote{This is related to footnote 10 when the step functions are not considered in the particle densities: the positive couplings keep $\boldsymbol\chi$ positive definite at all central configurations shown, but \emph{not} inside the halo stars: for any $g_{nd}\ne0$ a thin shell with det$[\boldsymbol\chi]<0$ (and $\Gamma^*P$ passing through a pole and a zero) exists just inside $R_n$ whenever $R_n<R_d$ (see the remark when we defined $\chi_{nd}$).}. In particular, the pressure of our toy model is \emph{not} convex in a thin strip at the neutron threshold for any $g_{nd}\neq0$. Thus, the interaction term in the neutron density should vanish at least as fast as the free limit does, e.g. $\propto(\mu_n-m_n)^{3/2}$ or $\propto n_n^{\rm free}$, to avoid an unphysical jump of $n_n$ and $\epsilon$ at $R_n$. This is where the auxiliary continuity condition on $\Gamma^*$ discussed in Sec. \ref{sec:3} becomes fundamental to avoid such nonconvex behavior of the pressure around the threshold. Additionally, we verified that the non-interacting and interacting two-component stars respect the causality limit ($c^2_s<1$ using Eq. \eqref{eq:cs2}) at all radially stable central chemical potentials, where $c^2_s$ decreases towards the stellar surface. Notice that although at first sight unphysical values of $c^2_s$ could be obtained around the threshold $R_n$, one implicitly avoids them through the imposed continuity in $\Gamma^*$ which is proportional to $c^2_s$.

For the case of $m_d=0.5$ GeV with non-vanishing coupling strength $g_{nd}=1.5\times 10^{-2}$ Fig.~\ref{fig:mr05gInt} shows that the mass-radius relations as well as the mass vs central neutron chemical potentials are left almost unchanged with respect to the case with no interactions. We verified that $R_d$ and $R_n$ are almost the same when the interaction is switched on. Besides, the stable region with det$[J_N]>0$ is essentially the same as the case with no interactions.

On the other hand, we display in Fig. \ref{fig:chemSpc05} our results for the squared radial oscillation frequencies of the fundamental mode, $\omega^2_{n=0}$, for zero and finite values of the interaction couplings. Our calculations indicate the following behavior: when the two components coexist without interaction, the turning-point method, indicated by the marginal curve $\omega^2_{n=0}=0$ (shooting), agrees with the $\omega^2_{n=0}=0$ from the Generalized Residual Method (GRM) as described in Appendix \ref{app:GRM}, to within $7\times10^{-4}$ in $\mu'$, as seen in the left upper plot.

Also,  as shown in the right upper plot of Fig.~\ref{fig:chemSpc05}, the Kain formalism for purely gravitationally interacting two-fluid oscillations \cite{Kain:2020zjs}, labeled with $\omega^2_{n=0}=0$ (two fluid), is equivalent to the GRM formalism, indicated by $\omega^2_{n=0}=0$ (GRM). As discussed in the previous section, the equality between our two-component formalism in the free case and that of Kain's in the limit of equal radial displacements for both fluids, $\zeta_{X=n}=\zeta_{Y=d}$, yields the reduced two-fluid problem
\begin{multline}
\frac{d}{dr}\left(\Pi_X \frac{d\zeta_X}{dr}\right)
+\left(Q_X+\omega^2W_X\right)\zeta_X
+\sum_{Y\ne X} A_{XY}\zeta_Y=0,
\label{eq:Kain}
\end{multline}
where relative displacements were discarded (see Ref.~\cite{Kain:2020zjs} for details on the explicit functions $\Pi_X$, $Q_X$, $W_X$, $A_{XY}$, $B_{XY}$, and $C_{XY}$). Moreover, the two-fluid marginal curve with the GRM method agrees with det$[J_N]=0$ to $10^{-6}$.

As for the interacting case, shown in the lower panels of Fig.~\ref{fig:chemSpc05}, our conclusions remain the same.  For $g_{nd}=1.5\times10^{-2}$, the two criteria still agree to within $\lesssim2\times10^{-3}$ in $\mu'$ (Fig.~\ref{fig:chemSpc05}, lower right). By looking back at the $M$--$\mu'_n$ diagrams for free and coupled DM with neutrons in Figs.~\ref{fig:mr05g0} and \ref{fig:mr05gInt} (right upper plots), one characterize which regions are stable in both diagrams. In marked contrast to any past study for one-component stars, NS having low $\mu'_d$ yield still stable configurations even when $dM/d\mu'_n<0$, then passing in a stable manner through $dM/d\mu'_n=0$ and reaching almost the one-component maximum.  This happens because along a line of fixed $\mu_d'$ both $N_n$ and $N_d$ change, so $dM/d\mu_n'=\mu_n^\infty dN_n/d\mu_n'+\mu_d^\infty dN_d/d\mu_n'$ is not an indicator for stability. The same happens for purely gravitationally interacting two-fluid stars \cite{Kain:2020zjs}. For increasing $\mu'_d$, the same trend happens with the main difference that the one-component maximum does not represent the maximally stable configuration before collapse but (just for $m_d=0.5$ GeV) at little lower values. Similar results were reported by Ref. \cite{Kain:2020zjs} for two-fluid stars.

We also display results for larger $m_d$ and finite dark-neutron couplings in Figs.~\ref{fig:mr1gInt} and \ref{fig:mrRad15int}. In the upper panels of Fig. \ref{fig:mr1gInt} we display the mass-maximal radius and mass-$\mu'_n$ for dark fermions with $m_d=1$ GeV and neutrons. These last relations are just slightly modified (not shown) compared to the free case $g_{nd}=0$. One can see that since $m_d \sim m_n$, the large DM halos are smaller at low $M$ and decrease even more at high $\mu'_n$. Besides, as it happens with two-fluid stars with $m_d>m_n$ \cite{Kain:2020zjs,Kain:2021hpk}, the neutron stellar radii are smaller at low $\mu'_n< \mu'_d$ until $\mu'_n = \mu'_d$ and $R_n$ begins to increase just at high $M$ (where $R_d < R_n$) at the core of the massive NS. Since these NSs are gravitationally bound, $R_n$ need to decrease until reaching the maximum mass before gravitational collapse. 

The agreement between stability regions for both $g_{nd}=0$ (not shown explicitly) and $g_{nd}=5\times10^{-3}$ using static and dynamic criteria is still present at low $\mu'_n$ and high $\mu'_d$ (Fig.~\ref{fig:mr1gInt}, right left) to $\lesssim2\times10^{-4}$ in $\mu'$. We also verify that no thermodynamic unstable chemical-potential regions with det $[\boldsymbol{\chi}]<0$ were found, in particular inside the radially stable regions and its boundaries.

Now we discuss the case for a heavier dark fermion mass of $m_d=1.5$ GeV plotted in Fig. \ref{fig:mrRad15int} where the same analysis leads to the following features for $g_{nd}=0$ and $1.5\times 10^{-2}$: the DM halos become even smaller than the previous case for $m_d=1$ GeV, thus being dominant for low-$\mu'_n$ NSs. As one increases $\mu'_n$, the DM halo cease to exist being eventually located at the NS interiors until the maximum mass is reached. However, since the presence of these heavy dark fermions induce high energy densities, their central pressures are reduced to compact objects with lower maximum masses with sizable difference on their mass-radius relations, where their radii is chosen from $R$=max$(R_n,R_d)$. In other words, although generically large $m_d$ favor DM cores while lower $m_d$ manifest as halos, only the interaction strength between baryonic and dark components might make those statements precise. Besides, as present in the previous cases, the one-component maximum mass stars are no longer the maximally stable ones in the two-component case. In fact, now the stability region for $\mu'_n$ is significantly increased for higher $\mu'_d$. 

We also found good agreement between the static and dynamic criteria for the free limit (not shown) and interacting case with $g_{nd}=1.5\times10^{-2}$  (shown in Fig.~\ref{fig:mrRad15int}): the maximum separation of the two curves is $1\times10^{-3}$ in $\mu'$. In the right lower panel of Fig. \ref{fig:mrRad15int} we display the frequency maps for the eigenfrequencies of the fundamental mode for these fermions, where one can see slight modification in the shape of the stable area for the interacting case compared to the free one (highlighted in the zoom inset).

After showing these results, we are ready to analyze why the agreement between the static and dynamical stability criteria occurs in the interacting case. When building the two-component turning-point criterion det $[J_N]=0$, we use Eq.~(\ref{eq:Variat2}) relating the extrema of $M$ to $\delta \mu_1$ and $\delta \mu_2$ by employing the first law of thermodynamics $d\epsilon=\mu_n dn_n + \mu_d dn_d$ which, in general, captures information about the interactions being present between the components. On the other hand, the first law for $d\epsilon$ was also used when building $\Gamma^*$ to be introduced into the pulsation equations. In particular, $\chi_{nd} \in \Gamma^*$ couples components and measures the combined interactions between components. In this way, the static turning-point method carries information about interactions between components from the equilibrium TOV equations (solved considering the interaction terms in $P$ and $\epsilon$) which allow us to build $N_i(\mu_{n,c},\mu_{d,c})$, whereas the dynamical criterion considers interactions through $\chi_{nd}$. Within our present calculations, the two criteria agree to $\lesssim2\times10^{-3}$ for all coupling strengths studied.

On the other hand, the locking condition (Eq. (\ref{eq:n1n2})), $\Delta(n_d/n_n)=0$ for every fluid element (independent of $\chi_{nd}$), is physically similar to the situation when the composition is {\it frozen}, as explored in Refs. \cite{Ghosh:2024auj,Canullan-Pascual:2024jsu}. In those works, where just one-component EoSs were used, it is well established that one must compare the microscopic reaction time scale $\tau_{\rm reac}$ (usually weak nuclear interactions) against the radial oscillation period, $\tau_{\rm osc}$. When $\tau_{\rm reac} \gg \tau_{\rm osc}$, one says that the fluid's composition is frozen since chemical equilibrium is not reached.

In this sense, it is safe to say that the multicomponent approach is a kind of non-trivial generalization of the frozen composition scenario without the requirement of chemical equilibrium for infinitely large reaction timescales, i.e. $\tau_{\rm reac} \to \infty$. For one-component frozen adiabatic indices \cite{Ghosh:2024auj,Canullan-Pascual:2024jsu}, the maximal mass $M_{\rm max}$ does not represent the maximally radially stable configuration with $\omega^2_{n=0}\to 0$ but it appears at larger central densities (how far in density  depends on the precise particle populations). Interestingly, this effect of going beyond $M_{\rm max}$ was also discovered in two-fluid stars in the non-interacting case by Kain \cite{Kain:2020zjs} depending on the DM parameters. In our present scenario, this additional stability window beyond $M_{\rm max}$ occurs because the (multicomponent) pressure out of chemical equilibrium is stiffer compared to the fully equilibrated one, thus favoring additional stability. However, although our effective $\Gamma^*$ (which measures the compressibility of matter while oscillating) is nontrivially modified, it does not introduce differences between computing marginal stability curves through the static turning-point or the dynamical radial oscillation method because both methods capture the effect of interactions by different (but correlated) procedures, as already discussed.

%%%%%%%%%%%%%%%%%%%%%%%%%%%%%%%%%%%%%%%%
\section{Summary and outlook}
\label{sec:5}
%%%%%%%%%%%%%%%%%%%%%%%%%%%%%%%%%%%%%%  

We devised a new way to determine the dynamical stability of compact stars consisting of multicomponent fluids with separately conserved charges against adiabatic and linear radial oscillations. Starting from the Kodama-Yamada equations for the radial distributions of $\alpha$ chemical potentials (associated with the $\alpha$ particles present with corresponding $\alpha$ Noether conserved charges) inside a one-fluid energy-momentum tensor, we critically realized that this one-fluid property with a unique four-velocity forces us to just have one radial displacement of each volume element (containing the $\alpha$ interacting particles). Then, the fluid elements oscillate radially following the original Chandrasekhar's description who derived his pulsation equations for barotropic equations of state at finite entropy per baryon (commonly taken to be zero). Notice that this is in marked contrast to the two-fluid approach where noninteracting fluids mean that the fluid elements of each one oscillate with a different four-velocity.

In order to further compare our results with widely known one-component stability criteria, we generalized the classical turning-point criterion related to the extrema of the gravitational mass $M$ and baryon charge $N_B$ for small variations of the central energy densities. We obtained a generalized turning-point method for small variations of the central chemical potentials and found that the criterion is similar to that of two-fluid stars based upon the vanishing determinant of the conserved-charge matrix $\partial N_i/ \partial \mu_j$.

Our main finding is the emergence of a generalized version of the adiabatic index $\Gamma^*$, which we call effective, since it effectively carries all the information about the matter compressibility coming from each matter component, and, more importantly, the thermodynamic coupling between them when interacting. Apart from obtaining $\Gamma^*$ (which carries information about thermodynamic coupling in a non-linear way), one also needs to perform a full positive-definiteness test of a susceptibility matrix throughout the relevant thermodynamic domain.
  
In order to apply these new ideas to a more realistic scenario, we considered the two-component radial oscillation formalism within a toy model for interacting neutrons with DM fermions for different values of the dark masses and neutron-DM couplings that respect thermodynamic stability and causality. For the case of zero coupling, we found agreement to within $10^{-3}$ in the central chemical potentials between the static criteria based on the condition $\det{[\partial N_i/ \partial \mu_j]}=0$ and the radial oscillation frequencies for the maximally stable configurations where $\omega^2_{n=0}=0$.  The same level of agreement ($\lesssim2\times10^{-3}$) is found for all interacting cases. In that sense, the composition lock in the multicomponent fluid is similar to oscillations with frozen composition \cite{Ghosh:2024auj,Canullan-Pascual:2024jsu}, where no chemical equilibrium is reached assuming that the weak-interaction timescale is much larger compared to the radial period. Of course, our toy model was used to highlight this important feature and realistic models should be used in future studies.

We also discussed the connection of our framework to Carter's full two-fluid formalism usually employed in superfluid matter present in NSs \cite{Gavassino:2019wzd}. As proven in Appendix \ref{appendix2}, one can obtain our one-fluid two-component pulsation equations and $\Gamma^*$ only after imposing dynamical locking of the perturbations and using the summed constrained Euler equation. This discards the relative displacement (counter-moving modes) and just keeps the comoving oscillating term. On the other hand, we also prove in Appendix \ref{appendix3} that Kain's two-fluid radial oscillation equations are obtained from Carter's equations when the entrainment is vanishing. In that sense, if one desires to consider two interacting fluids in general relativity even without spherical symmetry, Carter's formalism is the appropriate one.

Finally, some attempts to include interactions between DM/dark energy and baryonic matter in a one-fluid approach have been presented in the literature (see Refs. \cite{Issifu:2026ehm,Lopes:2024ixl,Araujo:2025tlv,Issifu:2026diw,Issifu:2026kik,RafieiKarkevandi:2026rxx,Pretel:2026yck} and references therein). However, their stability analysis is purely one-component in nature. In that sense, the radial stability of these models {\it should be} explored using our formalism. Furthermore, we stress that our formalism is also valid for $\alpha>2$ components. The stability criterion is applicable to DM admixed in NSs as well as to any other situation where the chemical potentials are independent to each other. 
In particular, the radial stability of astrophysical objects can be assessed now in our formalism where there are two fluids present with separately conserved charges which are mutually interacting. One can also take the Newtonian limit of our equations to deal with the two-component DM-electron interactions in dark white dwarfs could also be explored.

The study of the evolution of proto-neutron stars with trapped neutrinos needs to consider in addition to the baryon and charge chemical potential the three possible neutrino chemical potentials. Under certain kinematical conditions the neutrino fluids could form chemically but not kinetically decoupled components (if muons or taus are not present) modifying the radial stability of proto-neutron star configurations. 
Furthermore, our formalism can be used to study directly the radial stability of 3D EoS having baryon, electric charge and strangeness conservation laws, $(\mu_B, \mu_Q, \mu_S)$, where similar susceptibilities appear, among others \cite{Cruz-Camacho:2024odu}. This situation could be of interest when the dynamical timescale becomes shorter than the weak timescale for strangeness equilibration. 
Similar lines of exploration consider isospin matter in pion stars, where lepton and isospin (charge) chemical potentials are present \cite{Brandt:2018bwq} as well as realistic neutron star merger scenarios where baryon and isospin are mutually conserved due to matter being out of beta-equilibrium \cite{Alford:2018lhf,Alford:2021ogv}.

%%%%%%%%%%%%%%%%%%%%%%%%%%%%%%%%%%%%%%%%%%%%%%%%%%%%%%%%%%%%%%%%%%%%%%%%%%%%%5
\begin{acknowledgments}
 J.C.J. is supported by Conselho Nacional de Desenvolvimento Científico e Tecnológico (CNPq) with Grants No. 151390/2024-0 and 201218/2025-9.  J.C.J is grateful for the kind hospitality of the astrophysics group at Goethe University Frankfurt, where this work was initiated. F.H. is supported by the Homer L.~Dodge Postdoctoral Fellowship at the University of Oklahoma. 
 J.S.B. acknowledges support by the Deutsche Forschungsgemeinschaft (DFG, German Research Foundation) through the CRC-TR 211 'Strong-interaction matter under extreme conditions'– project number 315477589 – TRR 211.
 L.T. acknowledges support by the grant CEX2020-001058-M of the Spanish program ``Unidad de Excelencia María de Maeztu", financed by MCIN/AEI/10.13039/501100011033, the MaX-CSIC Excellence Award MaX4-SOMMA-ICE, the projects PID2022-139427NB-I00 and PID2025-168786NB-I00 financed by the Spanish MCIN/AEI/10.13039/501100011033 and ERDF/EU, the Grant CIPROM 2023/59 of Generalitat Valenciana and the European Union’s Horizon Europe research and innovation programme under Grant Agreement No. 101292522 (HADRON-2030). Artificial intelligence (AI) tools were used to refine the language and discussions of certain analytical and numerical calculations. The authors independently verified all results. 
\end{acknowledgments}
%%%%%%%%%%%%%%%%%%%%%%%%%%%%%%%%%%%%%%%%%%%%%%%%%%%%%%%%%%%%%%%%%%%%%%%%%%%%%%

%%%%%%%%%%%%%%%%%%%%%%%%%%%%%%%%%%%%%%%%%%%%%%%%%%%%%%%%%%%%%%%%%%%%%%%%%%%%%%
\appendix
\section{LIMITATIONS OF APPLYING SEPARATE BAROTROPIC DENSITY FORMULAS TO AN INTERACTING MIXTURE}
\label{appendix1}
%%%%%%%%%%%%%%%%%%%%%%%%%%%%%%%%%%%%%%%%5

For simplicity we consider just the two-component case but the results are true for a system with $\alpha$ components. The two-component Gibbs-Duhem relation reads
\begin{equation}
\epsilon + P= \sum_{i=1,2}n_i\mu_i=n_1\left(\frac{\partial \epsilon}{\partial n_1}\right)_{n_2}+n_2\left(\frac{\partial \epsilon}{\partial n_2}\right)_{n_1}.
\end{equation}
Remembering that the key point when deriving the Kain's fluid density $n^*_i$ (Eq. (\ref{eq:fluidD})) is to express it in terms of the energy density and pressure, we realize that we cannot separate the dependence of $n_1$ from $n_2$ as in the two fluid case, where the pure gravitational interaction separate the thermodynamic contributions of each fluid as $\epsilon_i+P_i=(d\epsilon_i/dn_i)n_i$ for $i=1,2$.

One can realize that one possible, generally unjustified way to attempt this separation among particle densities is to put a fixed value of one of the chemical potential and its particle density simultaneously, e.g. $\mu_2 \to \tilde{\mu}_2$=constant and $n_2 \to \tilde{n}_2$=constant. Then, one has
\begin{equation}
  \epsilon + P - \tilde{n}_2\tilde{\mu}_2
  = n_1\left(\frac{d \epsilon}{d n_1}\right),
\end{equation}
where the derivative is now total since $\epsilon$ runs just with $\mu_1$.
One can reorganize terms and get a differential equation
\begin{equation}
  \frac{d\epsilon}{\epsilon+P-\tilde{n}_2\tilde{\mu}_2}=\frac{dn_1}{n_1}.
\end{equation}
This last equation with the total differential $d\epsilon = (d\epsilon/d\mu_1)d\mu_1$ gives our desired expression (with $\#$ as an integration constant unimportant for extrema)
\begin{align}
  n^*_1 &= (\#)\,\exp\!\left(\int \frac{(d\epsilon/d \mu_1)\,d \mu_1}{\epsilon+P-\tilde{n}_2\tilde{\mu}_2}\right),
\end{align}
and a similar expression for $n^*_2$. Unfortunately, this procedure fails badly because fixed $\tilde{\mu}_2$ and $\tilde{n}_2$ violate thermodynamic consistency which demands a varying behavior of these quantities at the stellar interior.

%%%%%%%%%%%%%%%%%%%%%%%%%%%%%%%%%%%%%%%%%%%%%%%%%%%%%%%%%%%%%%%%%%%%
\section{INTERACTING TWO-COMPONENT FORMALISM FROM CARTER'S TWO-FLUID FRAMEWORK}
\label{appendix2}
%%%%%%%%%%%%%%%%%%%%%%%%%%%%%%%%%%%%%%%%%%%%%%%%%%%%%%%%%%%%%%%%%%%%   

In order to prove the physical consistency of our modified TOV equations for the chemical potentials and modifications caused on the radial oscillation equations through the effective adiabatic index $\Gamma^*$, we re-derive these equations from the Carter's two-fluid variational framework summarized in the work of Comer, Langlois, and Lin (CCL) \cite{Comer:1999rs}. There are two key features to be taken into account along our derivation: entrainment is present and the two fluid four-velociities will be the same. Only key steps are displayed. From now on, we use the signature $(-,+,+,+)$ and put $G=1$.

%%%%%%%%%%%%%%%%%%%%%%%%%%%%%%%%%%%%%%%%%%%
\subsection*{Two-Component TOV equations}

In order to make our derivation generic, we relabel the two Carter fluid variables and indices `$n$' and `$p$' by \(1\) and \(2\). Then, the scalar number densities are \(n_1\) and \(n_2\), the four velocities are \(u_1^\mu,u_2^\mu\)  (with $u_{1\mu}u_1^\mu=u_{2\mu}u_2^\mu=-1$) and the number-current four-vectors are given by
\begin{equation}
 n_1^\mu=n_1u_1^\mu,\qquad
 n_2^\mu=n_2u_2^\mu .
\end{equation}
Then, the Carter momenta are written as
\begin{equation}
 \mu_{1\mu}=B_1n_{1\mu}+An_{2\mu},\qquad
 \mu_{2\mu}=B_2n_{2\mu}+An_{1\mu},
\end{equation}
where $A=-(\partial \Lambda / \partial y^2)$, $B_1=-2 (\partial \Lambda / \partial n^2_1)$, and $B_2=-2(\partial \Lambda / \partial n^2_2)$. These quantities depend on $n^2_1=-n^{1\mu} n_{1\mu}$, $n^2_2=-n^{2\mu} n_{2\mu}$, and $y^2=-n_{1\mu}n^{\mu}_2$. Moreover, the Carter's master function is defined by
\begin{equation}
\Lambda = \Lambda (n^2_1, n^2_2, y^2).
\end{equation}
Carter's formalism has its energy-momentum tensor as
\begin{equation}
T^\alpha_{~~\nu}= \Psi \delta^\alpha_{~~\nu}+n^\alpha_1 \mu_{1\nu}+n^\alpha_2 \mu_{2\nu},
\end{equation}
with $\Psi = \Lambda - n^\alpha_1 \mu_{1\alpha} -n^\alpha_2 \mu_{2\alpha}$.

For the present work, the imposition of spherical symmetry, staticity, and absence of radial profile flux imply both currents to be parallel to the timelike Killing vector, then
\begin{equation}
u^\mu_1=u^\mu_2=u^\mu,
\end{equation}
with $u^\mu=e^{-\nu/2}(1,0,0,0)$. Hence $n^\mu_x=n_x u^\mu$ ($x=1,2$). Then, the conjugate covectors must have the form $\mu_{x\mu}=\mu_x u_\mu$. Notice that the entrainment coefficient $A$ is not required to be null. With these relations, one obtains
\begin{equation}
 \mu_{1\mu}=(B_1 n_1 + An_2)u_{\mu}, \hspace{0.5cm}
 \mu_{2\mu}=(B_2 n_2 + An_1)u_{\mu}.
\end{equation}
Therefore, the scalar chemical potentials are
\begin{equation}
 \mu_{1}=B_1 n_1 + An_2, \hspace{0.5cm}
 \mu_{2}=B_2 n_2 + An_1.
 \label{app:twoChemGen}
\end{equation}
Then, the Carter's Euler equations become
\begin{equation}
 n^{\mu}_{x}\nabla_{[\mu}\mu_{x\nu]}=0,
\end{equation}
for $n^\mu_x= n_x u^\mu$  and $\mu_{x\nu}=\mu_x u_\nu$ give $u^\mu \nabla_{[\mu} (\mu_x u_{\nu]})=0$. Expanding the antisymmetrization,
\begin{equation}
u^\mu [ (\nabla_\mu \mu_x)u_{\nu} +\mu_x \nabla_{\mu} u_{\nu} - (\nabla_{\nu}\mu_x ) u_{\mu} -\mu_x \nabla_{\nu}u_{\mu} ]=0.
\label{app:antisym}
\end{equation}
For the static configuration, one has $u^r=0$ and $\mu_x = \mu_x (r)$, which yields $\nabla_r \mu_x = {d\mu_x}/{dr}$ and $u_{\mu} \nabla_r u^{\mu}=0$. Since $u^\mu\nabla_ru_\mu=\tfrac12\nabla_r(u^\mu u_\mu)=0$ and $\mu_xu^\mu\nabla_\mu u_r=\mu_x a_r$ with the four-acceleration $a_r=\nu'/2$ of the static observers, then the $\nu=r$ component is
\begin{equation}
\frac{d\mu_x}{dr}+\mu_x\,u^\mu\nabla_\mu u_r=\frac{d\mu_x}{dr}+\mu_x\frac{\nu'}{2}=0 .
\end{equation}
For our case of $u^t=\exp (-\nu/2)$ and $u_t=-\exp (\nu/2)$, we get (with $x=1,2$)
\begin{equation}
\frac{d\mu_x}{dr} +\frac{1}{2}\frac{d\nu}{dr}\mu_x=0,
\end{equation}
which are the same equations derived by Kodama and Yamada \cite{1972PThPh..47..444K} through a highly non-trivial procedure and almost two decades before Carter's formalism existed.
%%%%%%%%%%%%%%%%%%%%%%%%%%%%%%%%%%%%%%%%%%%%%%%%%%%%
\subsection*{Two-Component Sturm-Liouville Problem}

Our spherically-symmetric system has now a master function given by
\begin{equation}
\bar{\Lambda}(n_1,n_2)\equiv \Lambda(n^2_1, n^2_2, y)|_{y^2=n_1 n_2},
\end{equation}
Additionally, in this symmetric situation, one can construct from the scalar chemical potentials (again $x=1,2$)
\begin{equation}
\mu_{x\mu}= \mu_x u_{\mu},
\end{equation}
i.e., the two momenta remain distinct even if there is only one four-velocity.

Having this new information at hand, we pass to insert them into Carter's energy-momentum tensor to obtain
\begin{equation}
T^\alpha_{~~\nu}= \Psi \delta^{\alpha}_{~~\nu} +(n_1 \mu_1 + n_2 \mu_2)u^\alpha u_\nu.
\end{equation}
However, $n_1 \mu_1 + n_2 \mu_2 = \Psi - \Lambda = \epsilon+p$ and again $\Psi=p$. Then, one recovers the single fluid energy-momentum tensor even if it internally has two interacting components. In few words, gravity sees one perfect fluid.

In order to derive the radial oscillation equations from the Carter's formalism, one first needs to realize that the aligned \emph{background} currents do not by themselves eliminate relative motion in the perturbations: CLL's perturbed problem contains two independent displacements $W_1,W_2$ (co-moving and counter-moving degrees of freedom). The single-displacement sector is an additional model assumption (an internal force locking the components), under which the sum of the two Euler equations reproduces the one-fluid problem below; this sector is a constrained subspace of the full two-fluid problem. A further dynamical locking assumption is $\xi_x\equiv \xi$ and $W_x \equiv W$ (in the CLL language). Then, replace $B_1 n_1 W + A n_2 W =\mu_1 W$ and $B_2 n_2 W + A n_1 W=\mu_2 W$ in Eq. (47) of the CLL paper, and use some thermodynamic identities to derive the usual Chandrasekhar's one-fluid Sturm-Liouville problem. In doing that algebraic and differential derivation, one still has to deal with the Lagrangian displacements $\Delta n_x$ satisfying
\begin{equation}
\frac{\Delta n_1}{n_1}=\frac{\Delta n_2 }{n_2}\equiv -\mathcal{C},
\end{equation}
where $\mathcal{C}= \exp (-\lambda/2)/r^2 (d/dr)(r^2 e^{\lambda/2} \xi)+\delta\lambda/2$. In other words, by having just one radial displacement, we get $\Delta n_x=-n_x \mathcal{C}$ or $\Delta n_2 / \Delta n_1 = n_2/n_1$. This is important when determining the effective adiabatic index $\Gamma^*$, which in the CLL terminology of $\mathcal{A}^0_0, \mathcal{B}^0_{10}, \mathcal{B}^0_{20}$ ($\mathcal{B}^0_0 , \mathcal{C}^0_0$ in CLL's language) can be combined with $\Delta p =(\partial p/ \partial \mu_1) \Delta \mu_1 + (\partial p/ \partial \mu_2) \Delta \mu_2$ (and a similar relation for $\Delta \epsilon$) and $n_2/n_1$ (which determines the correct adiabatic path in the two-dimensional thermodynamic space), to yield $\Gamma^*$ in terms of $\boldsymbol{\chi}^{-1}$ (following the steps of Sec. \ref{sec:3}) now explicitly connecting our formalism to the CLL by
\begin{equation}
  \boldsymbol{\chi}^{-1}
  =
\begin{pmatrix}
    \mathcal{B}^0_{10} & \mathcal{A}^0_{0}\\
    \mathcal{A}^0_{0} & \mathcal{B}^0_{20}.
  \end{pmatrix},
\end{equation}
thus $\mathcal{A}^0_{0}$ being the mixed derivative term $\mathcal{A}^0_{0}=(\boldsymbol{\chi}^{-1})_{12}=-\chi_{12}/{\rm Det}\boldsymbol\chi$. This is the mixed Hessian of the restricted master function $\bar\Lambda(n_1,n_2)$ and it receives contributions from any non-additive dependence of $\Lambda$ on $(n_1^2,n_2^2)$ as well as from $A=-\partial\Lambda/\partial y^2$. This avoids  $\bar\Lambda(n_1,n_2)$ being simply separated into two independent terms.

%%%%%%%%%%%%%%%%%%%%%%%%%%%%%%%%%%%%%%%%%%%%%%%%%%%%%%%%%%%%%%%%%%%%%%%%%%%%%%
\section{KAIN'S TWO-FLUID FORMALISM FROM CARTER'S TWO-FLUID FRAMEWORK}
\label{appendix3}
%%%%%%%%%%%%%%%%%%%%%%%%%%%%%%%%%%%%%%%%5

We show how to obtain Kain's \cite{Kain:2020zjs} two-fluid TOV equations and Sturm--Liouville problem from the generalized work of Comer, Langlois, and Lin \cite{Comer:1999rs} (CLL) based on the Carter's two-fluid variational framework. Two relevant features should be kept in mind: purely gravitational interactions between fluids mean no entrainment, while the two four-velocities are still different. Only key steps are displayed.
\subsection*{Two-Fluid TOV equations}

Kain's two fluids correspond to the master function
\begin{equation}
 \Lambda (n^2_1, n^2_2)\equiv \Lambda_1(n^2_1) +\Lambda_2(n^2_2)
\end{equation}
implying $A=-(\partial \Lambda/\partial x^2)=0$, i.e. no entrainment and Eq. (\ref{app:twoChemGen}) becomes
\begin{equation}
 \mu_{1}=B_1n_{1},\qquad
 \mu_{2}=B_2n_{2},
\end{equation}
which one can replace in the Carter's equations to get
\begin{equation}
\frac{d (B_x n_x)}{dr} +\frac{1}{2}\frac{d\nu}{dr}B_x n_x=0,
\end{equation}
although it is not useful in the present context and it can be left in terms of the chemical potentials. On the other hand, one can define the total energy density from the master function as $\epsilon=-\Lambda=\epsilon_1(n_1)+\epsilon_2 (n_2)$. Then, by applying thermodynamic relations, one gets
\begin{equation}
\frac{dp_x}{dr}=-\frac{1}{2}\frac{d\nu}{dr} n_x \mu_x=-\frac{1}{2}(\epsilon_x+p_x)\frac{d\nu}{dr}.
\label{app:TOV2}
\end{equation}
Now, in the Carter's energy-momentum tensor (with $\Psi$ as the generalized pressure)
\begin{equation}
T^\mu_{~~\nu}=\Psi \delta^\mu_{~~\nu} +n^\mu_1 \mu_{1\nu}+n^\mu_2 \mu_{2\nu},
\end{equation}
one can replace $p=\Psi=\Lambda + n_1 \mu_1 + n_2 \mu_2$ and since there is no entrainment, one can write $p=-\epsilon_1 + n_1 \mu_1 -\epsilon_2 + n_2 \mu_2=p_1+p_2=\Psi$. Then, using $n^\mu_x \mu_{x\nu}= n_x \mu_x u^\mu_x u_{x\nu}$ and the thermodynamic identity $n_x \mu_x = \epsilon_x+p_x$, we obtain in full covariant manner
\begin{align}
T^{\mu\nu} &= (\epsilon_1 +p_1)u^\mu_1 u^{\nu}_1 + p_1 g^{\mu\nu}
 + (\epsilon_2 +p_2)u^\mu_2 u^{\nu}_2 + p_2 g^{\mu\nu} \nonumber \\
&\equiv T^{\mu\nu}_1 + T^{\mu\nu}_2 = \sum_{X=1,2}T^{\mu\nu}_X.
\end{align}
Besides, from Einstein equations one gets the equation for the two-fluid total gravitational mass and the metric function $\nu$. Then, putting this last equation in Eq. (\ref{app:TOV2}), one obtains the typical two-fluid structure equations in terms of their independent and barotropic EoSs, $p_x (\epsilon_x)$.

%%%%%%%%%%%%%%%%%%%%%%%%%%%%%%%%%%%%%%%%%%%%%%%%%%%%%%
\subsection*{Thermodynamic Identities, Radial Variables \break and Metric Perturbations}
The Carter coefficients (traditionally denoted by \(B\) and \(C\))
become \(B_1\) and \(B_2\), i.e.
\begin{equation}
 \mathcal{B}_{10}^0
 =B_1+2n_1^2\frac{\partial B_1}{\partial n_1^2}
 =\frac{d\mu_1}{dn_1},
 \qquad
 \mathcal{B}_{20}^0=\frac{d\mu_2}{dn_2}.
\end{equation}
The thermodynamic identities then give
\begin{equation}
 \frac{dp_1}{d\epsilon_1}
 =\frac{n_1^2 \mathcal{B}_{10}^0}{h_1},
 \qquad
 \frac{dp_2}{d\epsilon_2}
 =\frac{n_2^2 \mathcal{B}_{20}^0{}}{h_2}.
\end{equation}
where $h_x\equiv \epsilon_x+p_x=\mu_x n_x$. Defining
\begin{equation}
 \gamma_x=
 \frac{h_x}{p_x}\frac{dp_x}{d\epsilon_x},
 \qquad x\in\{1,2\},
\end{equation}
one obtains
\begin{equation}
 n_1^2 \mathcal{B}_1^0{}_0=\gamma_1p_1,
 \qquad
 n_2^2 \mathcal{B}_2^0{}_0=\gamma_2p_2 .
\end{equation}
From one side, Comer, Langlois, and Lin \cite{Comer:1999rs} defined their Lagrangian radial displacements as (with $l=0$)
\begin{equation}
 \delta\xi_x^r
 =e^{-\lambda/2}\frac{W_x}{r},
\end{equation}
whereas Kain defines the Lagrangian coordinate displacement as \(v_x=\dot{\xi}_x\). Thus
\begin{equation}
 W_x=re^{\lambda/2}\xi_x .
\end{equation}
Besides, Kain's displacement variable is
\begin{equation}
 \zeta_x=r^2e^{-\nu/2}\xi_x,
\end{equation}
so that
\begin{equation}
 \xi_x=\frac{e^{\nu/2}}{r^2}\zeta_x,
 \qquad
 W_x
 =\frac{e^{(\lambda+\nu)/2}}{r}\zeta_x .
\end{equation}

For the metric perturbations, CLL defines them as
\begin{equation}
 \delta g_{tt}=-e^\nu H_0,\qquad
 \delta g_{rr}=-e^\lambda H_2,
\end{equation}
and identifying it with Kain's notation, one gets
\begin{equation}
 H_0=\delta\nu,\qquad H_2=-\delta\lambda .
\end{equation}
Moreover, the algebraic part of CLL's Eq.~(46) becomes
\begin{equation}
 H_2=8\pi e^{\lambda/2}
 \left(\mu_1 n_1W_1+\mu_2 n_2W_2\right).
\end{equation}
Then, by using $h_x$'s definition, we get
\begin{equation}
 \delta\lambda
 =-8\pi r e^\lambda
 \sum_y h_y\xi_y .
\end{equation}
This is precisely the metric perturbation used by Kain.

%%%%%%%%%%%%%%%%%%%%%%%%%%%%%%%%%%%%%%%%%%%%%%%%%
\subsection*{(Eulerian) Energy Density \break and Pressure Perturbations}

Combining CLL's Eq. (44) for the Lagrangian displacement $\Delta n_x$ ($l=0$), the relation between $W_x$ and $\xi_x$, convert to Eulerian coordinates $\delta n_x$ (as in Kain's derivation), the TOV equation $P'_x=-(\nu'/2)h_x$, plugging $H_2=-\delta \lambda$, and $\Delta \epsilon_x=\mu_x \Delta n_x$, one gets
\begin{equation}
 \delta\epsilon_x
 =
 4\pi r e^\lambda h_x
 \sum_y h_y(\xi_y-\xi_x)
 -
 \frac{1}{r^2}
 \frac{d}{dr}\left(r^2h_x\xi_x\right).
\end{equation}
Now, for the Eulerian pressure perturbation, combining
\begin{equation}
 \Delta p_x
 =\frac{dp_x}{d\epsilon_x}\Delta\epsilon_x
 =\frac{\gamma_xp_x}{h_x}\Delta\epsilon_x,
\end{equation}
and $p_x'=-({\nu'}/{2})h_x$, one finds
\begin{equation}
 \delta p_x
 =
 -\xi_xp_x'
 -\gamma_xp_xD_x
 +\gamma_xp_xG_x .
\end{equation}
where
\begin{equation}
 D_x\equiv
 \frac{e^{\nu/2}}{r^2}
 \frac{d}{dr}
 \left(r^2e^{-\nu/2}\xi_x\right),
\end{equation}
\begin{equation}
 G_x\equiv
 4\pi r e^\lambda
 \sum_y h_y(\xi_y-\xi_x),
\end{equation}
In terms of Kain's variable \(\zeta_x\), this reduces to
\begin{equation}
 \begin{aligned}
 \delta p_x={}&
 -\frac{e^{\nu/2}}{r^2}
 \left(p_x'\zeta_x+\gamma_xp_x\zeta_x'\right)
 \\[1mm]
 &+\frac{4\pi e^{\lambda+\nu/2}}{r}
 \gamma_xp_x
 \sum_yh_y(\zeta_y-\zeta_x).
 \end{aligned}
\end{equation}

%%%%%%%%%%%%%%%%%%%%%%%%%%%%%%%%%%%%%%%%%%%%%%%%%%%%%%%%%%%%%%%%%
\subsection*{The Dynamical Euler Equation \break and Sturm-Liouville Form}

In order to arrive to Kain's Eq. (50) for the linearized radial Euler equation, we start by using CLL's Eq. (47) with $A=0$, $\mu_x=B_x n_x$, and $\zeta_x (\xi_x)$ to get
\begin{equation}
 e^{-\nu/2}
 \frac{d}{dr}
 \left(e^{\nu/2}\delta p_x\right)
 +\frac12h_x\delta\nu'
 +\frac{\nu'}2\delta\epsilon_x
 =
 \frac{e^{\lambda-\nu/2}}{r^2}
 h_x\omega^2\zeta_x.
\end{equation}
Then, plugging in our previous results for $\delta p_x$, added it to CLL's Eq. (46) with $H'_0=\delta \nu$, $A=0$, $H_2$, $n^2_x \mathcal{B}^0_{x0}=\gamma_x p_x$, and $W_x (\xi_x)$ to get $(\delta \nu'/2)h_x$ plus the algebraic expression for $(\nu'/2)\delta \epsilon_x$, one recovers Kain's Eq. (55) after using
\begin{equation}
 N=e^{-\lambda}
 =1-\frac{2Gm_{\rm tot}}r,
 \qquad
 \sigma=e^{(\nu+\lambda)/2},
\end{equation}
and $\sigma_c$ is a dimensionless lapse-normalization constant that renders several coefficients dimensionless appearing with hats, for instance, $\hat{\sigma}$, in Kain's original derivation.

%%%%%%%%%%%%%%%%%%%%%%%%%%%%%%%%%%%%
\subsection*{Translation Dictionary}

Summarizing, the key correspondence between Kain's and CLL's formulation is
\begin{equation}
 A=0,\qquad H_0=\delta\nu.
\end{equation}
\begin{equation}
 H_2=-\delta\lambda,\qquad
 W_x=re^{\lambda/2}\xi_x .
\end{equation}
\begin{equation}
 \mu_x n_x=h_x
\end{equation}
\begin{equation}
 n_1^2 \mathcal{B}_{10}^0=\gamma_1p_1 \hspace{0.5cm} {\rm and} \hspace{0.5cm} n_2^2 \mathcal{B}_{20}^0=\gamma_2p_2.
\end{equation}
Thus Kain's radial equation is the metric-eliminated and rescaled (\(A=0\)) specialization of the CLL's system.

%%%%%%%%%%%%%%%%%%%%%%%%%%%%%%%%%%%%
\section{NUMERICAL RECIPES}
\label{appendix5}
%%%%%%%%%%%%%%%%%%%%%%%%%%%%%%%%%%%%%

 From the numerical standpoint, we use the Runge-Kutta-Fehlberg method with adaptive step size to solve our equations since the DM or NM cores become very small compared to the stellar one depending on the central chemical potentials, the dark particle masses, and interaction couplings. Besides, the shooting method is employed to compute $\omega^2_{n=0}$ for the pair of central chemical potentials, $\{\mu_1^{c},\mu_2^{c}\}$, thus allowing us to scan the whole chemical-potential space until $\omega^2_{n=0}$ becomes negative signaling the onset for instability, while configurations with marginal stability ($\omega^2_{n=0}=0$) can be viewed as maximally stable ones. Similar to the case of two-fluid radial oscillations \cite{Kain:2021hpk}, the computational cost is high due to the presence of different energy scales involved related to the dark particle masses, thus affecting the eigenfrequencies. Because of that, we additionally employed the aforementioned GRM to find directly maximally stable configurations with $\omega^2_{n=0}=0$ for a given pair $\{\mu_1^{c},\mu_2^{c}\}$. We verified that this practical technique reduces the computational cost and time by almost a factor of 30 per configuration for the toy model of Sec. \ref{sec:4}.

%%%%%%%%%%%%%%%%%%%%%%%%%%%%%%%%%%%%%%%%%%%%%%%%%%%%%%%%%%%%%%%%%%%%%%%%%%%%
\subsection*{A Practical Technique: \break The Generalized Residual Method}
\label{app:GRM}
%%%%%%%%%%%%%%%%%%%%%%%%%%%%%%%%%%%%%%%%%%%%%%%%%%%%%%%%%%%%%%%%%%%%%%

An important caveat when solving the multi-component pulsation equations is that the computational cost and time increase remarkably by at least two orders of magnitude compared to the barotropic problem.

At first sight, one might be tempted to think that the two-component criterion of stability based upon computing extrema of $\left\lbrace M, N_1,N_2 \right\rbrace$ is enough, as occurs in the two-fluid approach due to its full agreement with the two-fluid eigenfrequencies \cite{Kain:2021hpk,Kumar:2025oyx}. However, we will test explicitly in the next section if that is the case or not for two-component stars since $\Gamma^*$ has been non-trivially modified, as in frozen-composition scenarios \cite{Ghosh:2024auj,Canullan-Pascual:2024jsu}.

In that sense, we cannot yet avoid solving these pulsation equations to select physically realizable multi-component stars. Then, it becomes imperative to devise an additional practical method to obtain solutions for these equations that reduce the computational cost and time to get reliable results for the marginal-stability curve through different methods. Interestingly, a practical method was proposed for one-component one-fluid hybrid NSs by Ref. \cite{Mariani:2019vve} and later apparently re-invented independently in Ref. \cite{Zhang:2026ktx}.  

In the following, we generalize their method which we dub the \emph{Generalized Residual Method} (GRM). The basic idea goes as follows. Instead of computing explicitly the values of $\omega^2_{n=0}(\mu_1,\mu_2)$ for a given pair of central chemical potentials searching for the exact pair where $\omega^2_{n=0}\to 0$ is reached, we can compute the maximal-stability curve by setting $\omega^2_{n=0}=0$ directly into the pulsation equations (which in turn removes the term with $e^{\lambda-\nu}$) and locate the corresponding pair of maximally-stable central chemical potentials, $(\mu^{\rm max}_1,\mu^{\rm max}_2)$, that satisfies the boundary condition $\Delta P (R)=0$. We do this systematically by computing the \emph{surface residual}
\begin{equation}
  F(\mu_1,\mu_2)\equiv \Delta P(R;\left\lbrace \mu_1,\mu_2 \right\rbrace,\omega^2=0),
\end{equation}
i.e. the Lagrangian pressure perturbation evaluated at the stellar surface after a single zero-frequency integration for a pair of central $(\mu_1,\mu_2)$. Although the problem does not look like an eigenvalue problem anymore, the first-order system of equations is quickly solved as they are depending just on the TOV profiles, see Refs.~\cite{Mariani:2019vve,Zhang:2026ktx} for more details.

Thus, for a stellar family of two-component compact stars, the GRM technique indicates that for each trial pair $(\mu_1,\mu_2)$, we evaluate $F(\mu_1,\mu_2)$ until it changes its sign indicating the maximally stable configuration simultaneously satisfying $\Delta P=F=0$ and $\omega^2=0$. The found pair of values $(\mu_1=\mu^{\rm max}_1,~\mu_2=\mu^{\rm max}_2)$ generate the curve of final stability. A word of caution is in order. As occurs with the turning-point method, $F=0$ only tells us that some mode has $\omega^2_n=0$, but not necessarily the fundamental one for $n=0$. We verified that all two-component stars (inside and up to the first marginal curve in chemical potential space with $\omega^2_n=0$) have eigenfunctions $\xi$ and $\Delta P$ with no nodes, as expected from the fundamental mode eigenfrequencies. 

%%%%%%%%%%%%%%%%%%%%%%%%%%%%%%%%%%%%
\section{UNITS}
\label{appendix4}
%%%%%%%%%%%%%%%%%%%%%%%%%%%%%%%%%%%%%

In order to avoid numerical instabilities due to the mixture of energy scales when solving the structural and oscillation equations, we redefine all the thermodynamic and geometrical variables in terms of their dimensionless versions. By using \( G \equiv M_{\rm Pl}^{-2} \) (where \( M_{\rm Pl} \) is the Planck mass), one connects physical and dimensionless quantities~\cite{Hajkarim:2024ecp} through the Landau mass $M_L$ and radius $R_L$ as
\begin{eqnarray}
\mathcal{M}' = \frac{\mathcal{M}}{M_L}\,, \quad M_L = \frac{M_{\rm Pl}^3}{m_n^2}\,, \quad r' = \frac{r}{R_L}\,, \\ \quad R_L = \frac{M_{\rm Pl}}{m_n^2}\,, \quad\mu'_i = \frac{\mu_i}{m_i}\,,
\end{eqnarray}
where  \( m_n \) is the neutron mass. These scaling factors lead to the dimensionless thermodynamical variables as $P' = P / m_n^4 $ and $\epsilon'= \epsilon / m_n^4 $. Besides, the oscillation problem should be put dimensionless through $\Delta P' =\Delta P / m_n^4$, $\xi' = \Delta r' / r' = \Delta r/r=\xi$, and $\omega'=R_L \omega$. Numerically, $M_L=1.8480\,M_\odot$, $R_L=2.7288$ km, and restoring $c$ the physical angular frequency is $\omega=\omega'\,c/R_L=1.0986\times10^5\,\omega'\,{\rm s^{-1}}$, i.e. $\omega^2\,[(10^3\,{\rm s^{-1}})^2]=1.2069\times10^4\,\omega'^2$ and $f=\omega/2\pi$. The colour bars of Figs.~\ref{fig:chemSpc05} to \ref{fig:mrRad15int} show $\omega^2_{n=0}$ in these units. The redshifted chemical potentials that appear in the first law are $\mu_i^\infty=\mu_{i,c}\sqrt{1-2GM/R}\,e^{-\nu_{(0)}(R)/2}$, where $\nu_{(0)}$ is the metric function integrated with $\nu(0)=0$. Note also that in Sec.~\ref{sec:4} the rule ``$X'=X/m_n$'' is stated for all quantities with dimension GeV  while $\mu_d'=\mu_d/m_d$ is used throughout. The latter one is the convention for all figures.

\bibliography{RadOsc_IFM}

@book{Shapiro:1983du,
    author = "Shapiro, S. L. and Teukolsky, S. A.",
    title = "{Black holes, white dwarfs, and neutron stars: The physics of compact objects}",
    doi = "10.1002/9783527617661",
    isbn = "978-0-471-87316-7, 978-3-527-61766-1",
    year = "1983",
    publisher = "Wiley-VCH"
}

@book{Glendenning:2000,
    author = "Glendenning, N. K.",
    title = "{Compact stars: Nuclear physics, particle physics, and general relativity}",
    year = "2000",
    publisher = "Springer"
}

@book{Schaffner-Bielich:2020psc,
    author = {Schaffner-Bielich, J{\"u}rgen},
    title = "{Compact Star Physics}",
    doi = "10.1017/9781316848357",
    isbn = "978-1-316-84835-7, 978-1-107-18089-5",
    publisher = "Cambridge University Press",
    month = "8",
    year = "2020"
}

@article{Alford:2018lhf,
    author = "Alford, Mark G. and Harris, Steven P.",
    title = "{Beta equilibrium in neutron star mergers}",
    eprint = "1803.00662",
    archivePrefix = "arXiv",
    primaryClass = "nucl-th",
    doi = "10.1103/PhysRevC.98.065806",
    journal = "Phys. Rev. C",
    volume = "98",
    number = "6",
    pages = "065806",
    year = "2018"
}

@article{Alford:2021ogv,
    author = "Alford, Mark G. and Haber, Alexander and Harris, Steven P. and Zhang, Ziyuan",
    title = "{Beta Equilibrium Under Neutron Star Merger Conditions}",
    eprint = "2108.03324",
    archivePrefix = "arXiv",
    primaryClass = "nucl-th",
    reportNumber = "INT-PUB-21-017",
    doi = "10.3390/universe7110399",
    journal = "Universe",
    volume = "7",
    number = "11",
    pages = "399",
    year = "2021"
}

@ARTICLE{1966ApJ...145..505B,
       author = {{Bardeen}, James M. and {Thorne}, Kip S. and {Meltzer}, David W.},
        title = "{A Catalogue of Methods for Studying the Normal Modes of Radial Pulsation of General-Relativistic Stellar Models}",
      journal = {\apj},
         year = 1966,
        month = aug,
       volume = {145},
        pages = {505},
          doi = {10.1086/148791},
       adsurl = {https://ui.adsabs.harvard.edu/abs/1966ApJ...145..505B}
}

@ARTICLE{1966ApJ...145..514M,
       author = {{Meltzer}, David W. and {Thorne}, Kip S.},
        title = "{Normal Modes of Radial Pulsation of Stars at the End Point of Thermonuclear Evolution}",
      journal = {\apj},
         year = 1966,
        month = aug,
       volume = {145},
        pages = {514},
          doi = {10.1086/148792},
       adsurl = {https://ui.adsabs.harvard.edu/abs/1966ApJ...145..514M}
}

@ARTICLE{1977ApJ...217..799C,
       author = {{Chanmugam}, G.},
        title = "{Radial oscillations of zero-temperature white dwarfs and neutron stars below nuclear densities.}",
      journal = {\apj},
         year = 1977,
        month = nov,
       volume = {217},
        pages = {799-808},
          doi = {10.1086/155627},
       adsurl = {https://ui.adsabs.harvard.edu/abs/1977ApJ...217..799C}
}

@ARTICLE{1972PThPh..47..444K,
       author = {{Kodama}, T. and {Yamada}, M.},
        title = "{Theory of Superdense Stars}",
      journal = {Progress of Theoretical Physics},
         year = 1972,
        month = feb,
       volume = {47},
       number = {2},
        pages = {444-459},
          doi = {10.1143/PTP.47.444},
       adsurl = {https://ui.adsabs.harvard.edu/abs/1972PThPh..47..444K}
}

@BOOK{1965gtgc.book.....H,
       author = {{Harrison}, B.~K. and {Thorne}, K.~S. and {Wakano}, M. and {Wheeler}, J.~A.},
        title = "{Gravitation Theory and Gravitational Collapse}",
         year = 1965,
         publisher = "University of Chicago Press",
       adsurl = {https://ui.adsabs.harvard.edu/abs/1965gtgc.book.....H}
}

@book{Weinberg:1972kfs,
    author = "Weinberg, Steven",
    title = "{Gravitation and Cosmology}: {Principles and Applications of the General Theory of Relativity}",
    isbn = "978-0-471-92567-5, 978-0-471-92567-5",
    publisher = "John Wiley and Sons",
    address = "New York",
    year = "1972"
}

@article{Carter:1987qr,
    author = "Carter, Brandon",
    title = "{Covariant Theory of Conductivity in Ideal Fluid or Solid Media}",
    reportNumber = "NSF-ITP-87-97",
    journal = "Lect. Notes Math.",
    volume = "1385",
    pages = "1--64",
    year = "1989"
}

@article{Sorensen:2023zkk,
    author = "Sorensen, Agnieszka and others",
    title = "{Dense nuclear matter equation of state from heavy-ion collisions}",
    eprint = "2301.13253",
    archivePrefix = "arXiv",
    primaryClass = "nucl-th",
    reportNumber = "INT-PUB-23-001, LA-UR-23-20514, LLNL-TR-844629",
    doi = "10.1016/j.ppnp.2023.104080",
    journal = "Prog. Part. Nucl. Phys.",
    volume = "134",
    pages = "104080",
    year = "2024"
}

@book{Feynman:1996kb,
    author = "Feynman, R. P. and Morinigo, F. B. and Wagner, W. G.",
    title = "{Feynman lectures on gravitation}",
    doi = "10.1201/9780429502859",
    isbn = "978-0-429-50285-9",
    year = "1995",
    editor = "Brian Hatfield",
    publisher = "Addison-Wesley"
}

@article{Dengler:2021qcq,
    author = {Dengler, Yannick and Schaffner-Bielich, J{\"u}rgen and Tolos, Laura},
    title = "{Second Love number of dark compact planets and neutron stars with dark matter}",
    eprint = "2111.06197",
    archivePrefix = "arXiv",
    primaryClass = "astro-ph.HE",
    doi = "10.1103/PhysRevD.105.043013",
    journal = "Phys. Rev. D",
    volume = "105",
    number = "4",
    pages = "043013",
    year = "2022"
}

@article{Diedrichs:2023trk,
    author = {Diedrichs, Robin Fynn and Becker, Niklas and Jockel, C{\'e}dric and Christian, Jan-Erik and Sagunski, Laura and Schaffner-Bielich, J{\"u}rgen},
    title = "{Tidal deformability of fermion-boson stars: Neutron stars admixed with ultralight dark matter}",
    eprint = "2303.04089",
    archivePrefix = "arXiv",
    primaryClass = "gr-qc",
    doi = "10.1103/PhysRevD.108.064009",
    journal = "Phys. Rev. D",
    volume = "108",
    number = "6",
    pages = "064009",
    year = "2023"
}

@article{Shirke:2023ktu,
    author = {Shirke, Swarnim and Ghosh, Suprovo and Chatterjee, Debarati and Sagunski, Laura and Schaffner-Bielich, J{\"u}rgen},
    title = "{R-modes as a new probe of dark matter in neutron stars}",
    eprint = "2305.05664",
    archivePrefix = "arXiv",
    primaryClass = "astro-ph.HE",
    reportNumber = "LIGO-P2300140",
    doi = "10.1088/1475-7516/2023/12/008",
    journal = "JCAP",
    volume = "12",
    pages = "008",
    year = "2023"
}

@article{Shirke:2024ymc,
    author = {Shirke, Swarnim and Pradhan, Bikram Keshari and Chatterjee, Debarati and Sagunski, Laura and Schaffner-Bielich, J{\"u}rgen},
    title = "{Effects of dark matter on f-mode oscillations of neutron stars}",
    eprint = "2403.18740",
    archivePrefix = "arXiv",
    primaryClass = "gr-qc",
    reportNumber = "LIGO-P2400135",
    doi = "10.1103/PhysRevD.110.063025",
    journal = "Phys. Rev. D",
    volume = "110",
    number = "6",
    pages = "063025",
    year = "2024"
}

@article{Barbat:2024yvi,
    author = {Barbat, Mikel F. and Schaffner-Bielich, J{\"u}rgen and Tolos, Laura},
    title = "{Comprehensive study of compact stars with dark matter}",
    eprint = "2404.12875",
    archivePrefix = "arXiv",
    primaryClass = "astro-ph.HE",
    doi = "10.1103/PhysRevD.110.023013",
    journal = "Phys. Rev. D",
    volume = "110",
    number = "2",
    pages = "023013",
    year = "2024"
}

@article{Pitz:2024xvh,
    author = {Pitz, Sarah Louisa and Schaffner-Bielich, J{\"u}rgen},
    title = "{Generating ultracompact neutron stars with bosonic dark matter}",
    eprint = "2408.13157",
    archivePrefix = "arXiv",
    primaryClass = "astro-ph.HE",
    doi = "10.1103/PhysRevD.111.043050",
    journal = "Phys. Rev. D",
    volume = "111",
    number = "4",
    pages = "043050",
    year = "2025"
}

@article{Biesdorf:2024dor,
    author = {Biesdorf, Carline and Schaffner-Bielich, J{\"u}rgen and Tolos, Laura},
    title = "{Masquerading hybrid stars with dark matter}",
    eprint = "2412.05207",
    archivePrefix = "arXiv",
    primaryClass = "hep-ph",
    doi = "10.1103/PhysRevD.111.083038",
    journal = "Phys. Rev. D",
    volume = "111",
    number = "8",
    pages = "083038",
    year = "2025"
}

@article{Rather:2026aed,
    author = {Rather, Ishfaq Ahmad and Pitz, Sarah Louisa and Schaffner-Bielich, J{\"u}rgen},
    title = "{Ultra-compact twin stars with hybrid equations of state from bosonic dark matter}",
    eprint = "2609.03964",
    archivePrefix = "arXiv",
    primaryClass = "astro-ph.HE",
    month = "9",
    year = "2026"
}

@article{Barbera:2026sfp,
    author = {Barber{\`a}, J{\'u}lia Tartera and Pitz, Sarah Louisa and Schaffner-Bielich, J{\"u}rgen and Tolos, Laura},
    title = "{Astrophysical Constraints for Bosonic Dark Matter in and Around Quark Stars}",
    eprint = "2611.21368",
    archivePrefix = "arXiv",
    primaryClass = "astro-ph.HE",
    month = "11",
    year = "2026"
}

@article{Chandrasekhar:1964zza,
    author = "Chandrasekhar, S.",
    title = "{Dynamical Instability of Gaseous Masses Approaching the Schwarzschild Limit in General Relativity}",
    doi = "10.1103/PhysRevLett.12.114",
    journal = "Phys. Rev. Lett.",
    volume = "12",
    pages = "114--116",
    year = "1964"
}

@article{Chandrasekhar:1964zz,
    author = "Chandrasekhar, S.",
    title = "{The Dynamical Instability of Gaseous Masses Approaching the Schwarzschild Limit in General Relativity}",
    doi = "10.1086/147938",
    journal = "Astrophys. J.",
    volume = "140",
    pages = "417--433",
    year = "1964",
    note = "[Erratum: Astrophys.J. 140, 1342 (1964)]"
}

@article{Ghosh:2024auj,
    author = "Ghosh, Sayantan and Zhao, Tianqi and Kumar, Bharat and Mohanty, Sailesh Ranjan",
    title = "{The role of adiabatic sound speeds in neutron star radial oscillations and stability}",
    eprint = "2401.08347",
    archivePrefix = "arXiv",
    primaryClass = "nucl-th",
    doi = "10.1088/1475-7516/2025/09/025",
    journal = "JCAP",
    volume = "09",
    pages = "025",
    year = "2025"
}

@article{Canullan-Pascual:2024jsu,
    author = "Canullan-Pascual, Martin O. and Lugones, German and Orsaria, Milva G. and Ranea-Sandoval, Ignacio F.",
    title = "{Neutron Star Stability beyond the Mass Peak: Assessing the Role of Out-of-equilibrium Perturbations}",
    eprint = "2412.20133",
    archivePrefix = "arXiv",
    primaryClass = "astro-ph.HE",
    doi = "10.3847/1538-4357/adf107",
    journal = "Astrophys. J.",
    volume = "989",
    number = "2",
    pages = "135",
    year = "2025"
}

@article{Kouvaris:2007ay,
    author = "Kouvaris, Chris",
    title = "{WIMP Annihilation and Cooling of Neutron Stars}",
    eprint = "0708.2362",
    archivePrefix = "arXiv",
    primaryClass = "astro-ph",
    doi = "10.1103/PhysRevD.77.023006",
    journal = "Phys. Rev. D",
    volume = "77",
    pages = "023006",
    year = "2008"
}

@article{Bertone:2007ae,
    author = "Bertone, Gianfranco and Fairbairn, Malcolm",
    title = "{Compact Stars as Dark Matter Probes}",
    eprint = "0709.1485",
    archivePrefix = "arXiv",
    primaryClass = "astro-ph",
    reportNumber = "CERN-PH-TH-2007-158",
    doi = "10.1103/PhysRevD.77.043515",
    journal = "Phys. Rev. D",
    volume = "77",
    pages = "043515",
    year = "2008"
}

@article{deLavallaz:2010wp,
    author = "de Lavallaz, Arnaud and Fairbairn, Malcolm",
    title = "{Neutron Stars as Dark Matter Probes}",
    eprint = "1004.0629",
    archivePrefix = "arXiv",
    primaryClass = "astro-ph.GA",
    doi = "10.1103/PhysRevD.81.123521",
    journal = "Phys. Rev. D",
    volume = "81",
    pages = "123521",
    year = "2010"
}

@article{DelPopolo:2020hel,
    author = "Del Popolo, Antonino and Le Delliou, Morgan and Deliyergiyev, Maksym",
    title = "{Neutron Stars and Dark Matter}",
    eprint = "2410.06078",
    archivePrefix = "arXiv",
    primaryClass = "astro-ph.CO",
    doi = "10.3390/universe6120222",
    journal = "Universe",
    volume = "6",
    number = "12",
    pages = "222",
    year = "2020"
}

@article{Busoni:2021zoe,
    author = "Busoni, Giorgio",
    title = "{Capture of Dark Matter in Neutron Stars}",
    eprint = "2201.00048",
    archivePrefix = "arXiv",
    primaryClass = "hep-ph",
    doi = "10.3103/S0027134922020205",
    journal = "Moscow Univ. Phys. Bull.",
    volume = "77",
    number = "2",
    pages = "301--305",
    year = "2022"
}

@article{Sandin:2008db,
    author = "Sandin, Fredrik and Ciarcelluti, Paolo",
    title = "{Effects of mirror dark matter on neutron stars}",
    eprint = "0809.2942",
    archivePrefix = "arXiv",
    primaryClass = "astro-ph",
    doi = "10.1016/j.astropartphys.2009.09.005",
    journal = "Astropart. Phys.",
    volume = "32",
    pages = "278--284",
    year = "2009"
}

@article{Ciarcelluti:2010ji,
    author = "Ciarcelluti, Paolo and Sandin, Fredrik",
    title = "{Have neutron stars a dark matter core?}",
    eprint = "1005.0857",
    archivePrefix = "arXiv",
    primaryClass = "astro-ph.HE",
    doi = "10.1016/j.physletb.2010.11.021",
    journal = "Phys. Lett. B",
    volume = "695",
    pages = "19--21",
    year = "2011"
}

@article{Goldman:2013qla,
    author = "Goldman, I. and Mohapatra, R. N. and Nussinov, S. and Rosenbaum, D. and Teplitz, V.",
    title = "{Possible Implications of Asymmetric Fermionic Dark Matter for Neutron Stars}",
    eprint = "1305.6908",
    archivePrefix = "arXiv",
    primaryClass = "astro-ph.CO",
    reportNumber = "UMD-PP-13-001",
    doi = "10.1016/j.physletb.2013.07.017",
    journal = "Phys. Lett. B",
    volume = "725",
    pages = "200--207",
    year = "2013"
}

@article{Xiang:2013xwa,
    author = "Xiang, Qian-Fei and Jiang, Wei-Zhou and Zhang, Dong-Rui and Yang, Rong-Yao",
    title = "{Effects of fermionic dark matter on properties of neutron stars}",
    eprint = "1305.7354",
    archivePrefix = "arXiv",
    primaryClass = "astro-ph.SR",
    doi = "10.1103/PhysRevC.89.025803",
    journal = "Phys. Rev. C",
    volume = "89",
    number = "2",
    pages = "025803",
    year = "2014"
}

@article{Tolos:2015qra,
    author = {Tolos, Laura and Schaffner-Bielich, J{\"u}rgen and Dengler, Yannick},
    title = "{Dark Compact Planets}",
    eprint = "1507.08197",
    archivePrefix = "arXiv",
    primaryClass = "astro-ph.HE",
    doi = "10.1103/PhysRevD.92.123002",
    journal = "Phys. Rev. D",
    volume = "92",
    pages = "123002",
    year = "2015",
    note = "[Erratum: Phys.Rev.D 103, 109901 (2021)]"
}

@article{Mukhopadhyay:2015xhs,
    author = {Mukhopadhyay, Payel and Schaffner-Bielich, J{\"u}rgen},
    title = "{Quark stars admixed with dark matter}",
    eprint = "1511.00238",
    archivePrefix = "arXiv",
    primaryClass = "astro-ph.HE",
    doi = "10.1103/PhysRevD.93.083009",
    journal = "Phys. Rev. D",
    volume = "93",
    number = "8",
    pages = "083009",
    year = "2016"
}

@article{Deliyergiyev:2019vti,
    author = "Deliyergiyev, Maksym and Del Popolo, Antonino and Tolos, Laura and Le Delliou, Morgan and Lee, Xiguo and Burgio, Fiorella",
    title = "{Dark compact objects: an extensive overview}",
    eprint = "1903.01183",
    archivePrefix = "arXiv",
    primaryClass = "gr-qc",
    doi = "10.1103/PhysRevD.99.063015",
    journal = "Phys. Rev. D",
    volume = "99",
    number = "6",
    pages = "063015",
    year = "2019"
}

@article{Leung:2022wcf,
    author = "Leung, Kwing-Lam and Chu, Ming-chung and Lin, Lap-Ming",
    title = "{Tidal deformability of dark matter admixed neutron stars}",
    eprint = "2207.02433",
    archivePrefix = "arXiv",
    primaryClass = "astro-ph.HE",
    doi = "10.1103/PhysRevD.105.123010",
    journal = "Phys. Rev. D",
    volume = "105",
    number = "12",
    pages = "123010",
    year = "2022"
}

@article{Das:2025fyf,
    author = "Das, H. C.",
    title = "{Influence of dark matter on hybrid and twin stars}",
    eprint = "2509.04831",
    archivePrefix = "arXiv",
    primaryClass = "astro-ph.HE",
    doi = "10.1103/fj15-z1rj",
    journal = "Phys. Rev. D",
    volume = "114",
    number = "2",
    pages = "023046",
    year = "2026"
}

@article{Wei:2026gcc,
    author = "Wei, Jin-Biao and Wu, G. and Chen, H. and Burgio, G. F. and Schulze, H. -J.",
    title = "{Dark matter effects on the properties of hybrid neutron stars}",
    eprint = "2602.12495",
    archivePrefix = "arXiv",
    primaryClass = "nucl-th",
    doi = "10.1103/kqj2-hk7k",
    journal = "Phys. Rev. D",
    volume = "113",
    number = "8",
    pages = "083046",
    year = "2026"
}

@article{Zhou:2025dmy,
    author = "Zhou, B. X. and Das, H. C. and Wei, J. B. and Burgio, G. F. and Li, Z. H. and Schulze, H. -J.",
    title = "{Cooling of dark neutron stars}",
    eprint = "2508.09704",
    archivePrefix = "arXiv",
    primaryClass = "astro-ph.HE",
    doi = "10.1103/nzq6-llbf",
    journal = "Phys. Rev. D",
    volume = "112",
    number = "12",
    pages = "123035",
    year = "2025"
}

@article{Kumar:2026ddm,
    author = "Kumar, Ankit and Sotani, Hajime",
    title = "{Slowly rotating two-fluid neutron stars: Coupled frame-dragging, inertia splitting, and universal relations}",
    eprint = "2603.12613",
    archivePrefix = "arXiv",
    primaryClass = "astro-ph.HE",
    doi = "10.1103/559f-kl69",
    journal = "Phys. Rev. D",
    volume = "113",
    number = "6",
    pages = "063055",
    year = "2026"
}

@article{Sotani:2025lzy,
    author = "Sotani, Hajime and Kumar, Ankit",
    title = "{Universal relation involving fundamental modes in two-fluid dark matter admixed neutron stars}",
    eprint = "2512.07105",
    archivePrefix = "arXiv",
    primaryClass = "astro-ph.HE",
    reportNumber = "RIKEN-iTHEMS-Report-25",
    doi = "10.1140/epjc/s10052-025-15186-7",
    journal = "Eur. Phys. J. C",
    volume = "85",
    number = "12",
    pages = "1438",
    year = "2025"
}

@article{Kumar:2026tgi,
    author = "Kumar, Ankit and Caballero, Daniel A. and Sotani, Hajime and Yunes, Nicol{\'a}s",
    title = "{Nonradial pulsations of gravitationally coupled two-fluid neutron stars in general relativity}",
    eprint = "2605.03305",
    archivePrefix = "arXiv",
    primaryClass = "gr-qc",
    doi = "10.1103/642h-xhjf",
    journal = "Phys. Rev. D",
    volume = "114",
    number = "4",
    pages = "043051",
    year = "2026"
}

@article{Leung:2011zz,
    author = "Leung, S. C. and Chu, M. C. and Lin, L. M.",
    title = "{Dark-matter admixed neutron stars}",
    eprint = "1111.1787",
    archivePrefix = "arXiv",
    primaryClass = "astro-ph.CO",
    doi = "10.1103/PhysRevD.84.107301",
    journal = "Phys. Rev. D",
    volume = "84",
    pages = "107301",
    year = "2011"
}

@article{Gresham:2018rqo,
    author = "Gresham, Moira I. and Zurek, Kathryn M.",
    title = "{Asymmetric Dark Stars and Neutron Star Stability}",
    eprint = "1809.08254",
    archivePrefix = "arXiv",
    primaryClass = "astro-ph.CO",
    doi = "10.1103/PhysRevD.99.083008",
    journal = "Phys. Rev. D",
    volume = "99",
    number = "8",
    pages = "083008",
    year = "2019"
}

@article{Ivanytskyi:2019wxd,
    author = "Ivanytskyi, O. and Sagun, V. and Lopes, I.",
    title = "{Neutron stars: New constraints on asymmetric dark matter}",
    eprint = "1910.09925",
    archivePrefix = "arXiv",
    primaryClass = "astro-ph.HE",
    doi = "10.1103/PhysRevD.102.063028",
    journal = "Phys. Rev. D",
    volume = "102",
    number = "6",
    pages = "063028",
    year = "2020"
}

@article{Kain:2020zjs,
    author = "Kain, Ben",
    title = "{Radial oscillations and stability of multiple-fluid compact stars}",
    eprint = "2007.04311",
    archivePrefix = "arXiv",
    primaryClass = "gr-qc",
    doi = "10.1103/PhysRevD.102.023001",
    journal = "Phys. Rev. D",
    volume = "102",
    number = "2",
    pages = "023001",
    year = "2020"
}

@article{Kain:2021hpk,
    author = "Kain, Ben",
    title = "{Dark matter admixed neutron stars}",
    eprint = "2102.08257",
    archivePrefix = "arXiv",
    primaryClass = "gr-qc",
    doi = "10.1103/PhysRevD.103.043009",
    journal = "Phys. Rev. D",
    volume = "103",
    number = "4",
    pages = "043009",
    year = "2021"
}

@article{Kumar:2025oyx,
    author = "Kumar, Ankit and Sotani, Hajime",
    title = "{Stability analysis of two-fluid neutron stars featuring twin star and ultradense configurations}",
    eprint = "2509.03862",
    archivePrefix = "arXiv",
    primaryClass = "astro-ph.HE",
    reportNumber = "RIKEN-iTHEMS-Report-25",
    doi = "10.1103/jksq-q6ty",
    journal = "Phys. Rev. D",
    volume = "112",
    number = "6",
    pages = "063030",
    year = "2025"
}

@article{Zhou:2025kku,
    author = "Zhou, Xiao-Ding and Chen, Tian-Shun and Wu, Si-Man and Zhang, Kilar",
    title = "{Stability boundary of neutron-dark matter mixed stars}",
    eprint = "2512.01641",
    archivePrefix = "arXiv",
    primaryClass = "astro-ph.HE",
    doi = "10.1088/1674-1137/ae86dd",
    journal = "Chin. Phys. C",
    volume = "50",
    number = "11",
    pages = "115107",
    year = "2026"
}

@article{Chen:2025soc,
    author = "Chen, Tian-Shun and Zhou, Xiao-Ding and Feng, Hao and Zhang, Kilar",
    title = "{Equivalence of Stability Criteria for Multi-Fluid Stars}",
    eprint = "2512.01640",
    archivePrefix = "arXiv",
    primaryClass = "astro-ph.HE",
    month = "12",
    year = "2025"
}

@article{Hippert:2022snq,
    author = "Hippert, Maur{\'\i}cio and Dillingham, Emily and Tan, Hung and Curtin, David and Noronha-Hostler, Jacquelyn and Yunes, Nicol{\'a}s",
    title = "{Dark matter or regular matter in neutron stars? How to tell the difference from the coalescence of compact objects}",
    eprint = "2211.08590",
    archivePrefix = "arXiv",
    primaryClass = "astro-ph.HE",
    doi = "10.1103/PhysRevD.107.115028",
    journal = "Phys. Rev. D",
    volume = "107",
    number = "11",
    pages = "115028",
    year = "2023"
}

@article{Comer:1999rs,
    author = "Comer, G. L. and Langlois, David and Lin, Lap Ming",
    title = "{Quasinormal modes of general relativistic superfluid neutron stars}",
    eprint = "gr-qc/9908040",
    archivePrefix = "arXiv",
    doi = "10.1103/PhysRevD.60.104025",
    journal = "Phys. Rev. D",
    volume = "60",
    pages = "104025",
    year = "1999"
}

@article{Leung:2012vea,
    author = "Leung, S. C. and Chu, M. C. and Lin, L. M.",
    title = "{Equilibrium Structure and Radial Oscillations of Dark Matter Admixed Neutron Stars}",
    eprint = "1205.1909",
    archivePrefix = "arXiv",
    primaryClass = "astro-ph.CO",
    doi = "10.1103/PhysRevD.85.103528",
    journal = "Phys. Rev. D",
    volume = "85",
    pages = "103528",
    year = "2012"
}

@article{Thakur:2024btu,
    author = "Thakur, Prashant and Malik, Tuhin and Das, Arpan and Jha, T. K. and Sharma, B. K. and Provid{\^e}ncia, Constan{\c{c}}a",
    title = "{Feasibility study of a dark matter admixed neutron star based on recent observational constraints}",
    eprint = "2408.03780",
    archivePrefix = "arXiv",
    primaryClass = "nucl-th",
    doi = "10.1051/0004-6361/202451879",
    journal = "Astron. Astrophys.",
    volume = "697",
    pages = "A220",
    year = "2025"
}

@article{Sen:2024yim,
    author = "Sen, Debashree and Guha, Atanu",
    title = "{Impact of a dark boson mediated feeble interaction between dark matter and hadronic matter on the f-mode oscillation of neutron stars}",
    eprint = "2409.18890",
    archivePrefix = "arXiv",
    primaryClass = "hep-ph",
    doi = "10.1103/PhysRevD.110.103013",
    journal = "Phys. Rev. D",
    volume = "110",
    number = "10",
    pages = "103013",
    year = "2024"
}

@article{Lopes:2024ixl,
    author = "Lopes, Luiz L. and Issifu, Adamu",
    title = "{XTE J1814-338 as a dark matter admixed neutron star}",
    eprint = "2411.17105",
    archivePrefix = "arXiv",
    primaryClass = "astro-ph.HE",
    doi = "10.1016/j.dark.2025.101922",
    journal = "Phys. Dark Univ.",
    volume = "48",
    pages = "101922",
    year = "2025"
}

@article{Kumar:2025ytm,
    author = "Kumar, Ankit and Sotani, Hajime",
    title = "{Impact of dark matter distribution on neutron star properties}",
    eprint = "2501.07052",
    archivePrefix = "arXiv",
    primaryClass = "astro-ph.HE",
    reportNumber = "RIKEN-iTHEMS-Report-25",
    doi = "10.1103/PhysRevD.111.043016",
    journal = "Phys. Rev. D",
    volume = "111",
    number = "4",
    pages = "043016",
    year = "2025"
}

@article{Kumar:2025cro,
    author = "Kumar, Ankit and Sotani, Hajime",
    title = "{Asteroseismology and universal relations in neutron stars with gravitationally bound dark matter}",
    eprint = "2506.00311",
    archivePrefix = "arXiv",
    primaryClass = "astro-ph.HE",
    reportNumber = "RIKEN-iTHEMS-Report-25",
    doi = "10.1103/l9p9-nqbx",
    journal = "Phys. Rev. D",
    volume = "111",
    number = "12",
    pages = "123028",
    year = "2025"
}

@article{Issifu:2026ehm,
    author = "Issifu, Adamu",
    title = "{A self-consistent Higgs-portal framework for dark matter--admixed neutron stars: Collider-motivated benchmarks meet multimessenger constraints}",
    eprint = "2607.14979",
    archivePrefix = "arXiv",
    primaryClass = "astro-ph.HE",
    month = "7",
    year = "2026"
}

@article{Klein:1949fbf,
    author = "Klein, O.",
    title = "{On the Thermodynamical Equilibrium of Fluids in Gravitational Fields}",
    doi = "10.1103/RevModPhys.21.531",
    journal = "Rev. Mod. Phys.",
    volume = "21",
    number = "3",
    pages = "531",
    year = "1949"
}

@book{Misner:1973prb,
    author = "Misner, Charles W. and Thorne, K. S. and Wheeler, J. A.",
    title = "{Gravitation}",
    isbn = "978-0-7167-0344-0, 978-0-691-17779-3",
    publisher = "W. H. Freeman",
    address = "San Francisco",
    year = "1973"
}

@article{Hajkarim:2024ecp,
    author = {Hajkarim, Fazlollah and Schaffner-Bielich, J{\"u}rgen and Tolos, Laura},
    title = "{Thermodynamic consistent description of compact stars of two interacting fluids: the case of neutron stars with Higgs portal dark matter}",
    eprint = "2412.04585",
    archivePrefix = "arXiv",
    primaryClass = "hep-ph",
    doi = "10.1088/1475-7516/2025/08/070",
    journal = "JCAP",
    volume = "08",
    pages = "070",
    year = "2025"
}

@article{Friedman:1988er,
    author = "Friedman, John L. and Ipser, James R. and Sorkin, Rafael D.",
    title = "{Turning point method for axisymmetric stability of rotating relativistic stars}",
    doi = "10.1086/166043",
    journal = "Astrophys. J.",
    volume = "325",
    pages = "722--724",
    year = "1988"
}

@article{Gavassino:2019wzd,
    author = "Gavassino, Lorenzo and Antonelli, Marco",
    title = "{Thermodynamics of uncharged relativistic multifluids}",
    eprint = "1906.03140",
    archivePrefix = "arXiv",
    primaryClass = "gr-qc",
    reportNumber = "INT-PUB-19-022",
    doi = "10.1088/1361-6382/ab5f23",
    journal = "Class. Quant. Grav.",
    volume = "37",
    number = "2",
    pages = "025014",
    year = "2020"
}

@article{Comer:1993zfa,
    author = "Comer, G. L. and Langlois, D.",
    title = "{Hamiltonian formulation for multi-constituent relativistic perfect fluids}",
    doi = "10.1088/0264-9381/10/11/014",
    journal = "Class. Quant. Grav.",
    volume = "10",
    pages = "2317--2327",
    year = "1993"
}

@article{Andersson:2002jd,
    author = "Andersson, N. and Comer, G. L. and Langlois, D.",
    title = "{Oscillations of general relativistic superfluid neutron stars}",
    eprint = "gr-qc/0203039",
    archivePrefix = "arXiv",
    doi = "10.1103/PhysRevD.66.104002",
    journal = "Phys. Rev. D",
    volume = "66",
    pages = "104002",
    year = "2002"
}

@article{Prix:2002jn,
    author = "Prix, Reinhard",
    title = "{Variational description of multifluid hydrodynamics: Uncharged fluids}",
    eprint = "physics/0209024",
    archivePrefix = "arXiv",
    doi = "10.1103/PhysRevD.69.043001",
    journal = "Phys. Rev. D",
    volume = "69",
    pages = "043001",
    year = "2004"
}

@article{Gusakov:2006ga,
    author = "Gusakov, Michael E. and Andersson, N.",
    title = "{Temperature dependent pulsations of superfluid neutron stars}",
    eprint = "astro-ph/0602282",
    archivePrefix = "arXiv",
    doi = "10.1111/j.1365-2966.2006.10982.x",
    journal = "Mon. Not. Roy. Astron. Soc.",
    volume = "372",
    pages = "1776--1790",
    year = "2006"
}

@article{Andersson:2006nr,
    author = "Andersson, N. and Comer, G. L.",
    title = "{Relativistic fluid dynamics: Physics for many different scales}",
    eprint = "gr-qc/0605010",
    archivePrefix = "arXiv",
    doi = "10.12942/lrr-2007-1",
    journal = "Living Rev. Rel.",
    volume = "10",
    pages = "1",
    year = "2007"
}

@article{Gondek:1997fd,
    author = "Gondek, D. and Haensel, P. and Zdunik, J. L.",
    title = "{Radial pulsations and stability of protoneutron stars}",
    eprint = "astro-ph/9705157",
    archivePrefix = "arXiv",
    journal = "Astron. Astrophys.",
    volume = "325",
    pages = "217--227",
    year = "1997"
}

@article{Pereira:2017rmp,
    author = "Pereira, Jonas P. and Flores, C{\'e}sar V. and Lugones, Germ{\'a}n",
    title = "{Phase transition effects on the dynamical stability of hybrid neutron stars}",
    eprint = "1706.09371",
    archivePrefix = "arXiv",
    primaryClass = "gr-qc",
    doi = "10.3847/1538-4357/aabfbf",
    journal = "Astrophys. J.",
    volume = "860",
    number = "1",
    pages = "12",
    year = "2018"
}

@article{Mariani:2019vve,
    author = "Mariani, Mauro and Orsaria, Milva G. and Ranea-Sandoval, Ignacio F. and Lugones, Germ{\'a}n",
    title = "{Magnetized hybrid stars: effects of slow and rapid phase transitions at the quark{\textendash}hadron interface}",
    eprint = "1909.08661",
    archivePrefix = "arXiv",
    primaryClass = "astro-ph.HE",
    doi = "10.1093/mnras/stz2392",
    journal = "Mon. Not. Roy. Astron. Soc.",
    volume = "489",
    number = "3",
    pages = "4261--4277",
    year = "2019"
}

@article{Zhang:2026ktx,
    author = "Zhang, Chen",
    title = "{Can a slow and strong phase transition in neutron stars relieve major compact-star observation tensions?}",
    eprint = "2606.17231",
    archivePrefix = "arXiv",
    primaryClass = "astro-ph.HE",
    doi = "10.1103/xxs8-th7s",
    journal = "Phys. Rev. D",
    volume = "114",
    number = "8",
    pages = "083025",
    year = "2026"
}

@article{Araujo:2025tlv,
    author = "Araujo, L. F. and Lugones, G. and Lima, J. A. S.",
    title = "{Dark interactions in neutron star interiors: The interplay of baryons, dark matter, and dark energy}",
    eprint = "2509.16484",
    archivePrefix = "arXiv",
    primaryClass = "astro-ph.HE",
    doi = "10.1103/jdlr-p2z6",
    journal = "Phys. Rev. D",
    volume = "112",
    number = "8",
    pages = "083012",
    year = "2025"
}

@article{Issifu:2026diw,
    author = "Issifu, Adamu and Provid{\^e}ncia, Constan{\c{c}}a and da Silva, Franciele M. and Menezes, D{\'e}bora P. and Frederico, Tobias",
    title = "{Self-consistent single-fluid framework for neutron stars admixed with mirror dark matter}",
    eprint = "2607.00888",
    archivePrefix = "arXiv",
    primaryClass = "astro-ph.HE",
    doi = "10.1103/ftgk-cm86",
    journal = "Phys. Rev. D",
    volume = "114",
    number = "6",
    pages = "063032",
    year = "2026"
}

@article{Issifu:2026kik,
    author = "Issifu, Adamu and Provid{\^e}ncia, Constan{\c{c}}a and Frederico, Tobias",
    title = "{Trace-anomaly decomposition and universal dark matter scaling in compact stars}",
    eprint = "2610.01991",
    archivePrefix = "arXiv",
    primaryClass = "nucl-th",
    month = "10",
    year = "2026"
}

@article{RafieiKarkevandi:2026rxx,
    author = "Rafiei Karkevandi, Davood and Shahrbaf, Mahboubeh and Moshfegh, Hamid Reza and Karimi, Reza and Baym, Gordon",
    title = "{Probing In-Medium Neutron-to-Dark-Fermion Conversion with Multimessenger Neutron Star Observations}",
    eprint = "2610.34234",
    archivePrefix = "arXiv",
    primaryClass = "nucl-th",
    month = "10",
    year = "2026"
}

@article{Pretel:2026yck,
    author = "Pretel, Juan M. Z. and Duarte, Sergio B. and Dutra, Mariana and Louren{\c{c}}o, Odilon",
    title = "{Structure and astrophysical properties of dark energy admixed neutron stars}",
    eprint = "2609.21891",
    archivePrefix = "arXiv",
    primaryClass = "gr-qc",
    month = "9",
    year = "2026"
}

@article{Cruz-Camacho:2024odu,
    author = "Cruz-Camacho, Nikolas and Kumar, Rajesh and Reinke Pelicer, Mateus and Peterson, Jeff and Manning, T. Andrew and Haas, Roland and Dexheimer, Veronica and Noronha-Hostler, Jaquelyn",
    collaboration = "MUSES",
    title = "{Phase stability in the three-dimensional open-source code for the chiral mean-field model}",
    eprint = "2409.06837",
    archivePrefix = "arXiv",
    primaryClass = "nucl-th",
    doi = "10.1103/PhysRevD.111.094030",
    journal = "Phys. Rev. D",
    volume = "111",
    number = "9",
    pages = "094030",
    year = "2025"
}

@article{Brandt:2018bwq,
    author = "Brandt, Bastian B. and Endrodi, Gergely and Fraga, Eduardo S. and Hippert, Mauricio and Schaffner-Bielich, Jurgen and Schmalzbauer, Sebastian",
    title = "{New class of compact stars: Pion stars}",
    eprint = "1802.06685",
    archivePrefix = "arXiv",
    primaryClass = "hep-ph",
    doi = "10.1103/PhysRevD.98.094510",
    journal = "Phys. Rev. D",
    volume = "98",
    number = "9",
    pages = "094510",
    year = "2018"
}
\bibliographystyle{apsrev4-1}

\end{document}